\documentclass[aps,prl,reprint,superscriptaddress,amsmath,amssymb,longbibliography,floatfix,nofootinbib]{revtex4-2}
\usepackage[T1]{fontenc}
\usepackage[utf8]{inputenc}
\usepackage{graphicx,booktabs,tikz,mathrsfs}
\usepackage[colorlinks=true,allcolors=blue]{hyperref}
\hypersetup{pdftitle={A non-extremal Black Lens in Minimal Supergravity},pdfauthor={Jay Armas}}
\newcommand{\dd}{\mathrm d}
\newcommand{\ii}{\mathrm i}
\newsavebox{\rodfigure}
\newsavebox{\entropyfigure}
\newsavebox{\extremalentropyfigure}

\usepackage{mathtools,amsthm,xurl,placeins,etoolbox}
\usepackage{anyfontsize}
\newcommand{\tr}{\operatorname{tr}}
\newcommand{\diag}{\operatorname{diag}}
\newcommand{\adj}{\operatorname{adj}}

\newtheorem{proposition}{Proposition}[section]
\usepackage{tabularray}
\UseTblrLibrary{booktabs}
\makeatletter
\let\auto@bib@innerbib\@empty
\newcommand{\sectionlabel}[1]{\phantomsection\begingroup
\ifnum\value{subsection}>0\protected@edef\@currentlabel{\thesubsection}\else
\protected@edef\@currentlabel{\thesection}\fi\label{#1}\endgroup}
\makeatother
\begin{document}
\let\lensAddContentsLine\addcontentsline
\renewcommand{\addcontentsline}[3]{}
\title{A non-extremal Black Lens in Minimal Supergravity}
\author{Jay Armas}
\email{j.armas@uva.nl}
\affiliation{Institute for Theoretical Physics, University of Amsterdam, 1090 GL Amsterdam, The Netherlands}
\affiliation{Dutch Institute for Emergent Phenomena, 1090 GL Amsterdam, The Netherlands}
\affiliation{Institute for Advanced Study, University of Amsterdam, Oude Turfmarkt 147, 1012 GC Amsterdam, The Netherlands}
\affiliation{Niels Bohr International Academy, The Niels Bohr Institute, University of Copenhagen, Blegdamsvej 17, DK-2100 Copenhagen \O, Denmark}
\begin{abstract}
We construct an asymptotically flat, non-extremal $L(2,1)$ black lens in
five-dimensional minimal supergravity, with regular, causal solutions
and supersymmetric and nonsupersymmetric extremal limits. We prove that all our regular black lenses must carry two nonzero angular momenta, even at extremality. Black lenses can
have higher entropy than spherical charged rotating black holes at equal
conserved charges. Entropy comparisons support a first-order microcanonical transition from a spherical black hole to a black lens as mass decreases. We also construct complex
saddles with supersymmetric limits at finite thermal period and extend
vacuum lens obstructions under certain assumptions.
\end{abstract}
\maketitle

Five-dimensional black holes admit a rich range of horizon topologies.
Exact vacuum solutions include spherical black holes~\cite{mp86},
black rings with $S^1\times S^2$ horizons~\cite{er02,ps06}, concentric
di-rings~\cite{im07,ek09}, orthogonal bi-rings~\cite{er08}, concentric
multi-rings~\cite{im07}, and black Saturns~\cite{ef07,a26saturn}. Perturbative solutions also include helical strings and rings~\cite{ehno10}.
For stationary black holes with two commuting axial symmetries, the
topology classification also permits lens spaces, smooth cyclic
quotients of $S^3$~\cite{hy08}. Yet a regular asymptotically flat
vacuum black lens remains elusive. Existing constructions encounter
conical or curvature singularities~\cite{ct08}, and the simplest
lens rod structure, the ordered axis and horizon intervals, faces
further obstructions~\cite{lt21}.

In minimal ungauged supergravity, uniqueness results accommodate
disconnected horizons and exterior cycles once the rod structure,
local charges and magnetic fluxes are specified~\cite{ah10,a15,akk22}.
For stationary solutions with two commuting axial symmetries,
inverse scattering and charging transformations provide constructive
tools~\cite{bc07,fjrv10}. They reproduce charged spherical black
holes~\cite{fjrv10} and generate electrically and magnetically charged
rotating strings~\cite{cbjv09,cbstv10}. A singly charged ring in a
larger supergravity theory~\cite{fp12} supplies the seed for a
three-charge construction whose equal-field truncation gives minimal
supergravity~\cite{fp14}. Further constructions yield regular charged
dipole rings, rings with four independent conserved charges, and capped
black holes with spherical horizons~\cite{st24ring,st24general,st23cap,st24,st24bubbles}.
The complementary blackfold approximation gives perturbative black hole solutions such as
rings, Saturns, di-rings and bi-rings in minimal supergravity~\cite{abmt26}.
These perturbative constructions do not yet include lens horizons.

Supersymmetry provides a different route to lens horizons through
harmonic functions on a Gibbons-Hawking base~\cite{gg02}.
The first regular asymptotically flat supersymmetric (BPS) $L(2,1)$ lens~\cite{kl14}
was extended to $L(n,1)$ horizons supported by magnetic
fluxes~\cite{tn16}. Multi-black BPS lenses have separate
$L(|n_i|,1)$ horizons with integer center charges $n_i$, including spherical components when
$|n_i|=1$~\cite{to17}. These solutions belong to the classification
of asymptotically flat, supersymmetric, biaxisymmetric geometries
with multiple horizons and exterior cycles~\cite{bl19}.
Their Lorentzian horizons are extremal.\footnote{See Ref.~\cite{t18}
for supersymmetric Kaluza-Klein lenses.}

Here we construct, to our knowledge, the first regular asymptotically
flat non-extremal $L(2,1)$ black lens by solving the rod and balance
constraints with magnetic flux. We establish regularity and exterior
stable causality exactly for a reference solution and its rescalings, then investigate
larger families of solutions, extremal limits and entropy at fixed charges.
The Supplemental Material (SM) gives further details and checks.

\textit{Construction.} The action of five-dimensional ungauged minimal supergravity is given by
\begin{equation}
 I=\frac{1}{16\pi G_5}\int\left(R\star1-\frac12F\wedge\star F
             -\frac{1}{3\sqrt3}A\wedge F\wedge F\right),
 \label{eq:action}
\end{equation}
where $G_5$ is Newton's constant, $R$ the Ricci scalar, $\star$ the
Hodge dual, and $F=\dd A$ the field strength of the Maxwell potential $A$.
The field equations are
$\dd\star F+F\wedge F/\sqrt3=0$ and
$R_{\mu\nu}=\tfrac12(F_{\mu\rho}F_\nu{}^\rho-g_{\mu\nu}F^2/6)$.
We start from the metric and gauge fields that we reconstructed from
Ref.~\cite{fp14}, as specified in the SM, and restrict to minimal
supergravity by identifying the three gauge fields.
Inverse scattering generates new fields by adding solitons to a chosen
seed~\cite{p06,fp12}. We use seed parameters $Y,d$, soliton parameters
$a_1,a_2,a_3$, and electric charging parameter $\beta$, with
$\alpha=1-\beta^2$.\footnote{In the
notation of Ref.~\cite{fp14}, we set $y_0=Y$,
$y_1=y_2=y_3=d$ and $\beta_1=\beta_2=\beta_3=\beta$.
The three potentials satisfy $A^I=A/\sqrt3$ for $I=1,2,3$,
with $A$ normalized as in Eq.~\eqref{eq:action}.}
In coordinates $(t,\phi,\psi,u,v)$ adapted to stationarity and the
two axial symmetries, we define $G(z)=\prod_{i=0}^3(z-x_i)$, with
$x_0<x_1<x_2<x_3$. The exterior lies within the region
$x_0<u<x_1$, $x_1<v<x_2$, with infinity at $u=v=x_1$ and the outer horizon
at $v=x_2$.

We write the black lens metric as
\begin{align}
 \dd s^2={}&-\frac{\mathcal J}{C^2}(\dd t+\boldsymbol\omega)^2
 +\frac{C}{\delta^2}\left[-\frac{\dd u^2}{G(u)}
                         +\frac{\dd v^2}{G(v)}\right.\notag\\
 &\left.\hspace{12mm}
 +\frac{\widetilde Z_p\dd\phi^2+2W_p\dd\phi\dd\psi
                         -Z_p\dd\psi^2}{\mathcal J}\right].
 \label{eq:fields}
\end{align}
Here $\delta=u-v$, tildes exchange $u,v$, and
$\boldsymbol\omega=\boldsymbol R/\mathcal J$.
The scalars $C,\mathcal J,Z_p,W_p$ and components of the angular one-form
$\boldsymbol R=R_\phi\dd\phi+R_\psi\dd\psi$ are polynomials in $u,v$.
Section S1.2 of the SM gives their seed-parameter coefficients.
At fixed seed parameters, $C$ is quadratic in the electric charging
parameter $\beta$, and $\boldsymbol R$ is cubic. The time component of the
gauge potential is
$A_t=\sqrt3[\beta/\alpha+(\partial_\beta C)/(2C)]$.
The seed parameter $d$ controls the magnetic
field. The SM gives the full potential and shows how the apparent
$\mathcal J=0$ poles cancel for the reference seed when the metric terms are combined. The ancillary Mathematica file \href{https://jacomearmas.org/research/blacklens/}{\textbf{F1}} gives explicit expressions for the metric and gauge field.

\begin{figure}[t]
\centering
\begin{lrbox}{\rodfigure}
\begin{tikzpicture}[x=1cm,y=1cm,font=\footnotesize]
 \draw[thick,<-] (0,0)--(1.65,0);
 \draw[thick] (1.65,0)--(3.4,0);
 \draw[line width=3pt,gray] (3.4,0)--(5.65,0);
 \draw[thick,->] (5.65,0)--(7.9,0);
 \foreach \p in {1.65,3.4,5.65}{
   \fill (\p,0) circle (1.3pt);
   \draw[thin,densely dotted] (\p,.08)--(\p,.61);
 }
 \node[above] at (.78,.12) {$L_v:(1,0)$};
 \node[above] at (2.53,.12) {$L_0:(2,1)$};
 \node[above] at (4.52,.12) {$H:L(2,1)$};
 \node[above] at (6.75,.12) {$L_u:(0,1)$};
 \node[above] at (1.65,.61) {$(x_0,x_1)$};
 \node[above] at (3.4,.61) {$(x_0,x_2)$};
 \node[above] at (5.65,.61) {$(x_1,x_2)$};
 \node[below] at (.78,-.12) {outer axis};
 \node[below] at (2.53,-.12) {disc};
 \node[below] at (4.52,-.12) {horizon};
 \node[below] at (6.75,-.12) {outer axis};
 \node[below] at (.78,-.47) {$v=x_1$};
 \node[below] at (2.53,-.47) {$u=x_0$};
 \node[below] at (4.52,-.47) {$v=x_2$};
 \node[below] at (6.75,-.47) {$u=x_1$};
\end{tikzpicture}
\end{lrbox}
\typeout{PRL-ROD-WIDTH=\the\wd\rodfigure}
\typeout{PRL-ROD-HEIGHT=\the\dimexpr\ht\rodfigure+\dp\rodfigure\relax}
\usebox{\rodfigure}
\caption{Rod generators, boundary locations and turning-point coordinates
$(u,v)$. Interval lengths are schematic.}
\label{fig:rods}
\end{figure}
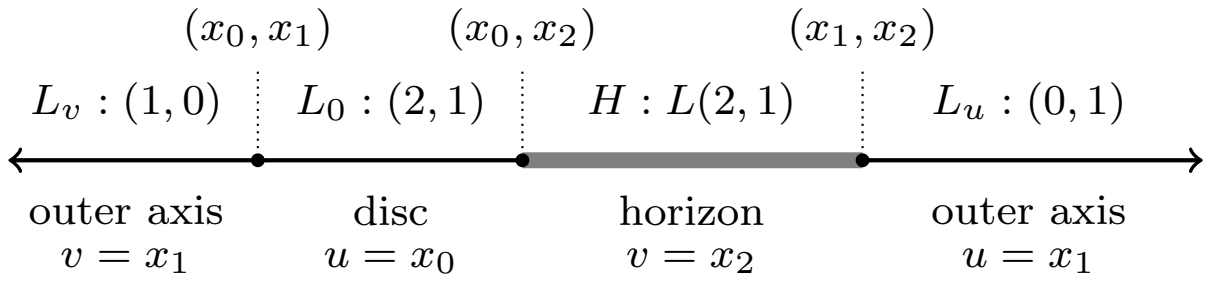

\textit{Rod structure and lens conditions.}
The axes $v=x_1$, $u=x_0$ and $u=x_1$ have vanishing Killing
vectors $L_v,L_0,L_u$, respectively. Each is normalized so that its
$2\pi$ orbit has no conical deficit. We choose coordinates
$X^A=(T,\Phi,\Psi)$ with $\partial_T=\alpha\partial_t$,
$\partial_\Phi=L_v$ and $\partial_\Psi=L_u$. Time is nonperiodic,
and both angles have period $2\pi$. A rod label $(m,n)$ denotes the
collapsing vector $m\partial_\Phi+n\partial_\Psi$.
Figure~\ref{fig:rods} shows the outer axes $(1,0)$ and $(0,1)$,
and the finite axis $u=x_0$, a disc $D$ ending on the horizon $H$.

To obtain an $L(2,1)$ horizon, we choose the disc rod to have the
primitive label $(2,1)$. This requires the vector equation
\begin{equation}
                    L_0=2L_v+L_u .                 \label{eq:lens}
\end{equation}
This equality includes the conical normalizations and time components.
It gives $L_0=2\partial_\Phi+\partial_\Psi$, with no $\partial_T$
component, fixing balance without a periodic-time identification.
The determinant of the two horizon-adjacent labels, $(2,1)$ and $(0,1)$,
is two, giving $L(2,1)=\mathbb{RP}^3$. The axis-axis corner and the
asymptotic pair have determinant one, giving a smooth corner and
spherical infinity.
The spatial components of Eq.~\eqref{eq:lens} give a quadratic for
$a_2a_3$ at fixed $a_1$ while the time component gives a cubic equation for $\beta$.

\textit{Regularity and causality.}
The rod conditions alone do not ensure regularity. We also require a
real, nonsingular Lorentzian exterior with $g^{TT}<0$, smooth axes and
gauge patches, a regular non-degenerate horizon, and asymptotic flatness.
We present the exact geometric checks for a reference solution, with
numerical checks for a larger family in the SM. The reference parameters are
\begin{align}
 (x_0,x_1,x_2,x_3)&=(-3,-1,\tfrac14,2),\notag\\
 (Y,d,a_1)&=(\tfrac1{10},-14,\tfrac58),\notag\\
 (a_2/\ii,a_3/\ii,\beta)&\simeq(0.46991,1.87628,-0.56899).
 \label{eq:member}
\end{align}
The imaginary auxiliary parameters $a_2,a_3$ compensate the seed
square-root phases on this branch, yielding real fields. We also verify that all fifteen Einstein and
five Maxwell-Chern-Simons components of the equation are obeyed.

For the reference solution we rescale time by $\tau=t/R_d$, with
$R_d=\sqrt{32604}$. Setting $\dd u=\dd v=0$ in Eq.~\eqref{eq:fields}
gives the metric $g_{AB}^{(\tau)}$ along the three Killing directions
$A,B\in\{\tau,\phi,\psi\}$. For this block and the determinant of
the full five-dimensional metric we find
\begin{equation}
 \chi=\frac{C}{\delta^2},\qquad
 g_{AB}^{(\tau)}=\frac{N_{AB}}{\delta^2C^2},\qquad
 \det g^{(\tau)}=-\frac{R_d^2C^2}{\delta^8}.
 \label{eq:polys}
\end{equation}
Here $C$ and $N_{AB}$ are the polynomials obtained by
cancelling the overall common factors. Their degrees in $(u,v)$ are
at most $(2,2)$ and $(6,6)$, respectively (see the SM).
To test causality, we transform the inverse metric to the
$(T,\Phi,\Psi)$ coordinates. After the same type of simplification,
its $TT$ component takes the form
\begin{equation}
 g^{TT}=\frac{\mathcal N_T(u,v)}{\alpha^2C
 (u-x_2)(u-x_3)(v-x_0)(v-x_2)(v-x_3)}.            \label{eq:time}
\end{equation}
The numerator $\mathcal N_T$ is a polynomial of degree at most $(4,5)$
in $(u,v)$, constructed explicitly in the SM.
We bound the two relevant polynomials using their tensor-product
Bernstein coefficients (see SM):
\begin{equation}
 C>23,\qquad -\mathcal N_T>303
 \quad\text{on }[-3,-1]\times[-1,\tfrac14].       \label{eq:positive}
\end{equation}
This rectangle covers the entire exterior modulo the Killing symmetries.
Its edges are the axes and horizon, and $(-1,-1)$ is infinity.
The nonnegative Bernstein weights make each polynomial a weighted
average of its coefficients, extending the bounds to the whole rectangle.
Together with Eq.~\eqref{eq:polys}, they keep the metric analytic and
nondegenerate in the open exterior. Its Lorentzian signature at infinity
therefore cannot change.
The denominator in Eq.~\eqref{eq:time} is positive, giving $g^{TT}<0$.
Thus $T$ is a global time function, proving stable causality and excluding
closed timelike curves. The analytic, nondegenerate metric also excludes
curvature singularities there. We treat the boundaries separately below.

Exact boundary identities give smooth polar Cartesian charts with
the $2\pi$ periods above. The horizon generator is
$\xi=\partial_T+\Omega_i\partial_i$, where $i=\Phi,\Psi$ is summed
and $\Omega_i$ are angular velocities. We show that the surface
gravity is positive and explicitly construct in the SM ingoing coordinates 
past the horizon.

We verify that the Maxwell field is smooth on the axes and across
the horizon. At infinity, the geometry approaches five-dimensional
Minkowski space, with $g_{TT}\to-1$, fixing the normalization of time
used below. The SM gives the gauge patches and asymptotic expansion.

\textit{Physical properties.}
We determine the angular velocities $\Omega_i$ from $g_{Ti}+g_{ij}\Omega_j=0$ on $H$ and
$\kappa_H$, the surface gravity, from the regular horizon chart given in the SM. Defining $P$ as the constant
coordinate matrix $\dd(t,\phi,\psi)^{\mathsf T}=P\,\dd(T,\Phi,\Psi)^{\mathsf T}$,
the horizon area, temperature and entropy are
\begin{align}
 A_H&=\frac{2\pi^2|\det P|(x_3-x_2)(x_1-x_0)}{\kappa_H},\notag\\
 T_H&=\frac{\kappa_H}{2\pi},\qquad S=\frac{A_H}{4G_5}.
 \label{eq:horizon}
\end{align}
We read off the Arnowitt-Deser-Misner (ADM) mass and angular
momenta and the electric charge from the asymptotic fields.
Writing $[\cdot]_\infty$ for evaluation at $u=v=x_1$, and
setting $k_\infty=4[C]_\infty/G'(x_1)$, with $A^{(o)}$ the potential
vanishing at infinity, the charges are
\begin{align}
 G_5M&=\frac{3\pi k_\infty}{8}[\partial_v g_{TT}]_\infty,&
 G_5Q&=-\frac{\pi k_\infty}{4}[\partial_v A_T^{(o)}]_\infty,\notag\\
 G_5J_\Phi&=-\frac{\pi k_\infty}{4}[\partial_v g_{T\Phi}]_\infty,&
 G_5J_\Psi&=\frac{\pi k_\infty}{4}[\partial_u g_{T\Psi}]_\infty.
 \label{eq:charges}
\end{align}
Here $\partial_v$ acts along $u=x_1$ and $\partial_u$ along $v=x_1$.
The components are those of Eq.~\eqref{eq:fields} in the $(T,\Phi,\Psi)$
basis. The SM gives their derivation and reference values.
In Section S5.3 of the SM we prove that both ADM angular momenta
are nonzero for every regular lens of our general solution, including in
the BPS and non-BPS extremal limits.
We normalize the total electric charge such that $Q=(16\pi G_5)^{-1}\int_{S^3_\infty}\star F$. The SM also gives the horizon Komar and Page charges, the disc
potential $\Phi_D=-A^{(o)}(2\partial_\Phi+\partial_\Psi)|_D$,
and its thermodynamic conjugate $\mathcal Q_D$~\cite{klfirstlaw}.
With electric horizon potential $\Phi_e=-\xi\cdot A^{(o)}|_H$,
the first law and Smarr relation are
\begin{align}
 \dd M&=T_H\dd S+\Omega_i\dd J_i+\Phi_e\dd Q
                    +\mathcal Q_D\dd\Phi_D,\notag\\
 2M&=3T_HS+3\Omega_iJ_i+2\Phi_eQ+\mathcal Q_D\Phi_D.
 \label{eq:firstlaw}
\end{align}
We check both relations at several family members (see SM).

\textit{Extremal limits.}
We consider two types of extremal limit, supersymmetric and
nonsupersymmetric, and take them in that order.
For the BPS limit, we write $h=x_2$ and set $a_1=-1+\epsilon$ and
$h=2-\nu\epsilon$, with $\nu>0$. We solve the rod equations along
the branch with $\beta=-1+B\epsilon+O(\epsilon^2)$, $B>0$, while
keeping $Y,d$ finite. The SM specifies their variation and the constants
$\nu,B$ on the path from the reference solution.
Because $\alpha=1-\beta^2\to0$, we expand the fields before taking
$\epsilon\to0^+$.

We first express both fields in the normalized $(T,\Phi,\Psi)$ frame
and subtract the constant asymptotic gauge potential. All divergent
terms in their expansions cancel. We then transform the finite terms
to two-centre Gibbons-Hawking coordinates, where the full metric and
Maxwell potential agree exactly with the known BPS $L(2,1)$
lens~\cite{kl14}. The SM gives the coordinate and parameter maps and
the exact component identities for this path. At the endpoint,
$T_H=\Omega_\Phi=\Omega_\Psi=0$, and the solution saturates the BPS bound
$M=\sqrt3Q$.

These solutions also admit an extremal nonsupersymmetric regime.
We again merge two roots of $G(z)$ in Eq.~\eqref{eq:fields}
by taking $h=x_2\to x_3=2$, now with $\beta\to\beta_*$
and $|\beta_*|<1$. For the solution below, the temperature
vanishes, the horizon area remains finite and nonzero,
both angular velocities remain nonzero, and $M>\sqrt3Q$.
The limiting metric and gauge field in canonical coordinates are
\begin{align}
 \dd s_*^2&=\frac{N^*_{AB}\,\dd X^A\dd X^B}{\delta^2C_*^2}
 \notag\\
 &\quad+\frac{C_*}{\delta^2}
 \left[-\frac{\dd u^2}{G_*(u)}+\frac{\dd v^2}{G_*(v)}\right],\notag\\
 A_*^{(o)}&=\frac{\sqrt3}{C_*}p_A^*\,\dd X^A.
 \label{eq:nonbps-fields}
\end{align}
Here stars label the extremal limit and $G_*(z)=(z+3)(z+1)(z-2)^2$.
The SM and ancillary files give the polynomials $C_*,N^*_{AB},p_A^*$
for an explicit member. We establish its exterior and horizon regularity
in the SM.

This example belongs to a broader extremal family parametrized by
$Y,d$, the limiting charging parameter $\beta_*$, and the overall size.
Numerically varying these parameters, we find that both angular
momentum magnitudes can increase at fixed $M,Q$ and spin ratio,
while the disc potential changes.
Thus a non-BPS lens at zero temperature need not have maximal spin.
With the disc potential also fixed, the tested near-extremal paths
support local maxima of both spin magnitudes at extremality.
The SM gives these checks and additional extremal branches.

\textit{Entropy competition.}
We now compare our lenses with the asymptotically flat, ungauged
charged rotating black hole of Ref.~\cite{cclp05}, denoted CCLP,
whose horizon is $S^3$. We define the reduced charge, spins, area and spin ratio by
\begin{align}
 e&=\frac{\sqrt3Q}{M},\qquad
 j_i=\sqrt{\frac{27\pi}{32}}\frac{G_5J_i}{(G_5M)^{3/2}},\notag\\
 a_H&=\frac3{16}\sqrt{\frac3\pi}\frac{A_H}{(G_5M)^{3/2}},
 \qquad \rho=\frac{J_\Phi}{J_\Psi}.
 \label{eq:reduced}
\end{align}
We work in the microcanonical ensemble at fixed mass $M$, electric
charge $Q$ and angular momenta $J_\Phi,J_\Psi$, allowing both topologies.
We first match $(e,\rho,j_\Psi)$,
then rescale each solution to the same $M$. Equation~\eqref{eq:reduced}
then fixes the same $Q,J_\Psi$ and $J_\Phi=\rho J_\Psi$.
Their entropy ratio is $S_L/S_C=a_{H,L}/a_{H,C}$, where $L,C$ label
the lens and CCLP. The CCLP black hole has no exterior disc
and no corresponding $\Phi_D$ to match~\cite{klfirstlaw}.

\begin{figure}[t]
\centering
\sbox{\entropyfigure}{\includegraphics[width=\columnwidth]{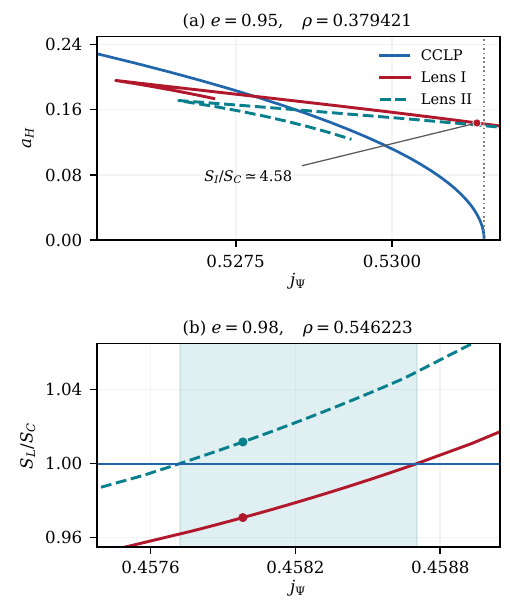}}
\typeout{PRL-ENTROPY-WIDTH=\the\wd\entropyfigure}
\typeout{PRL-ENTROPY-HEIGHT=\the\dimexpr\ht\entropyfigure+\dp\entropyfigure\relax}
\usebox{\entropyfigure}
\caption{Finite-temperature competition at matched ADM charges.
(a) Area at $e=0.95$, $\rho=0.379421$, for lens sections
$d=-4.684673$ (I) and $-8$ (II). At the marked point, $S_I/S_C\simeq4.58$.
The dotted line marks the CCLP bound.
(b) Entropy ratios at $e=0.98$, $\rho=0.546223$, for sections
$d=-3.034530$ (I) and $-3.2$ (II). In the shaded interval, lens I
has lower entropy than CCLP, while lens II has higher entropy.
Curves connect numerically checked solutions. We reverse both angular
coordinates, $(\Phi,\Psi)\mapsto(-\Phi,-\Psi)$, to display positive
angular momenta, using the same convention for lenses and CCLP (see the SM).}
\label{fig:entropy}
\end{figure}

Figure~\ref{fig:entropy} shows two lens families, I and II, at each
$(e,\rho)$, holding $d$ constant along each curve.
At the marked point on curve I in panel (a), $S_I/S_C\simeq4.58$.
At the same charges lens II has $S_{II}/S_C\simeq4.50$.
In panel (b), lens II exceeds CCLP where lens I has lower entropy,
enlarging the region where lenses are preferred.
Varying $\Phi_D$ at the conserved charges of the marked point in
Figure~\ref{fig:entropy}(a) gives a local entropy maximum with
$S_L/S_C\simeq4.63$, where $\mathcal Q_D=0$~(see the SM).

For a different choice of conserved charges, we find two lenses
with the same $M,Q,J_\Phi,J_\Psi,\Phi_D$ to numerical precision
but different areas. They differ in the magnetic flux $\Phi_B$
through the disc $D$~\cite{a15} and in their rod lengths,
consistently with the uniqueness theorems~\cite{ah10,a15,akk22}
(see the SM).

\begin{figure}[t]
\centering
\sbox{\extremalentropyfigure}{\includegraphics[width=\columnwidth]{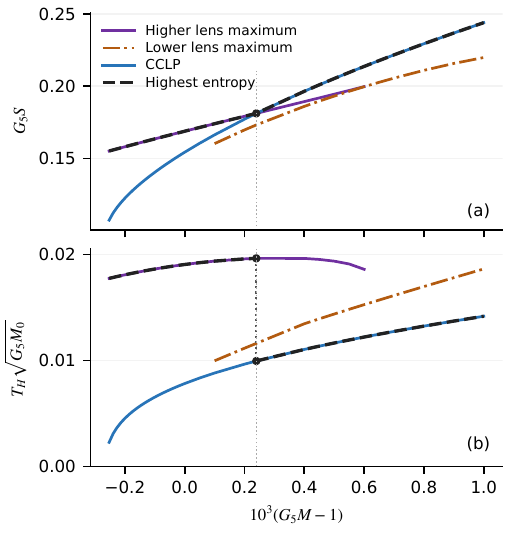}}
\typeout{PRL-EXTREMAL-WIDTH=\the\wd\extremalentropyfigure}
\typeout{PRL-EXTREMAL-HEIGHT=\the\dimexpr\ht\extremalentropyfigure+\dp\extremalentropyfigure\relax}
\usebox{\extremalentropyfigure}
\caption{Entropy comparison at fixed $Q,J_\Phi,J_\Psi$, varying $M$.
We set $G_5M_0=1$, where $M_0$ is the mass of the extremal lens
with $G_5Q\simeq0.576796$, $G_5J_\Phi\simeq0.204510$ and
$G_5J_\Psi\simeq0.228777$.
(a) Two local lens maxima and CCLP. Dashed black follows the highest
entropy among these branches at each mass. (b) Corresponding temperatures.
At $G_5M_c\simeq1.00023941$, entropy is continuous but its mass slope
and the selected temperature jump. The lens curves show the mass ranges explored numerically.}
\label{fig:mass-envelope}
\end{figure}

A non-extremal lens can have higher entropy than both an extremal
lens and CCLP at the same conserved charges. At $M=M_0$ in
Figure~\ref{fig:mass-envelope}, we find $S_L/S_C\simeq0.747$ for
the non-BPS extremal lens and $S_L/S_C\simeq1.094$ for a
non-extremal lens in the same family (see the SM).

For the charge choice in Figure~\ref{fig:mass-envelope}, we vary $M$
at fixed $Q,J_\Phi,J_\Psi$. At each mass, we search for local maxima
of the lens entropy over the remaining parameters, allowing $\Phi_D$
to vary. Among the branches found, the preferred solution changes
from CCLP to a lens as $M$ decreases through $M_c$. The entropy is
continuous, but its mass derivative jumps, supporting a first-order
microcanonical transition. The SM describes the searches
for competing solutions in both comparisons. At the crossing, we have
significant numerical evidence that the preferred lens maximises
the entropy within our family, although we have not proved this.

\textit{Discussion.} Non-extremal lenses are entropically preferred over CCLP black holes in part of
the common $(M,Q,J_\Phi,J_\Psi)$ domain. Comparing the highest entropies
found gives numerical evidence for a first-order transition.
Establishing global dominance against other solution families and
comparing different ensembles remain open problems. The physical properties of these spacetimes also deserve further investigation. In the SM, we have shown that the reference solution has an inner horizon and constructed a Kruskal extension that reveals a global structure similar to four-dimensional Kerr black holes. It would be interesting to show that this extension is maximal using methods developed for black ring extensions~\cite{cc10}.

In the SM we find no regular vacuum limit of our solutions, consistent
with the balance obstructions for the simplest $L(n,1)$ rod
structure~\cite{lt21}. We also point out the existence of a newer algebraic obstruction for non-extremal vacuum lenses with multiple angular momenta \cite{irsi26} and in addition include our extension of these arguments to extremal vacuum $L(n,1)$ horizons under additional near-horizon and global assumptions. After searching for vacuum $L(n,p)$ solutions without success, we conjecture that regular stationary, biaxisymmetric,
asymptotically flat vacuum black lenses do not exist even with additional axis rods. In addition, we have not found a regular Einstein-Maxwell limit. It would be interesting to understand whether another construction could lead to a regular Einstein-Maxwell black lens.

We envisage further non-extremal $L(n,1)$ families,
both connected to BPS solutions~\cite{tn16} and without a BPS
endpoint. For lens spaces $L(n,p)$ inequivalent to $L(n,1)$, the
supersymmetric classification rules out a regular asymptotically flat,
biaxisymmetric BPS endpoint~\cite{bl19}. It does not exclude
nonsupersymmetric solutions. A non-extremal lens surrounded by a rotating ring, akin to the black Saturn~\cite{ef07,a26saturn}, complementing known BPS
multi-lens geometries~\cite{to17,bl19} would be a natural next step.

Finally, we show that a known complex supersymmetric black lens
saddle of the gravitational index~\cite{crt25,beim25} can be
obtained as a limit of our non-extremal, nonsupersymmetric
solutions by analytically continuing their parameters.
The thermal period remains finite in this limit.
Within the supersymmetric family, we recover the real extremal
BPS lens at fixed $\Phi_D$ as the thermal period diverges
(see the SM).

\paragraph*{Acknowledgements.}
J. Armas is partly funded by the Dutch Institute for Emergent Phenomena (DIEP) cluster
at the University of Amsterdam via the DIEP programme Foundations and Applications of
Emergence (FAEME) and the national NWA-ORC 2023 consortium EAAS. 

\paragraph*{Data availability.}
All files will be made available at
\mbox{\href{https://jacomearmas.org/research/blacklens/}{jacomearmas.org/research/blacklens/}}.

\paragraph*{AI Use Disclosure.}
OpenAI Codex (GPT-6 Astra) and Claude Code (Fable 5.1) assisted with scientific drafting,
computational code, and figure preparation.

\clearpage
\let\addcontentsline\lensAddContentsLine
\onecolumngrid
\makeatletter
\onecolumn@grid@setup
\let\set@footnotewidth\set@footnotewidth@one
\let\compose@footnotes\compose@footnotes@one
\makeatother
\setcounter{page}{1}
\renewcommand{\thepage}{S\arabic{page}}
\setcounter{section}{0}
\setcounter{equation}{0}
\setcounter{figure}{0}
\setcounter{table}{0}
\renewcommand{\thesection}{S\arabic{section}}
\renewcommand{\thesubsection}{\thesection.\arabic{subsection}}
\renewcommand{\thesubsubsection}{\thesubsection.\arabic{subsubsection}}
\numberwithin{equation}{section}
\renewcommand{\thefigure}{S\arabic{figure}}
\renewcommand{\thetable}{S\arabic{table}}
\renewcommand{\theHsection}{supplement.\arabic{section}}
\renewcommand{\theHequation}{supplement.\arabic{section}.\arabic{equation}}
\renewcommand{\theHfigure}{supplement.\arabic{figure}}
\renewcommand{\theHtable}{supplement.\arabic{table}}
\fontsize{11pt}{13.6pt}\selectfont
\setlength{\emergencystretch}{2em}
\allowdisplaybreaks[2]
\setcounter{tocdepth}{1}
\setcounter{secnumdepth}{3}
\makeatletter
\renewcommand{\p@subsection}{}
\renewcommand{\p@subsubsection}{}
\renewcommand{\l@section}[2]{\@dottedtocline{1}{0pt}{2.8em}{#1}{#2}}
\let\l@subsection\@gobbletwo
\let\l@subsubsection\@gobbletwo
\let\l@paragraph\@gobbletwo
\let\l@subparagraph\@gobbletwo
\let\l@title\@gobbletwo
\let\l@abstract\@gobbletwo
\renewcommand{\tocdepth@munge}{}
\renewcommand{\tocdepth@restore}{}
\renewcommand{\tableofcontents}{\begingroup\let\addcontentsline\@gobblethree\section*{Contents}\endgroup\begingroup\small\@starttoc{toc}\endgroup}
\makeatother
\begin{center}
{\large Supplemental Material for\par}
\medskip
{\Large\bfseries A non-extremal Black Lens in Minimal Supergravity\par}
\end{center}
\begin{quote}
This supplement explains how we construct a regular non-extremal
$L(2,1)$ black lens and use its deformations to study nonuniqueness,
extremality and entropy. Section~\ref{proposal:construction} generates
the charged fields and imposes the angular identifications that give
the lens topology. Section~\ref{proposal:reference} begins with an exact
reference solution, establishes its exterior regularity, and follows
its continuation through the outer and inner horizons. It then extends
the solution to a broader family through scale and shape deformations.
Section~\ref{proposal:charges} computes the conserved charges and
magnetic data entering the first law. These quantities allow us to
reconstruct solutions from physical inputs and exhibit nonuniqueness
in Section~\ref{proposal:inverse}. Section~\ref{proposal:extremal}
constructs the BPS and non-BPS extremal limits, computes their
charges and shows why both ADM angular momenta must be nonzero
throughout this family, including at extremality.
Section~\ref{proposal:entropy}
compares the entropies of lenses and spherical black holes at
the same conserved charges. Section~\ref{proposal:limits}
examines the vacuum, Einstein-Maxwell and collapse limits and
constructs a Euclidean saddle by complex continuation.
The generating functions, charge formulae and extremal parameter maps
are given alongside the calculations that use them.
Section~\ref{proposal:algebra} explains how to evaluate the three
reference solutions and locates the calculations and numerical checks
for each section.

\end{quote}
\tableofcontents
\vspace{-\baselineskip}
\newcommand{\letterref}[2]{\ifcsname r@#1\endcsname\ref{#1}\else#2\fi}
\newcommand{\lettereq}[2]{\ifcsname r@#1\endcsname\eqref{#1}\else(#2)\fi}

\newcommand{\smfile}[1]{\hyperlink{smfile#1}{\textup{F#1}}}
\section{Construction of the non-extremal lens}\sectionlabel{proposal:construction}\sectionlabel{sm:sec:verification-scope}

In this section we construct the charged fields and impose the angular identifications on the parameters
that give a lens horizon. We then select an exact reference member and fix the coordinates and gauge used below.
The self-contained Mathematica notebook~\smfile{1} evaluates the metric,
Maxwell field, charges and thermodynamic quantities for the non-extremal,
BPS and extremal non-BPS reference solutions. The numbered links
throughout the supplement lead to the corresponding calculations
in Section~\ref{sm:sec:ancillary}.

\subsection{Generating the charged fields}

We first construct the local fields, leaving the axis conditions free.
The starting point is the six-dimensional vacuum seed of Ref.~\cite{fp12}.
A transformation with two solitons and one antisoliton introduces three
additional parameters. Reduction along a spacelike circle gives a
five-dimensional solution with one gauge field. We extend it to three
gauge fields using Ref.~\cite{fp14}, apply the electric charging
transformations, and identify the three fields to obtain minimal supergravity. The lens arises when we impose its angular lattice
on these fields, instead of the conditions that select a black ring.%
\footnote{\sectionlabel{sm:sec:literature}Direct solitonic dressing within
minimal supergravity instead uses a seven-dimensional matrix
representation and Lax pair~\cite{fjrv10}. The $G_{2(2)}$-charged ring
of Ref.~\cite{bc07} retains a Dirac-Misner string. The three-charge
ring of Ref.~\cite{gs10} generally retains one as well. The latter
uses the related $SO(4,4)$
method for $U(1)^3$ supergravity, which admits a $G_{2(2)}$
restriction~\cite{gs08}.}

\paragraph{Seed and transformation.}
We use Killing coordinates $x^a=(t,\phi,\psi,w)$ and coordinates
$(\bar u,\bar v)$ on the remaining two-dimensional space. In this
subsection $b,c,\mu,k$ denote the seed parameters, with $k$ setting its
length scale. We define
\begin{align}
 G_c(z)&=(1-z^2)(1+cz)~,~ \varrho^2=-\frac{4k^4G_c(\bar u)G_c(\bar v)}{(\bar u-\bar v)^4}~,~z_{\rm W}=\frac{k^2(1-\bar u\bar v)(2+c\bar u+c\bar v)}
                         {(\bar u-\bar v)^2},\notag\\
 A_s&=\frac{1+b\bar v}{1+b\bar u}~,~
 B_s=\frac{1-\mu\bar v}{1-\mu\bar u}.
 \label{sm:eq:construction-seed-coordinates}
\end{align}
Here $(\varrho,z_{\rm W})$ are Weyl coordinates. The two functions
\begin{equation}
 \omega_t=k\sqrt{\frac{2b(b-c)(1+b)}{1-b}}
                  \frac{1+\bar v}{1+b\bar v}~,~
 \omega_w=k\sqrt{\frac{2\mu(\mu+c)(1-\mu)}{1+\mu}}
                  \frac{1+\bar v}{1-\mu\bar v}~,
\end{equation}
give the off-diagonal entries of the seed. In inverse scattering, a
point $z_{\rm W}=z_i$ on the Weyl axis determines two spectral pole
trajectories, the roots of
$\lambda^2+2(z_{\rm W}-z_i)\lambda-\varrho^2=0$.
On the real seed patch $0<c<1$, $k>0$, $-1<\bar u<1$,
$-1/c<\bar v<-1$, the soliton root is
$\mu_i=\sqrt{\varrho^2+(z_{\rm W}-z_i)^2}-(z_{\rm W}-z_i)$,
and the antisoliton root is $-\varrho^2/\mu_i$.
The three endpoint positions are $(z_1,z_2,z_3)=(-ck^2,ck^2,k^2)$.
Substituting the Weyl-coordinate transformation gives
\begin{align}
 \mu_1&=-\frac{2k^2(1-\bar u)(1+\bar v)(1+c\bar v)}
                         {(\bar u-\bar v)^2}~,~\mu_2=-\frac{2k^2(1-\bar u)(1+\bar v)(1+c\bar u)}
                         {(\bar u-\bar v)^2}~,\notag\\
                         \mu_3&=-\frac{2k^2(1-\bar v^2)(1+c\bar u)}
                         {(\bar u-\bar v)^2}~,~
 q_s=\frac{\mu_1\mu_3}{\mu_2}.
\end{align}
The subscripted $\mu_i$ are functions of position, distinct from the
seed parameter $\mu$. In the order $(t,\phi,\psi,w)$, the auxiliary
seed block used in the transformation is
\begin{equation}
 g_0=\begin{pmatrix}
 A_s&A_s\omega_t&0&0\\
 A_s\omega_t&A_s\omega_t^2-q_s/A_s&0&0\\
 0&0&-B_s\omega_w^2+q_s/B_s&-B_s\omega_w\\
 0&0&-B_s\omega_w&-B_s
 \end{pmatrix}.
 \label{sm:eq:construction-seed-block}
\end{equation}
To add rotation parameters, we use the inverse-scattering transformation
of Ref.~\cite{fp12}. The generating matrix $\Psi_0(\lambda)$ solves the
linear system associated with the seed vacuum equations, with $\lambda$
the spectral parameter.
Each added pole carries a constant four-component row vector $m_{0i}$.
Its components specify which Killing directions enter the pole's
contribution to the metric. In the order $(t,\phi,\psi,w)$, we take
\begin{gather}
 (\nu_1,\nu_2,\nu_3)=(\mu_1,-\varrho^2/\mu_2,\mu_3)~,~
 m_{01}=(0,p_1,1,0)~,~ m_{02}=(p_2,0,0,1)~,~
 m_{03}=(0,p_3,1,0)~.
 \label{sm:eq:construction-poles-vectors}
\end{gather}
These are the pole and vector choices of Ref.~\cite{fp12}: two solitons
mix the $\phi,\psi$ directions, while the antisoliton mixes $t,w$.
An overall rescaling of each vector cancels from the transformed metric,
so the ratios $p_i$ supply the three independent parameters.
To evaluate the generating matrix explicitly, we write
\begin{equation}
 P_\lambda=\frac{(\varrho^2/\mu_1+\lambda)
                      (\varrho^2/\mu_3+\lambda)}{\lambda^2}~,~
 D(\lambda)=\operatorname{diag}\left(
 -\frac{\mu_2-\lambda}{\lambda},-P_\lambda,P_\lambda,
 \frac{\mu_2-\lambda}{\lambda}\right),
\end{equation}
and define
\begin{equation}
 C_{\rm gen}(\lambda)=
 \begin{pmatrix}
 \lambda-\dfrac{\varrho^2}{A_s\mu_2}
       +\dfrac{A_s\varrho^2\omega_t^2}{\mu_1\mu_3}
 &-\dfrac{A_s\varrho^2\omega_t}{\mu_1\mu_3}&0&0\\[2mm]
 -A_s\mu_2\omega_t&\lambda+A_s\mu_2&0&0\\[1mm]
 0&0&\lambda+B_s\mu_2&-B_s\mu_2\omega_w\\[1mm]
 0&0&-\dfrac{B_s\varrho^2\omega_w}{\mu_1\mu_3}
 &\lambda-\dfrac{\varrho^2}{B_s\mu_2}
       +\dfrac{B_s\varrho^2\omega_w^2}{\mu_1\mu_3}
 \end{pmatrix}.
\end{equation}
Writing $I_4$ for the four-dimensional identity matrix, the inverse
generating matrix is
\begin{equation}
 \Psi_0^{-1}(\lambda)
       =D(\lambda)\,[2\lambda I_4-C_{\rm gen}(\lambda)]~.
 \label{sm:eq:construction-generating-inverse}
\end{equation}
This fixes the spectral convention with the pole choices in
Eq.~\eqref{sm:eq:construction-poles-vectors}.\footnote{The constant part of
$C_{\rm gen}$ enters with the opposite sign to what is given in Ref.~\cite{fp12}. The procedure here fixes that sign using the
Lax equations.} To evaluate the transformation, we first dress the constant vectors
with the seed generating matrix and form
\begin{equation}
 m_i=m_{0i}\Psi_0^{-1}(\nu_i)~,~
 \Gamma_{ij}=\frac{m_i g_0m_j^{\mathsf T}}
                         {\varrho^2+\nu_i\nu_j}~,~
 n_i=\frac{m_i g_0}{\nu_i}~,
\end{equation}
where $i,j=1,2,3$ and the $n_i$ are rows of a $3\times4$ matrix $n$.
The transformed Killing block is
\begin{equation}
 K^{(6)}=-g_0+n^{\mathsf T}\Gamma^{-1}n~.
 \label{sm:eq:construction-dressing}
\end{equation}
The overall sign converts the auxiliary seed convention to signature
$(-+++++)$, and the resulting block satisfies
$\det K^{(6)}=-\varrho^2$.
This determines the metric along the four Killing directions.
We write the remaining metric as
$f_{\rm B}(d\varrho^2+dz_{\rm W}^2)$ and define
$U=\varrho(\partial_\varrho K^{(6)})(K^{(6)})^{-1}$ and
$V=\varrho(\partial_{z_{\rm W}}K^{(6)})(K^{(6)})^{-1}$.
The remaining vacuum equations are
\begin{equation}
 \partial_\varrho\log f_{\rm B}
 =-\frac1{\varrho}+\frac{\tr(U^2-V^2)}{4\varrho}~,~
 \partial_{z_{\rm W}}\log f_{\rm B}
 =\frac{\tr(UV)}{2\varrho}~.
 \label{sm:eq:construction-base-quadratures}
\end{equation}
For this transformation, their integral multiplies the factor at
$p_i=0$ by $\det\Gamma(p)/\det\Gamma(0)$.
The pole-dependent factors cancel in this ratio because the pole
positions are held fixed. Transforming the two-dimensional part back
to $(\bar u,\bar v)$ gives
\begin{align}
 ds_6^2={}K^{(6)}_{ab}\,dx^a dx^b+\frac{2k^2(1+b\bar u)(1-\mu\bar v)}{(\bar u-\bar v)^2}
 \frac{\det\Gamma(p)}{\det\Gamma(0)}
 \left[\frac{d\bar u^2}{G_c(\bar u)}
                    -\frac{d\bar v^2}{G_c(\bar v)}\right].
 \label{sm:eq:construction-six-metric}
\end{align}
In the denominator, $\Gamma(0)$ is evaluated with all three $p_i=0$
and the same seed parameters.
The seed reconstruction and the check of the Lax equations are given in \smfile{2}.

\paragraph{Reduction and extension to three gauge fields.}
We now take the Killing coordinate $w$ to be periodic and reduce along
its orbits. Writing $g^{(6)}_{AB}$ for the components of
Eq.~\eqref{sm:eq:construction-six-metric}, the squared norm of
$\partial_w$ is $h_w=g^{(6)}_{ww}=K^{(6)}_{ww}$, which must be
positive for a spacelike reduction. Completing the square gives
\begin{equation}
 ds_6^2=h_w^{-1/3}ds_5^2+h_w(dw+A^1)^2~.
 \label{sm:eq:construction-kk-ansatz}
\end{equation}
Thus $g^{(5)}$ is the five-dimensional Einstein-frame metric, $A^1$
is the gauge potential from the mixed $wi$ components, and $h_w$
determines the scalar measuring the circle size.
To embed these fields in $U(1)^3$ supergravity, we use its three
gauge potentials $A^I$ and scalar fields $\Phi_I$, constrained by
$\Phi_1+\Phi_2+\Phi_3=0$. With $i,j$ labeling the five coordinates
$(t,\phi,\psi,\bar u,\bar v)$, the reduction reads
\begin{align}
 g^{(5)}_{ij}=h_w^{1/3}
 \left(g^{(6)}_{ij}-\frac{g^{(6)}_{wi}g^{(6)}_{wj}}{h_w}\right)~,~
 A^1_i=\frac{g^{(6)}_{wi}}{h_w}~,~
 A^2=A^3=0~,~(\Phi_1,\Phi_2,\Phi_3)=\frac{\log h_w}{3}(2,-1,-1)~.
 \label{sm:eq:construction-reduction}
\end{align}
Only $A^1$ is nonzero at this stage. The two other gauge potentials
vanish, and the three constrained scalars depend on the single
function $h_w$.

To introduce the other two gauge fields, we use the parameter
symmetrization of Ref.~\cite{fp14}. This is expressed in a chart with
four finite roots, so we first rewrite the one-field solution using
the quartic
\begin{equation}
 G(z)=\prod_{i=0}^3(z-x_i).
 \label{sm:eq:quartic-root-polynomial}
\end{equation}
The new coordinates are $u,v$, and we order the roots as
$x_0<x_1<x_2<x_3$.
A M\"obius map moves the fourth root from infinity to $x_0$.
We denote the two additional parameters of the one-gauge-field
solution by $y_0,y_1$.
For example, writing $f(z)=1/(z-x_0)$, the cubic-root parameters are
$X_i=f(x_i)$ and $Y_\alpha=f(y_\alpha)$, with the corresponding soliton
rescaling
\begin{equation}
 a_i^{\rm cubic}=\frac{a_i}{x_i-x_0}
 \sqrt{\frac{(x_i-y_0)(x_i-y_1)}{(x_0-y_0)(x_0-y_1)}}~.
\end{equation}
The square-root branches must agree with those of the seed. The
$a_i^{\rm cubic}$ are the soliton parameters of the compact cubic
representation, not the bare vectors' $p_i$. The coordinates $u,v$
used from this point onward belong to the quartic-root chart.
The solution with only $A^1$ nonzero is the restriction
$y_2=y_3=x_0$ of the three gauge field family.
Following the symmetrization in Ref.~\cite{fp14}, we allow $y_2,y_3$
to vary independently. For example, the factor
$(u-x_0)^2(u-y_0)(u-y_1)$ in an angular inverse-metric numerator
becomes $\prod_{\alpha=0}^3(u-y_\alpha)$.
The other components must transform consistently under simultaneous
permutations of $(A^I,\Phi_I,y_I)$.
This gives the three-gauge-field family to which we apply the electric
charging transformations.

\paragraph{Electric charging and the minimal-supergravity fields.}
We next introduce the three electric parameters by the charging
construction of Ref.~\cite{fp14}. For each $I=1,2,3$, we uplift with
$A^I$ as the Kaluza-Klein potential. The other two potentials are
encoded in a six-dimensional two-form, which is transformed along
with the metric. A Lorentz boost mixes the time coordinate with the
compact coordinate. With rapidity $\delta_I$ and velocity
$\beta_I=\tanh\delta_I$, this change of coordinates is
\begin{equation}
 t=\cosh\delta_I\,t'+\sinh\delta_I\,w'~,~
 w=\sinh\delta_I\,t'+\cosh\delta_I\,w'~.
 \label{sm:eq:construction-boost}
\end{equation}
We then compactify $w'$ and reduce. Its mixed metric components give
the new electric potential through
$A^I_{t'}=g^{(6)}_{w't'}/g^{(6)}_{w'w'}$.
Repeating the uplift, boost and reduction with each gauge field in
turn gives the three charging parameters.
To obtain minimal supergravity we choose
\begin{equation}
 y_0=Y~,~ y_1=y_2=y_3=d~,~
 \beta_1=\beta_2=\beta_3=\beta~.
\end{equation}
We write $\alpha=1-\beta^2$. The scalar fields then vanish and the
potentials coincide. With the
normalization used in the letter, we set
\begin{equation}
 A^1=A^2=A^3=\frac{A}{\sqrt3}~,~ F=dA~.
\end{equation}
The construction now gives one metric and one Maxwell potential,
parametrized by the roots $x_i$, the three soliton parameters $a_i$,
$Y,d$ and the common charging parameter $\beta$. We next give explicit
expressions for these fields, before restricting the parameters by
the lens conditions.

\subsection{The explicit metric and Maxwell potential}\sectionlabel{sm:app:compact-stationary}
We give explicit expressions for the metric in Eq.~\lettereq{eq:fields}{2}
of the letter and its Maxwell potential. We first evaluate the coefficient
functions as finite sums, then assemble the charged fields in inverse-metric
form. Finally, we remove the coordinate denominators to obtain the
polynomial form used in the letter and in the regularity analysis.
We use the seed coordinates $(t,\phi,\psi,u,v)$. The exterior is
$x_0<u<x_1$, $x_1<v<x_2$, with horizon $v=x_2$ and infinity
$u=v=x_1$.

\sectionlabel{sm:app:aux}
We express the field coefficients through finite sums over pairs of roots.
This keeps their dependence on the seed parameters explicit without
expanding long rational expressions in $u,v$. Although the final solution has $y_0=Y$ and $y_1=y_2=y_3=d$, we keep
the four $y_i$ independent when evaluating the partial derivatives
in these expressions, and make the substitution afterward. 

Each pair selects two of the four roots $x_0,x_1,x_2,x_3$.
There are six such unordered pairs, labelled
$01,02,03,12,13,23$. We collect one quantity for each pair into a list
$p=(p_{01},p_{02},p_{03},p_{12},p_{13},p_{23})$.
The complementary pair
contains the other two root labels, so the complement of $01$ is $23$.
For any such list $p$, a bar selects the complementary entry and
angle brackets sum all six entries. The elementary functions of the
roots are

\begin{align*}
 \bar p_{ij}=p_{kl}~,~ \langle p\rangle=\sum_{i<j}p_{ij}~,~
 l_{ij}(z)=(z-x_i)(z-x_j)~,~ \Delta_{ij}=(x_i-x_j)^2~,~
 q_{ij}(z)=\sqrt{z-x_i}\sqrt{z-x_j}~,
\end{align*}
\begin{equation*}
 r_{ij}(u,v)=\frac{(u-x_i)(v-x_i)}{G'(x_i)}
            +\frac{(u-x_j)(v-x_j)}{G'(x_j)}.
\end{equation*}
We set $a_{0i}=a_i$ and $a_{ij}=-a_k$ when $i,j,k\in\{1,2,3\}$ are distinct.
The symbols $a,r,l,\Delta,q(z)$ denote the six-entry lists just
defined. To combine these factors in the coefficient sums, we multiply
and divide the lists entry by entry. For example,
$(ar)_{01}=a_{01}r_{01}$ and $\bar p_{01}=p_{23}$.
Each square root retains the sign or complex
phase chosen for the seed wherever it occurs in the field coefficients.
We multiply the individual roots as written, for example
$\sqrt{-1}\sqrt{-1}=-1$ when $\sqrt{-1}=\ii$.

For each parameter $y_i$, we need the scalar
$R_i=\prod_{r=0}^3\sqrt{x_r-y_i}$ and the six-entry list $q_i=q(y_i)$.
In particular, $(q_i)_{rs}=\sqrt{y_i-x_r}\sqrt{y_i-x_s}$:
the index $i$ selects a parameter, while $rs$ selects two roots.
We also form the following products, which enter the field coefficients:

\[
 Q_y=\prod_{i=0}^3q_i~,~
 \mathcal T=\frac1{\bar l(u)l(v)}-\frac{a^2}{l(u)\bar l(v)}~,
\]
Here $\mathcal T_e(u,v)$ denotes the entry of $\mathcal T$ for the root
pair $e$. Products of three lists are summed into scalars using
\[
 \mathfrak c(p,s,t)=\frac12\sum_{\substack{i,j,k=0\\i,j,k\ \text{distinct}}}^{3}
 p_{ij}s_{jk}t_{ki}~,~
 \mathfrak c_3(p)=\frac13\mathfrak c(p,p,p)~.
\]
The dependence on the three soliton parameters can be written as
repeated evaluations of a function at two coordinate pairs. For each
$i\in\{1,2,3\}$, let $j,k$ be the other two labels in this set.
The rational map $h_i$ exchanges $x_0$ with $x_i$ and $x_j$ with $x_k$.
The operator $S_i$ subtracts $a_i^2$ times the function evaluated at
$(h_i(v),h_i(u))$ from its value at $(u,v)$:
\begin{align*}
 h_i(z)&=\frac{(x_jx_k-x_0x_i)z+x_0x_i(x_j+x_k)-x_jx_k(x_0+x_i)}
                   {(x_j+x_k-x_0-x_i)z+x_0x_i-x_jx_k}~,\\
 (S_i f)(u,v)&=f(u,v)-a_i^2 f(h_i(v),h_i(u))~,~ S=S_1S_2S_3~.
\end{align*}
Thus $S=S_1S_2S_3$ applies all three rules. Some terms require only
two of them, with the choice depending on the root pair. For a list
$f$ of six functions, we denote these evaluations by $S'f$:
\[
 (S'f)_{0i}=S_jS_k f_{0i}~,~
 (S'f)_{ij}=S_iS_j f_{ij}\quad(i,j\ne0)~.
\]
These operators abbreviate finite sums in the explicit solution:
$S$ has at most eight terms and each component of $S'$ at most four.
They act on the coordinate-dependent functions inside the brackets.

We now define the auxiliary functions from which we obtain the
polynomial coefficients of the metric in Eq.~\lettereq{eq:fields}{2}
of the letter. In $H_{ij}$ and
$K_{ij}$, the labels $i,j$ select the parameters $y_i,y_j$, and
$k,l$ are the remaining two parameter labels. The angle-bracket sums
still run over the six root pairs defined above:
\begin{align}
 H_{ij}&=-S\left[\frac{(u-y_i)(u-y_j)(v-y_k)(v-y_l)}{\delta^2}\right]
       +\frac{\mathfrak c(ar,ar,\bar\Delta Q_y(1-a^2))}{\delta^2}~,\notag\\
 K_{ij}&=\left\langle q_iq_j\bar q_k\bar q_l\,
                    S'\left[\frac{ar}{\delta}\right]\right\rangle~,~
 Z=-S\left[\frac{\prod_{i=0}^3(v-y_i)}{G(v)}\right]
                    +\mathfrak c(ar,ar,\bar\Delta Q_y\mathcal T),\notag\\
 W&=-\left\langle\frac{ar}{\delta}Q_y
                S'\left[\frac{\delta^2}{l(u)l(v)}\right]\right\rangle
    +\frac{\delta}{G(u)G(v)}\prod_{m=0}^3G(y_m)\,
                     \mathfrak c_3\left(\frac{ar\Delta}{Q_y}\right)~,
 \label{sm:eq:explicit-basic-functions}
\end{align}
where $\delta=u-v$. The time-angle inverse-metric entries require the following functions.
In each derivative $\partial_{y_i}$ only $y_i$ varies, with the other
three parameters fixed. Setting $y_1=y_2=y_3=d$ before differentiating
with respect to $d$ would instead vary three parameters together.
We therefore take the indicated partial derivatives first:
\begin{align}
 \omega_i^\phi&=R_i\,\partial_{y_i}Z~,\notag\\*
 \omega_i^\psi&=\left\langle\frac{ar}{\delta}\bar q_i\prod_{j\ne i}q_j\,
     S'\left[\frac{\delta}{l(v)}\left(1-\frac{\delta}{l(u)}(u-y_i)\right)\right]
                  \right\rangle-\frac{\delta R_i}{G(u)G(v)}\prod_{j\ne i}G(y_j)\,
       \mathfrak c_3\left(\frac{ar\Delta}{\prod_{j\ne i}q_j}\right)~.
 \label{sm:eq:explicit-omega}
\end{align}
For direct evaluation of these derivatives,
\[
 \partial_{y_i}(Q_y)_{rs}
  =\frac{(Q_y)_{rs}}2\left(\frac1{y_i-x_r}+\frac1{y_i-x_s}\right)~,~
 \partial_{y_i}\prod_m(v-y_m)=-\prod_{m\ne i}(v-y_m)~.
\]
The angular Maxwell components are obtained from the functions
$\Omega_s^{ij}$. Here $s=\phi,\psi$, and the order of the parameter
labels matters: $\Omega_s^{01}$ and $\Omega_s^{10}$ are distinct.
Their expressions are
\begin{equation}
 \Omega_\phi^{ij}=\left\langle\frac{ar}{\delta}q_i\bar q_j\bar q_k\bar q_l
 S'\left[u-y_j-\frac{l(u)}{\delta}\right]\right\rangle~,~
  \Omega_\psi^{ij}=-R_i\partial_{y_i}H_{ij}~.
\end{equation}
The labels $k,l$ again select the two parameters other than $y_i,y_j$.

\sectionlabel{sm:sec:explicit}
After evaluating these functions and their parameter derivatives, we
set $y=(Y,d,d,d)$ and write $H=H_{01}$, $K=K_{01}$. A tilde
exchanges $u,v$. We combine the functions with the common charging
parameter $\beta$. As an intermediate step, we compute the coefficients
of the inverse metric:
\begin{align}
 \chi&=H-\beta^2\widetilde H+2\beta K~,~
 \mathcal B=\omega_0^\phi-3\beta^2\omega_1^\phi
              +\beta^3\widetilde\omega_0^\psi-3\beta\widetilde\omega_1^\psi,\notag\\
 \mathcal C&=-\omega_0^\psi+3\beta^2\omega_1^\psi
              -\beta^3\widetilde\omega_0^\phi+3\beta\widetilde\omega_1^\phi~,~
 \mathcal D=Z~,~\mathcal E=W~,~\mathcal F=-\widetilde Z,\notag\\
 \mathcal A&=\frac{\chi^3(u-v)^4/[G(u)G(v)]
       +\mathcal B^2\mathcal F-2\mathcal B\mathcal C\mathcal E
       +\mathcal C^2\mathcal D}{\mathcal D\mathcal F-\mathcal E^2}~.
 \label{sm:eq:inverse-numerators}
\end{align}
We denote the constant normalization of the $(u,v)$ metric by $C_0$.
The inverse Killing block and this two-dimensional metric are
\begin{equation}
 g^{AB}=\frac1\chi
 \begin{pmatrix}\mathcal A&\mathcal B&\mathcal C\\
 \mathcal B&\mathcal D&\mathcal E\\\mathcal C&\mathcal E&\mathcal F\end{pmatrix}~,~
 \dd s^2_{\mathrm{base}}=C_0\chi
          \left(\frac{\dd u^2}{G(u)}-\frac{\dd v^2}{G(v)}\right)~,~A,B=t,\phi,\psi~.\label{sm:eq:metric}
\end{equation}
On the exterior branch considered here, $\chi>0$, $G(u)<0$ and
$G(v)>0$, so a positive-definite base requires $C_0<0$.
We therefore choose $C_0=-1$.
The Maxwell potential is in turn
\begin{align}
 \frac{A_t}{\sqrt3}&=
 \frac{(1+\beta^2)K+\beta(H-\widetilde H)}{\alpha\chi}~,\notag\\
 \frac{A_s}{\sqrt3}&=\frac1\chi\left[
 \Omega_s^{10}-\beta^2\Omega_s^{01}+2\beta^2\Omega_s^{23}
 +\beta^3\widetilde\Omega_{\bar s}^{10}
 -\beta\widetilde\Omega_{\bar s}^{01}
 +2\beta\widetilde\Omega_{\bar s}^{23}\right]~,~s=\phi,\psi~.
 \label{sm:eq:gauge}
\end{align}
Here $\bar\phi=\psi$, $\bar\psi=\phi$. This bar differs from the
complementation of root pairs used in the coefficient sums above.

We next remove the coordinate denominators from the finite-sum functions
to obtain a polynomial representation of the same fields.
With $\delta=u-v$ as above and $\Lambda=G(u)G(v)$, we define
\begin{align}
 H_p=\delta^2H~,~ K_p=\delta^2K~,~Z_p=\Lambda Z~,~ W_p=\Lambda W~,\notag\\*
 \boldsymbol x=\delta^2(\Omega_\phi^{01}\dd\phi+
                                      \Omega_\psi^{01}\dd\psi)~,~
 \boldsymbol y=\delta^2(\Omega_\phi^{10}\dd\phi+
                                      \Omega_\psi^{10}\dd\psi).
 \label{sm:eq:compact-seed-polynomials}
\end{align}
These are four scalar polynomials and two one-forms whose four components
are also polynomials in $u,v$. Their coefficients are independent of
$\beta$ as we show in \smfile{2}.
The bidegrees of $H_p,K_p,\boldsymbol x,\boldsymbol y$ are at most $(2,2)$.
Those of $Z_p,W_p$ are at most $(4,4)$.
For a one-form we define instead
\begin{equation}
 \overline{\boldsymbol x}(u,v)=x_\psi(v,u)\dd\phi+
                               x_\phi(v,u)\dd\psi~,
 \label{sm:eq:compact-one-form-involution}
\end{equation}
and similarly for $\boldsymbol y$. In particular $\widetilde K_p=-K_p$
and $\widetilde W_p=-W_p$. The coefficients of the powers of $u,v$ in
these eight polynomials depend on the roots $x_i$, the parameters $Y,d$,
the soliton parameters $a_i$ and the four radicals
\begin{equation}
 \zeta_i=\sqrt{Y-x_i}\sqrt{d-x_i}~,~
 \zeta_i^2=(Y-x_i)(d-x_i)~,~ i=0,\ldots,3~.
 \label{sm:eq:seed-radical-relations}
\end{equation}
The individual square roots follow the same phase choices as in the
finite sums. We compare the compact polynomials with the independent
finite sums and verify the determinant, rotation and Maxwell identities in \smfile{2}.

We define the two scalar polynomials
\begin{equation}
 C=H_p-\beta^2\widetilde H_p+2\beta K_p~,~
 \mathcal J=H_p\widetilde H_p+K_p^2~,~ C=\delta^2\chi~,~
 \label{sm:eq:compact-CJ}
\end{equation}
and the one-form cubic in $\beta$
\begin{align}
 \boldsymbol R={}(H_p+3\beta K_p)\overline{\boldsymbol x}
 +(K_p-3\beta\widetilde H_p)\boldsymbol y-\beta^2(3H_p+\beta K_p)\overline{\boldsymbol y}
 +\beta^2(\beta\widetilde H_p-3K_p)\boldsymbol x~,~ \boldsymbol\omega=\boldsymbol R/\mathcal J~.
 \label{sm:eq:compact-rotation}
\end{align}
Inverting the Killing block in Eq.~\eqref{sm:eq:metric} and using these
polynomials gives the metric in Eq.~\lettereq{eq:fields}{2} of the letter.
In the following potential, $\partial_\beta$ holds the coordinates and
all seed data fixed, before imposing the charging equation or changing
to the canonical frame:
\begin{equation}
 A=\sqrt3\left[
 \frac{\beta}{1-\beta^2}\dd t
 +\frac{\partial_\beta C}{2C}(\dd t+\boldsymbol\omega)
 -\frac13\partial_\beta\boldsymbol\omega\right].
 \label{sm:eq:compact-generated-potential}
\end{equation}
Thus $C$ and the rotation one-form $\boldsymbol\omega=\boldsymbol R/\mathcal J$
determine the potential through their explicit dependence on $\beta$ in
Eqs.~\eqref{sm:eq:compact-CJ} and \eqref{sm:eq:compact-rotation}.
Section~\ref{sm:sec:compact-metric-forms} fixes the time normalization and
the $2\pi$-periodic angles, then subtracts the constant asymptotic
potential so that the resulting gauge potential vanishes at infinity.
\smfile{2} gives the reference fields and their coefficients, together
with the finite sums for a general member of the family.

\subsection{Solving the lens conditions}\sectionlabel{sm:sec:member}
We now impose the angular identifications that give a lens horizon.
On the exterior specified above, $L_v,L_0,L_u$ are the collapsing
generators on $v=x_1,u=x_0,u=x_1$, normalized to smooth $2\pi$ orbits.
We choose $L_v,L_u$ as the primitive angular basis and impose
Eq.~\lettereq{eq:lens}{3} of the letter. The adjacent horizon labels
$(2,1)$ and $(0,1)$ give $L(2,1)$, while the temporal component avoids
periodically identifying time. We resolve this rod equation into spatial and temporal components,
which determine $a_2a_3$ through a quadratic and $\beta$ through a cubic.
To evaluate the rod components, we define
\[
 t_i=\frac{\sqrt{Y-x_i}\,\sqrt{d-x_i}^{\,3}}{G'(x_i)}~,~R_0=\prod_i\sqrt{x_i-Y}~,~R_d=\prod_i\sqrt{x_i-d}~.
\]
Equivalently, $t_i=(d-x_i)\zeta_i/G'(x_i)$ in terms of the
radicals used to construct the polynomials.
In the following seed formulae only, $(a,b,c)=(a_1,a_2,a_3)$
are the complex soliton parameters themselves. We set
\begin{align}
 U_0&=t_0-bc\,t_1-a(bt_3+ct_2)~,~U_1=-t_1+bc\,t_0-a(bt_2+ct_3)~,\notag\\
 V_0&=abc\,t_0-at_1-bt_2-ct_3~,~V_1=-abc\,t_1+at_0-bt_3-ct_2~.\label{sm:eq:UV}
\end{align}
The spatial components of $L_{u=x_i}/(2\sqrt{C_0})$ are $(-V_i,U_i)$.
Those of $L_{v=x_i}/(2\sqrt{C_0})$ are $(U_i,-V_i)$. Consequently
\begin{equation}
 F_U=U_0-U_1+2V_1=0~,~F_V=V_0-V_1+2U_1=0~.
 \label{sm:eq:spatial}
\end{equation}
At fixed $a_1$, these are linear in $a_2,a_3,p_{23}=a_2a_3$.
Eliminating $a_2,a_3$ and imposing $p_{23}=a_2a_3$ yields a quadratic. For any linear function of the $t_i$, let $D_0$ replace $t_i$ by
$R_0t_i/(Y-x_i)$ and let $D_d$ replace it by $R_dt_i/(d-x_i)$.
The temporal condition is
\begin{equation}
 -D_0F_V-3\beta D_dF_U+3\beta^2D_dF_V+\beta^3D_0F_U=0~.
 \label{sm:eq:time}
\end{equation}
In particular,
\[
 \frac{L_{u=x_i}^t}{2\sqrt{C_0}}
 =-D_0V_i-3\beta D_dU_i+3\beta^2D_dV_i+\beta^3D_0U_i~,
\]
with $L_{v=x_i}^t/(2\sqrt{C_0})=
D_0U_i+3\beta D_dV_i-3\beta^2D_dU_i-\beta^3D_0V_i$. We select the exact reference inputs of Eq.~\lettereq{eq:member}{4}
of the letter. For this member, each real square-root
argument uses $\sqrt{x}>0$ for $x>0$ and
$\sqrt{x}=\ii\sqrt{|x|}$ for $x<0$, before taking products.
With this prescription,
$R_0/R_d=-\sqrt{806}/5200$ and $R_d=\sqrt{32604}>0$. 
We choose the quadratic branch and the real root of \eqref{sm:eq:time} identified by
\begin{align}
 a_2/\ii\simeq 0.469911~,~ a_3/\ii\simeq 1.87628~,~
 \beta\simeq -0.568993~.\label{sm:eq:roots}
\end{align}
The defining equations, rather than rounded decimals, specify the fields.
An entirely algebraic branch prescription uses
$\widehat b=a_2/(\ii\sqrt{2717})$,
$\widehat c=a_3/(\ii\sqrt{2717})$ and
$\widehat p_{23}=\widehat b\widehat c$, taking $\sqrt{2717}>0$.
Solving the two linear spatial
equations for $\widehat b,\widehat c$ at fixed $\widehat p_{23}$ gives
$\widehat b=b_0+b_1\widehat p_{23}$ and
$\widehat c=c_0+c_1\widehat p_{23}$, with coefficients obtained
by arithmetic operations on rational numbers
and the positive square roots $\sqrt2,\sqrt{403}$. We set
\begin{gather}
 A_2=b_1c_1~,~ B_2=b_0c_1+b_1c_0-1~,~ C_2=b_0c_0~,~
 \widehat p_{23}=\frac{-B_2-\sqrt{B_2^2-4A_2C_2}}{2A_2}~,
 \label{sm:eq:quadratic-branch}
\end{gather}
We take the positive square root of the discriminant. Substituting
this spatial branch into Eq.~\eqref{sm:eq:time}, we select its unique
root in $-0.570<\beta<-0.568$. The exact quadratic and cubic coefficients
are computed in \smfile{3}.

\sectionlabel{sm:sec:compact-metric-forms}
We now express the solution in coordinates adapted to the angular
identifications and the time normalization at infinity. We write
$q^A=(t,\phi,\psi)$ for the seed coordinates and $X^A=(T,\Phi,\Psi)$
for the canonical coordinates of the letter. We choose
$\partial_T=\alpha\partial_t$, $\partial_\Phi=L_v$ and
$\partial_\Psi=L_u$. Thus $\dd q^A=P^A{}_B\dd X^B$, where $P$ has
columns $(\alpha,0,0)^t,L_v,L_u$. The angles $\Phi,\Psi$ have period
$2\pi$ and $T$ is nonperiodic. The spatial and temporal conditions
\eqref{sm:eq:spatial} and \eqref{sm:eq:time} give
\begin{equation}
 P^{-1}L_v=(0,1,0)~,~P^{-1}L_0=(0,2,1)~,~P^{-1}L_u=(0,0,1)~.\label{sm:eq:lattice}
\end{equation}
These are the rod labels in Figure~\letterref{fig:rods}{1} of the letter,
with no time component. The Killing block of the metric in Eq.~\lettereq{eq:fields}{2} of the
letter and the corresponding components of the Maxwell potential
in Eq.~\eqref{sm:eq:gauge} transform as
\begin{equation}
 g^{\rm can}=P^{\mathsf T}g^{\rm seed}P~,~A^{\rm can}=P^{\mathsf T}A^{\rm seed}~.
\end{equation}
Subtracting the constant asymptotic potential defines $A^{(o)}$,
which vanishes at infinity. The reference numerator in
Eq.~\lettereq{eq:polys}{5} of the letter uses $\tau=t/R_d$.
Its coordinate transformation is therefore
$P_\tau=\operatorname{diag}(R_d^{-1},1,1)P$.

\FloatBarrier

\section{Family of solutions}\sectionlabel{proposal:reference}
We begin by giving details on the exact reference solution mentioned in
Section~\ref{sm:sec:member} and discussed in the letter. We establish its exterior and boundary regularity and asymptotic flatness, describe its horizon geometry, and continue through its outer and inner horizons. We then vary its parameters to construct a broader family of solutions.

\subsection{Exact polynomial representation and exterior positivity}\sectionlabel{sm:sec:positivity}
The rod conditions fix the angular identifications, but do not by
themselves exclude singularities or closed timelike curves. We now
establish regularity and a global time function in the open exterior
of the reference solution selected in Section~\ref{sm:sec:member}.
We first express the metric through polynomial numerators and remove
apparent poles. We then construct the polynomial controlling $g^{TT}$
and prove the required signs throughout the exterior. We start from the inverse Killing block in Eq.~\eqref{sm:eq:metric}.
To invert it and identify its possible poles, we clear the coordinate
denominators of its six independent entries. For the reference inputs
of Eq.~\lettereq{eq:member}{4} of the letter, $R_d^2=32604$.
We use the rescaled time $\tau$ introduced in
Section~\ref{sm:sec:compact-metric-forms} and the polynomials $C$ and $\Lambda$ of Section~\ref{sm:app:compact-stationary}. We define
\begin{gather*}
N_A=\delta^2\Lambda\mathcal A~,\\
 (N_B,N_C)=\Lambda(\mathcal B,\mathcal C)/R_d~,~(N_D,N_E,N_F)=\Lambda(\mathcal D,\mathcal E,\mathcal F)~.
\end{gather*}
After cancellation of common factors, these quantities are polynomials
in $u,v$. In particular, the apparent denominator
$\mathcal D\mathcal F-\mathcal E^2$ in
Eq.~\eqref{sm:eq:inverse-numerators} cancels when we form
$N_A=\delta^2\Lambda\mathcal A$. Multiplying this polynomial $N_A$ by
$N_DN_F-N_E^2$ gives the exact determinant identity
\begin{equation}
 N_A(N_DN_F-N_E^2)=C^3\Lambda^2
 +R_d^2\delta^2(N_B^2N_F-2N_BN_CN_E+N_C^2N_D)~.
 \label{sm:eq:det-cert}
\end{equation}
Inverting the Killing block uses its cofactors, the signed
$2\times2$ determinants obtained by deleting one row and one column.
After transforming $t$ to $\tau$, this gives the six numerators in
Eq.~\lettereq{eq:polys}{5} of the letter:
\begin{align}
 N_{\tau\tau}&=\frac{R_d^2\delta^2(N_DN_F-N_E^2)}{\Lambda}~,~
 N_{\tau\phi}=\frac{R_d^2\delta^2(N_CN_E-N_BN_F)}{\Lambda}~,\notag\\
 N_{\tau\psi}&=\frac{R_d^2\delta^2(N_BN_E-N_CN_D)}{\Lambda}~,~
 N_{\phi\phi}=\frac{N_AN_F-R_d^2\delta^2N_C^2}{\Lambda}~,\notag\\
 N_{\phi\psi}&=\frac{R_d^2\delta^2N_BN_C-N_AN_E}{\Lambda}~,~
 N_{\psi\psi}=\frac{N_AN_D-R_d^2\delta^2N_B^2}{\Lambda}~.
 \label{sm:eq:covariant-polynomial-numerators}
\end{align}
The numerator of each fraction in
Eq.~\eqref{sm:eq:covariant-polynomial-numerators} is divisible by $\Lambda$,
so the resulting $N_{AB}$ are polynomials. Thus the covariant metric
has only the factors $\delta^2C^2$ in its Killing-block
denominator, as stated in Eq.~\lettereq{eq:polys}{5} of the letter.
The maximum powers of $(u,v)$ are $(2,2)$ for $C$, $(4,4)$
for $N_B,\ldots,N_F$, and $(6,6)$ for $N_A$ and $N_{AB}$ as given in \smfile{3}.

We next relate these components to the polynomial fields of
Section~\ref{sm:app:compact-stationary} through identities that also
hold with the seed parameters left variable. The angular part of the
inverse matrix simplifies because
\begin{equation}
 Z_p\widetilde Z_p+W_p^2=\Lambda \mathcal J~,
 \label{sm:eq:compact-angular-identity}
\end{equation}
which implies
$\mathcal D\mathcal F-\mathcal E^2=-\mathcal J/\Lambda$.
The time-angle cofactors contain
$\mathcal C\mathcal E-\mathcal B\mathcal F$ and
$\mathcal B\mathcal E-\mathcal C\mathcal D$.
Dividing these by the time-time cofactor
$\mathcal D\mathcal F-\mathcal E^2$ gives the two components of
$\boldsymbol\omega=(g_{t\phi}\dd\phi+g_{t\psi}\dd\psi)/g_{tt}$,
and recovers Eq.~\eqref{sm:eq:compact-rotation}.

The Maxwell potential in Eq.~\eqref{sm:eq:gauge} also contains the
angular terms with $\Omega^{23}$, which are absent from
Eq.~\eqref{sm:eq:compact-generated-potential}.
We collect their polynomial numerators into
$\boldsymbol z=\delta^2(\Omega_\phi^{23}\dd\phi+
\Omega_\psi^{23}\dd\psi)$. This one-form is expressed in terms of
$\boldsymbol x,\boldsymbol y$ from
Eq.~\eqref{sm:eq:compact-seed-polynomials} by the identity
\begin{equation}
 \mathcal J\boldsymbol z=K_p(K_p\boldsymbol x+H_p\overline{\boldsymbol y})
 -\widetilde H_p(K_p\overline{\boldsymbol x}-\widetilde H_p\boldsymbol y)~.
 \label{sm:eq:compact-gauge-elimination}
\end{equation}
To compare the angular components of
Eqs.~\eqref{sm:eq:gauge} and \eqref{sm:eq:compact-generated-potential},
we multiply their difference by $6C\mathcal J/\sqrt3$.
The coefficients of $\beta^0,\beta^3,\beta^4$ cancel directly.
The coefficients of $\beta$ and $\beta^2$ vanish by
Eq.~\eqref{sm:eq:compact-gauge-elimination} and its image under the
one-form transformation in Eq.~\eqref{sm:eq:compact-one-form-involution}.
The temporal components agree after substituting $C$ from
Eq.~\eqref{sm:eq:compact-CJ}.

The angular identity \eqref{sm:eq:compact-angular-identity}, the
relations $\widetilde K_p=-K_p$, $\widetilde W_p=-W_p$, and the
rotation and Maxwell comparisons just described also hold for
$x=(-3,-1,h,2)$ and $y=(Y,d,d,d)$ with
$u,v,\beta,a_1,a_2,a_3,h,Y,d$ left variable. Their algebraic reduction
uses only the four relations for $\zeta_i^2$ in
Eq.~\eqref{sm:eq:seed-radical-relations}.
Thus the two field representations agree before the lens conditions
are imposed. This is an identity between field formulas, while the
regularity and sign bounds established here concern the selected
reference solution.

The metric in Eq.~\lettereq{eq:fields}{2} of the letter separates
the stationary direction into a square containing
$\boldsymbol\omega=\boldsymbol R/\mathcal J$.
Its stationary Killing vector has norm
$g_{TT}=-\alpha^2\mathcal J/C^2$.
Where $C\ne0$, $\mathcal J=0$ therefore marks an ergosurface,
where that Killing vector becomes null. A pole in the separate
$1/\mathcal J$ terms need not be a singularity of the metric.
To test this, we combine the angular terms before evaluating them:
\begin{equation}
 g_{ij}=\frac{C^3 B_{ij}-\delta^2 R_iR_j}
                 {\delta^2 \mathcal J C^2}~,~B=\begin{pmatrix}\widetilde Z_p&W_p\\W_p&-Z_p\end{pmatrix}.
 \label{sm:eq:compact-combined-angular}
\end{equation}
Here $i,j=\phi,\psi$, and $R_i$ are the components of
$\boldsymbol R$ in Eq.~\eqref{sm:eq:compact-rotation}.
For the reference parameters of Eq.~\lettereq{eq:member}{4} of
the letter, the numerator in
Eq.~\eqref{sm:eq:compact-combined-angular} contains a factor
$\mathcal J$ in each of $g_{\phi\phi},g_{\phi\psi},g_{\psi\psi}$.
Cancelling it recovers the metric components with polynomial numerators
given in Eq.~\eqref{sm:eq:covariant-polynomial-numerators}, so no singular
denominator remains at $\mathcal J=0$. The other three Killing
components $g_{tt},g_{t\phi},g_{t\psi}$ and the three Maxwell components
also agree with Eqs.~\eqref{sm:eq:metric} and \eqref{sm:eq:gauge}
after inversion and simplification. These reference parameter
identities retain $u,v,\beta$ as variables and do not require
Eq.~\eqref{sm:eq:time}, the cubic equation that fixes $\beta$ through
the temporal rod condition. The regularity test therefore does not require
$\mathcal J$ to remain positive.

To test causality, we compute the norm
$g^{-1}(\dd T,\dd T)=g^{TT}$ of the canonical time gradient.
The coordinate transformation in
Section~\ref{sm:sec:compact-metric-forms} gives
\begin{equation}
 \dd T=\frac{\dd t-s_\phi\dd\phi-s_\psi\dd\psi}{\alpha}~.
 \label{sm:eq:canonical-time-form}
\end{equation}
This is the first row of $P^{-1}\dd q$. The constants
$s_\phi,s_\psi$ are fixed by
$s_\phi L_v^\phi+s_\psi L_v^\psi=L_v^t$ and
$s_\phi L_u^\phi+s_\psi L_u^\psi=L_u^t$.
These equations state that $\dd T(L_v)=\dd T(L_u)=0$,
as required because the two generators are angular directions.
Contracting Eq.~\eqref{sm:eq:metric} with the one-form
\eqref{sm:eq:canonical-time-form} gives
$g^{TT}=\widehat N_T/(\alpha^2C \Lambda)$, where
\begin{align}
 \widehat N_T={}&N_A-2R_d\delta^2(s_\phi N_B+s_\psi N_C)
 +\delta^2(s_\phi^2N_D+2s_\phi s_\psi N_E+s_\psi^2N_F)~,\notag\\
 \mathcal N_T(u,v)={}&
 \frac{\widehat N_T}{(u-x_0)(u-x_1)(v-x_1)}~.
 \label{sm:eq:causal-numerator}
\end{align}
The temporal rod condition \eqref{sm:eq:time} makes
$\widehat N_T$ divisible by
$(u-x_0)(u-x_1)(v-x_1)$ without a remainder.
The quotient $\mathcal N_T$ defined in
Eq.~\eqref{sm:eq:causal-numerator} is therefore a polynomial,
with maximum powers $(4,5)$ in $(u,v)$.
Cancelling the same three axis factors from $\Lambda$
gives Eq.~\lettereq{eq:time}{6} of the letter (see \smfile{2}).

It remains to bound $C$ and $-\mathcal N_T$ everywhere in the
exterior. We use the coordinate rectangle specified in
Eq.~\lettereq{eq:positive}{7} of the letter and map it to the unit
square by $u=-3+2q$, $v=-1+5r/4$, with $0\leq q,r\leq1$.
For a polynomial $p$ of degrees at most $m,n$ in these variables,
the tensor-product Bernstein expansion is
\begin{equation}
 p(q,r)=\sum_{i=0}^{m}\sum_{j=0}^{n}b_{ij}B_i^m(q)B_j^n(r)~,~
 B_i^m(q)=\binom mi q^i(1-q)^{m-i}~.
 \label{sm:eq:bernstein-expansion}
\end{equation}
We use $(m,n)=(2,2)$ for $C$ and $(m,n)=(4,5)$ for
$-\mathcal N_T$.
Each weight $B_i^m(q)B_j^n(r)$ is nonnegative, and the weights sum
to one. The polynomial is consequently bounded below by the
smallest coefficient $b_{ij}$ throughout the square.

For each of $C$ and $-\mathcal N_T$, we compute the Bernstein
coefficients $b_{ij}$ in Eq.~\eqref{sm:eq:bernstein-expansion}
algebraically. We evaluate them on the exact parameter branch
selected in Section~\ref{sm:sec:member}, enclosing each coefficient
in an interval that includes all rounding errors.
For $C$, every coefficient interval has a lower endpoint above
$23$, and for $-\mathcal N_T$, every lower endpoint exceeds $303$ as demonstrated in \smfile{3}.
These coefficient bounds
give the rational bounds in Eq.~\lettereq{eq:positive}{7} of the
letter on the entire closed coordinate rectangle. In the open exterior, $\delta\ne0$ and $C>0$.
The polynomial metric and its nonzero determinant in
Eq.~\lettereq{eq:polys}{5} of the letter then give an analytic,
nondegenerate metric. Its Lorentzian signature cannot change from
that at infinity, so there are no curvature singularities in this
region. The product of the remaining factors in the denominator of
Eq.~\lettereq{eq:time}{6} of the letter is positive there.
Since $-\mathcal N_T>0$, we have $g^{TT}<0$.
The nonperiodic coordinate $T$ is therefore a global time function,
establishing stable causality and excluding closed timelike curves.

\subsection{Boundary regularity}\sectionlabel{sm:sec:boundary}
We now extend the reference solution across the axes and horizon,
where the stationary coordinates become singular, and establish its
asymptotic flatness. We also construct gauge potentials that are regular
in each local coordinate chart and differ by gauge transformations on
overlaps. Finally, we verify that the minimal supergravity field equations are obeyed by these solutions.

At an axis, one angular circle shrinks to zero size. To determine its
generator and test whether it shrinks without a conical singularity,
we extract the pole of the inverse Killing block in
Eq.~\eqref{sm:eq:metric}. The same calculation
identifies the null generator and surface gravity at the horizon.
We use the polynomial matrix $N=(N_{AB})$ of
Eq.~\eqref{sm:eq:covariant-polynomial-numerators}, in coordinates
$(\tau,\phi,\psi)$. For a boundary $z=z_*$, where $z$ is $u$ or $v$
and $z_*$ is a root of the quartic $G$ in
Eq.~\eqref{sm:eq:quartic-root-polynomial}, we define
\begin{equation}
 \mathsf R_* =\epsilon_*\frac{4C_0}{G'(z_*)}
             \mathop{\rm Res}_{z=z_*}(\chi g^{AB}_{(\tau)})~,~\epsilon_*=+1\ (z=u)~,~-1\ (z=v)~.
 \label{sm:eq:boundary-residue}
\end{equation}
Here the residue is the coefficient of $(z-z_*)^{-1}$. Direct
evaluation gives a constant rank-one matrix on each of the three axes
and on the horizon. We choose a nonzero diagonal element
$f_*=\mathsf R_{*pp}$ and its column $w_*=\mathsf R_{*\cdot p}$,
so that $\mathsf R_*=w_*w_*^t/f_*$. Substitution of the reference
parameters into the polynomial metric gives the exact identities
\begin{align}
 N(z_*)w_*=0~,~ w_*^t(\partial_zN)(z_*)w_*
   =\epsilon_*\frac{4C_0f_*}{G'(z_*)}C(z_*)^3~.
 \label{sm:eq:extension-identities}
\end{align}
The first identity identifies the Killing direction whose norm
vanishes at the boundary. The second determines how quickly its norm
vanishes relative to the radial metric coefficient.

On each axis $f_*>0$, so $L_*=w_*/\sqrt{f_*}$ is real.
Its residue $\mathsf R_*=L_*L_*^t$ agrees with that of the
corresponding generator $L_0,L_u$ or $L_v$ in
Eq.~\eqref{sm:eq:lattice}, including its magnitude. This last equality
is needed because the direction alone does not fix the period of the
collapsing circle. In an angle $\varphi$ generated by $L_*$, the first
identity in Eq.~\eqref{sm:eq:extension-identities} makes the mixed
components $g_{\varphi a}$ vanish at least linearly in $z-z_*$.
Using a proper radial coordinate $r$, the derivative identity in
the same equation fixes the leading radial and angular metric to
$\dd r^2+r^2\dd\varphi^2$,
with $z-z_*\propto r^2$. The period $\varphi\sim\varphi+2\pi$
therefore gives a smooth axis in Cartesian coordinates
$(r\cos\varphi,r\sin\varphi)$.

At the ordinary corner $u=x_0$, $v=x_1$, two circles collapse.
We use the inward coordinates $s=u-x_0$ and $t=v-x_1$ and angles
generated by $L_0$ and $L_v$. Because the entries of $N$ are
polynomials, the null-vector identity in
Eq.~\eqref{sm:eq:extension-identities} on both axes makes their
mixed angular component divisible by $st$. A component mixing one
collapsing angle with a noncollapsing coordinate contains the
corresponding factor $s$ or $t$. The derivative identity ensures that,
after $s=r_1^2$ and $t=r_2^2$, the difference
$g_{\varphi_i\varphi_i}-r_i^2g_{r_ir_i}$ vanishes as
$r_i^4$. These factors remove the apparent angular singularities
in the two Cartesian planes. The denominator of the Killing block,
$\delta^2C^2$, is nonzero at this corner by the positivity result
of Section~\ref{sm:sec:positivity}. Finally, the adjacent integer
rod vectors $(2,1)$ and $(1,0)$ in Eq.~\eqref{sm:eq:lattice} have
determinant $-1$. They generate the full lattice of $2\pi$ angular
identifications, so the corner has no additional discrete quotient.

At the horizon $v=x_2$, Eq.~\eqref{sm:eq:extension-identities}
instead gives a null Killing generator $w_H$ with $f_H<0$.
The derivative identity fixes its surface gravity squared to $-f_H$.
Its canonical time component $\dd T(w_H)$ is nonzero, and normalizing
this component to one gives
\begin{equation}
 \xi=\partial_T+\Omega_\Phi\partial_\Phi+\Omega_\Psi\partial_\Psi~,~\kappa_H^2=\frac{-f_H}{[\dd T(w_H)]^2}>0~.
 \label{sm:eq:regular-horizon-generator}
\end{equation}
Thus the horizon is nondegenerate. To display the regular metric, we
first express the polynomial Killing block in canonical coordinates
and then rotate with the horizon. Let $P$ be the transformation matrix
of Section~\ref{sm:sec:compact-metric-forms}. In the raw coordinates
$(\tau,\phi,\psi)$ and the corotating angles
$\vartheta^i=\varphi^i-\Omega_iT$, with
$(\varphi^1,\varphi^2)=(\Phi,\Psi)$, the required matrices are
\begin{equation}
 P_\tau=\diag(R_d^{-1},1,1)P~,~
 W_H=\begin{pmatrix}1&0&0\\\Omega_\Phi&1&0\\\Omega_\Psi&0&1\end{pmatrix}~,~
 \overline N=W_H^{\mathsf T}P_\tau^{\mathsf T}NP_\tau W_H.
 \label{sm:eq:horizon-corotating-numerator}
\end{equation}
We set $\Delta_v=v-x_2$.
The first identity in Eq.~\eqref{sm:eq:extension-identities}
makes the time row of $\overline N$ divisible by $\Delta_v$.
The second fixes the first radial derivative of $\overline N_{00}$
at the horizon.
With the normalization in Eq.~\eqref{sm:eq:regular-horizon-generator},
it gives $G'(x_2)\partial_v\overline N_{00}|_{v=x_2}
=-4\kappa_H^2C(u,x_2)^3$. This relation cancels the pole in the
radial metric coefficient after the change of time coordinate below.
We therefore define the polynomial quotients
\begin{equation}
 B_H=\frac{G(v)}{\Delta_v}~,~ \mathsf r_A=\frac{\overline N_{0A}}{\Delta_v}~,~
 S_H=\frac{B_H\mathsf r_0+4\kappa_H^2C^3}{\Delta_v}~,~
 \mathcal D=\delta^2C^2~,\qquad A=0,1,2~.
 \label{sm:eq:horizon-regular-coefficients}
\end{equation}
Here $0$ denotes corotating time. We introduce the advanced coordinate
$V$ by $\dd T=\dd V-\dd v/(2\kappa_H\Delta_v)$, keeping the
corotating angles fixed. With $y^A=(V,\vartheta^1,\vartheta^2)$,
the metric becomes
\begin{equation}
 \dd s^2=\frac{\overline N_{AB}}{\mathcal D}\dd y^A\dd y^B
 -\frac{\mathsf r_A}{\kappa_H\mathcal D}\dd y^A\dd v
 -\frac{C}{\delta^2G(u)}\dd u^2
 +\frac{S_H}{4\kappa_H^2\mathcal D B_H}\dd v^2.
 \label{sm:eq:reference-ingoing-metric}
\end{equation}
At $v=x_2$, $B_H=G'(x_2)=-455/64\ne0$ and $C>0$.
All coefficients are therefore analytic across the future horizon,
and the unchanged nonzero determinant makes this an extension of the
metric. The opposite sign in the transformation of $T$ gives the
outgoing chart at the past horizon. Exponentiating these coordinates
gives the Kruskal charts that will be constructed in
Section~\ref{sm:sec:reference-interior}.
At either horizon-axis intersection, let $s$ be an inward coordinate
vanishing on the axis. The metric component between the horizon
generator and the collapsing angular direction contains
$(v-x_2)s$, since it vanishes on both boundaries. The ingoing
transformation cancels the first factor and leaves $s$, which is
precisely the vanishing required for the polar Cartesian extension.
The denominator $\delta^2C^2$ remains nonzero there as well.
The horizon and axis charts consequently extend the metric smoothly
also at their intersections.

We next check that the Maxwell field is smooth in these charts.
The gauge potential of Eq.~\eqref{sm:eq:gauge} has the polynomial
representation
\begin{equation}
 A=\sqrt3R_d\frac{N_t\dd\tau/\alpha+N_\phi\dd\phi+N_\psi\dd\psi}{C}~,
 \label{sm:eq:potential-poly}
\end{equation}
where $N_t,N_\phi,N_\psi$ are its polynomial numerators.
On each axis and on the horizon, direct substitution gives
\begin{equation}
 \partial_{\parallel}
 \left[\frac{w_*^\tau N_t+
       \alpha(w_*^\phi N_\phi+w_*^\psi N_\psi)}{C}\right]_{z=z_*}=0~.
 \label{sm:eq:gauge-cert}
\end{equation}
Here $\partial_\parallel$ differentiates with respect to the remaining
coordinate $v$ or $u$ along that boundary. The expression in brackets
is proportional to $A(w_*)$, so the contraction of the potential with
each boundary generator is constant. On an axis, we write
$c_*=A(L_*)|_{z=z_*}$ and choose the local potential
$A^{(*)}=A-c_*\dd\varphi$. Its angular coefficient now vanishes
as $r^2$, making the one-form regular in the polar Cartesian
coordinates. Near the ordinary corner, subtracting both constant
angular contractions gives a potential regular on both axes.
At the horizon, subtracting $A(\xi)|_H\dd T$ before the ingoing
transformation likewise removes the radial gauge pole. On overlaps
these potentials differ by constant one-forms in the Killing
coordinates, which are locally exact. They therefore define the same
smooth field strength $F=\dd A$ (see \smfile{3}).

To exhibit the asymptotically flat end at $u=v=x_1$, we introduce
a large-radius coordinate $r$ and polar angle $\theta$. Writing
$H_\infty=[(u-v)^2H]_{u=v=x_1}$, the radial normalization is fixed by
\begin{equation}\label{sm:eq:radial-normalization}
 k_\infty=-\frac{4C_0\alpha H_\infty}{G'(x_1)}~,~u=x_1-\frac{k_\infty\cos^2\theta}{r^2}~,~v=x_1+\frac{k_\infty\sin^2\theta}{r^2}~.
\end{equation}
The parameters in Eq.~\lettereq{eq:member}{4} of the letter, with
the branches selected in Section~\ref{sm:sec:member}, give $k_\infty>0$ (\smfile{3}).
Expanding the polynomial metric in $r^{-2}$ gives
\[
 \dd s^2\sim-\dd T^2+\dd r^2+
 r^2(\dd\theta^2+\sin^2\theta\dd\Phi^2+\cos^2\theta\dd\Psi^2)~.
\]
In particular, $g_{T\Phi}$ and $g_{T\Psi}$ have no constant or
growing terms at infinity. The mass coefficient is independent of
$\theta$ and positive:
\begin{gather}
 g_{TT}=-1+\frac{\mu}{r^2}+O(r^{-4})~,~ \mu>0~.
\end{gather}
Subtracting the constant asymptotic components of the potential
\eqref{sm:eq:potential-poly} gives $A^{(o)}$, as defined in
Section~\ref{sm:sec:compact-metric-forms}. Write $X^A=(T,\Phi,\Psi)$
and denote its leading angular-dependent coefficients by
$\mathfrak a_A(\theta)$. The potential and field strength obey
\begin{align}
 A_A^{(o)}&=\frac{\mathfrak a_A(\theta)}{r^2}+O(r^{-4})~,~
 F_{rA}=-\frac{2\mathfrak a_A(\theta)}{r^3}+O(r^{-5})~,\notag\\
 F_{\theta A}&=\frac{\partial_\theta\mathfrak a_A(\theta)}{r^2}
                  +O(r^{-4})~,~F_{AB}=F_{r\theta}=0.
 \label{sm:eq:asymptotic-maxwell-falloff}
\end{align}

\sectionlabel{sm:sec:verification}
Finally, we substitute the polynomial representation of the metric in
Eq.~\lettereq{eq:polys}{5} of the letter and the potential in
Eq.~\eqref{sm:eq:potential-poly} into the Einstein and Maxwell equations stated after
Eq.~\lettereq{eq:action}{1} of the letter, keeping $u,v$ symbolic.
We compute the Ricci tensor from
the Levi-Civita connection of the full five-dimensional metric.
We also check its three $u,v$ components independently using the block
form of the metric. Let $\gamma=(g_{AB}^{(\tau)})$ be its covariant Killing block,
$h=(g_{ij})$ its two-dimensional $(u,v)$ block and
$\vartheta_i=\tfrac12\partial_i\log|\det\gamma|$. Then
\begin{equation}
 R_{ij}[g]=R_{ij}[h]-\nabla^{(h)}_j\vartheta_i
       +\frac14\tr\left[(\partial_i\gamma^{-1})(\partial_j\gamma)\right]~,~i,j=u,v~.
 \label{sm:eq:base-Ricci}
\end{equation}
Here $\nabla^{(h)}$ is the covariant derivative of $h$. This formula
follows from the block-diagonal connection and
$\partial_i\gamma^{-1}=-\gamma^{-1}(\partial_i\gamma)\gamma^{-1}$.
We evaluate $\vartheta_i$ directly using
$\det\gamma=R_d^2G(u)G(v)/\delta^4$.

For the Maxwell equation we take
$\dd\tau\wedge\dd\phi\wedge\dd\psi\wedge\dd u\wedge\dd v>0$
and denote the alternating symbol by $\epsilon^{\mu\nu\rho\sigma\lambda}$,
with $\epsilon^{01234}=+1$ in this coordinate order. The component equation is
\begin{equation}
 \partial_\mu\!\left(\sqrt{-g}\,F^{\mu\nu}\right)
 -\frac1{4\sqrt3}\epsilon^{\nu\alpha\beta\gamma\delta}
 F_{\alpha\beta}F_{\gamma\delta}=0~,~\nu=0,\ldots,4~.
 \label{sm:eq:verified-Maxwell}
\end{equation}
We keep the radicals and the selected charging root as exact
algebraic numbers, rather than replacing them by decimal approximations.
Each coefficient is then a rational linear combination of products
$\beta^i r_0^j s_0^k z_0^l$, with $0\leq i\leq2$ and
$j,k,l\in\{0,1\}$. Here $r_0=\sqrt2$, $s_0=\sqrt{403}$ and
$z_0=\sqrt{B_2^2-4A_2C_2}$ are positive, with the quadratic
coefficients defined in Eq.~\eqref{sm:eq:quadratic-branch}.
We reduce higher powers using these square-root relations and the
cubic equation~\eqref{sm:eq:time} for $\beta$. After clearing the
coordinate denominators, all fifteen Einstein equation residuals and
all five Maxwell equation residuals vanish as polynomials in $u,v$, showing that our construction is a valid solution.
We check the Killing and base components separately and combine
the two sets of polynomial identities in \smfile{3}.

\subsection{Horizon quotient and numerical embedding}
\begin{figure}[tbp]
 \centering
 \includegraphics[width=\textwidth]{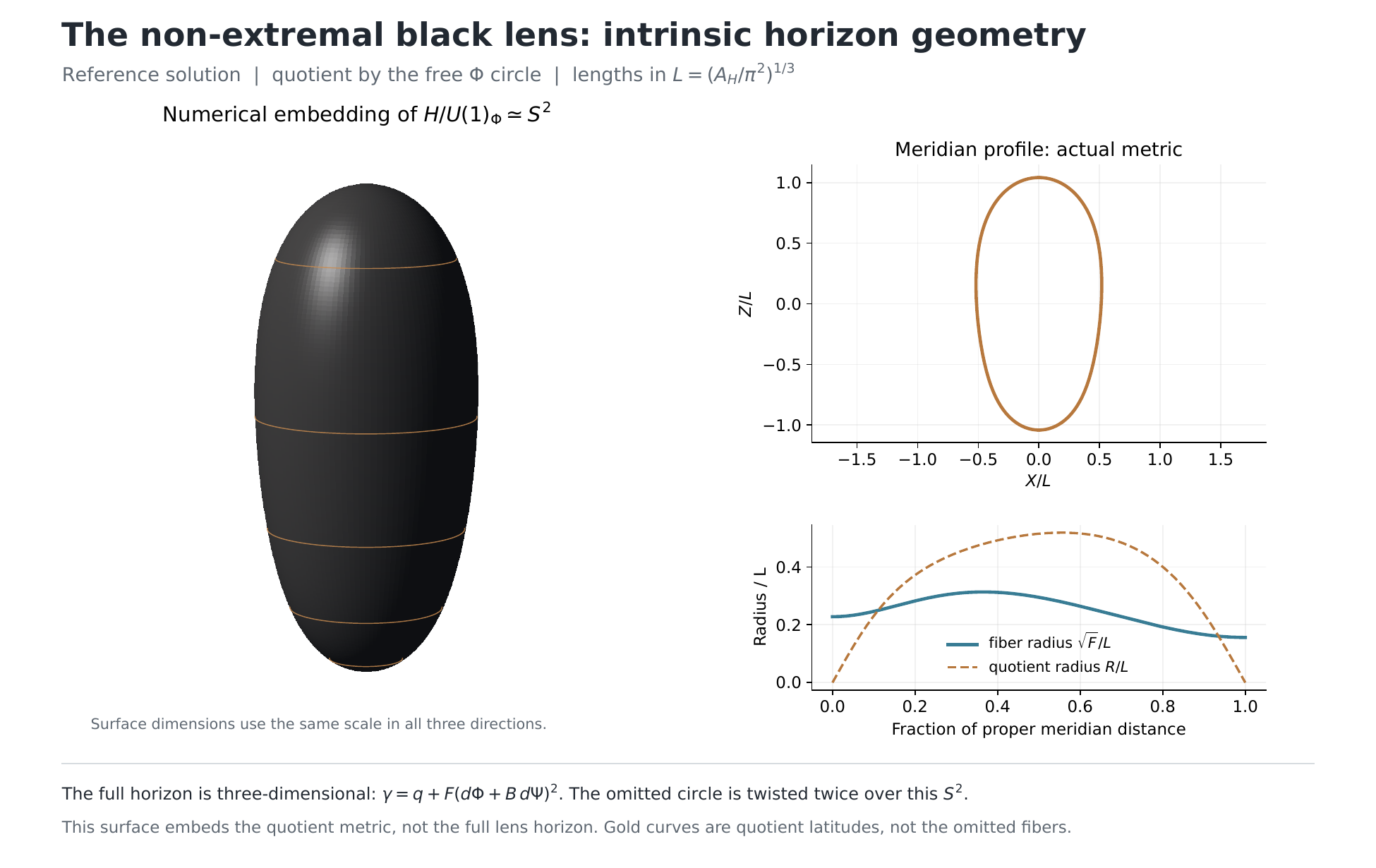}
 \caption{Numerical embedding of the Riemannian horizon quotient
 $\mathcal H/U(1)_\Phi$ for the reference non-extremal lens.
 The left surface and the upper-right meridian use equal length scales
 in their embedding directions. Gold curves are quotient latitudes. 
 The lower-right panel shows the fibre
 radius $\sqrt{\mathsf F}/L$ and quotient radius $\mathsf R/L$ against
 normalised proper meridian distance. Restoring the circle with the
 transition \eqref{sm:eq:embedding-transition} gives the three-dimensional
 $L(2,1)$ horizon.}
 \label{sm:fig:horizon-embedding}
\end{figure}

\sectionlabel{sm:app:horizon-embedding}
We now visualize the horizon of the reference solution in
Eq.~\lettereq{eq:member}{4} of the letter, with branches
\eqref{sm:eq:roots}. Its spatial horizon $\mathcal H$ is
three-dimensional with topology $L(2,1)$. We embed the
two-dimensional Riemannian quotient by a free rotational circle in
Euclidean three-dimensional space (see Figure~\ref{sm:fig:horizon-embedding}).

We restrict the regular ingoing metric of
Eq.~\eqref{sm:eq:reference-ingoing-metric} to $V=\mathrm{constant}$
and $v=h=1/4$. We denote the corotating angles on this spatial horizon
section by $\Phi,\Psi$. Its nonzero metric components are
$H_{ab}=g_{ab}|_{v=h}$, $a,b=\Phi,\Psi$, and $g_{uu}|_{v=h}$.
We set
\begin{equation}
 u=-2-\cos\theta~,~0\leq\theta\leq\pi~,~\Phi\sim\Phi+2\pi~,~\Psi\sim\Psi+2\pi~.
\end{equation}
To separate the $\Phi$ circle from the two-dimensional quotient,
we complete the square in $H_{ab}\,\dd\Phi^a\dd\Phi^b$, the angular
block of Eq.~\eqref{sm:eq:reference-ingoing-metric} restricted to the
horizon, where $(\Phi^1,\Phi^2)=(\Phi,\Psi)$. We define
\begin{align}
 \mathsf E=g_{uu}|_{v=h}\sin^2\theta~,~ \mathsf F=H_{\Phi\Phi}~,~
 \mathsf B=\frac{H_{\Phi\Psi}}{H_{\Phi\Phi}}~,~ \mathsf R^2=H_{\Psi\Psi}
              -\frac{H_{\Phi\Psi}^2}{H_{\Phi\Phi}}~.
 \label{sm:eq:embedding-functions}
\end{align}
The induced metric is then
\begin{equation}
 \gamma=\underbrace{\mathsf E\,\dd\theta^2+
                    \mathsf R^2\,\dd\Psi^2}_{q}
          +\mathsf F(\dd\Phi+\mathsf B\,\dd\Psi)^2~.
 \label{sm:eq:horizon-bundle-metric}
\end{equation}
The metric $q$ measures displacements orthogonal to the $\Phi$ orbits.
Setting $\dd\Phi=0$ instead would retain the additional
$\mathsf F\mathsf B^2\dd\Psi^2$ and would not give this quotient.

We now check that this quotient is a smooth sphere and identify how
the omitted circle restores the lens topology. We write
$m_\Phi=\partial_\Phi$ and $m_\Psi=\partial_\Psi$.
The collapsing circles at the two poles have generators
$2m_\Phi+m_\Psi$ and $m_\Psi$. Each has determinant of magnitude one
with $m_\Phi$ in the primitive angular lattice. Consequently the
$m_\Phi$ action is free, including at the poles, and
$\mathcal H/U(1)_\Phi\simeq S^2$. The omitted circle has circumference
$2\pi\sqrt{\mathsf F(\theta)}$ and never collapses. The regular fibre
coordinates near the poles are
\begin{equation}
 \Phi_N=\Phi-2\Psi~,~\Phi_S=\Phi~,~\Phi_S=\Phi_N+2\Psi~.
 \label{sm:eq:embedding-transition}
\end{equation}
The one-form $\dd\Phi+\mathsf B\dd\Psi$ in
Eq.~\eqref{sm:eq:horizon-bundle-metric} specifies how the circle is
attached over the quotient. Since $\mathsf B(0)=-2$ and
$\mathsf B(\pi)=0$, its angular coefficient vanishes at each pole
in the corresponding local fibre coordinate. With orientation
$\dd\theta\wedge\dd\Psi$, the first Chern number of this circle bundle is
\begin{equation}
 c_1=\frac1{2\pi}\int_{S^2}\dd(\mathsf B\,\dd\Psi)
     =\mathsf B(\pi)-\mathsf B(0)=2.
 \label{sm:eq:embedding-chern}
\end{equation}
The transition $\Phi_S=\Phi_N+2\Psi$ winds twice in the fibre angle
when $\Psi$ goes once around the equator. Circle bundles over $S^2$
are classified by this integer. A first Chern number of magnitude two
therefore gives the total space $L(2,1)$, up to orientation.
This integer is also called the Euler number of the circle bundle, it is not the Euler characteristic of the quotient sphere.
The embedded sphere shows the quotient metric. Recovering the
three-dimensional horizon also requires its circle fibres and the
transition in Eq.~\eqref{sm:eq:embedding-transition}.
If we quotient by both rotations, only the interval
$0\leq\theta\leq\pi$ remains. Above an interior point, the two
angular circles form a torus. At $\theta=0$ the circle generated by
$2m_\Phi+m_\Psi$ shrinks, while at $\theta=\pi$ the one generated
by $m_\Psi$ shrinks. These are the endpoint cycles, represented by
$(2,1)$ and $(0,1)$ in the $(m_\Phi,m_\Psi)$ basis.
Their determinant has magnitude two. Filling in these specified
shrinking circles gives the same $L(2,1)$ horizon.

To draw the quotient while preserving its intrinsic distances, we
seek a surface of revolution in Euclidean three-dimensional space. Matching its
induced metric to $q$ gives the embedding coordinates
\begin{equation}
 (X,Y,Z)=\bigl(\mathsf R(\theta)\cos\Psi,
              \mathsf R(\theta)\sin\Psi,Z(\theta)\bigr)~,~Z'(\theta)=\sqrt{\mathsf E(\theta)-\mathsf R'(\theta)^2}~.
 \label{sm:eq:horizon-euclidean-embedding}
\end{equation}
Thus the necessary condition for this rotational embedding is
$\mathsf E-\mathsf R'^2\geq0$. We choose the positive square root and
centre the two pole heights about zero. We define the length unit
\begin{equation}
 L=\left(\frac{A_H}{\pi^2}\right)^{1/3}
   \simeq 40.4118~,
 \label{sm:eq:embedding-length}
\end{equation}
which is the radius of a round $L(2,1)$ having the same three-dimensional volume and where $A_H$ is the horizon area.
The profile has height approximately $2$ times its maximum diameter,
and $\sqrt{\mathsf F}/L$ ranges from $0.1560743$ to $0.3135873$.
These features depend on the chosen free circle action.

The quantity $\mathsf E-\mathsf R'^2$ under the square root in
Eq.~\eqref{sm:eq:horizon-euclidean-embedding} is positive at all the interior points that we numerically sampled and vanishes at
the poles, where $\dd\mathsf R/\dd s=+1,-1$ and
$\dd s=\sqrt{\mathsf E}\,\dd\theta$. Independent evaluations approach
$v=h$ from the exterior, $v<h$, and from its local continuation across
the horizon, $v>h$. Both limits give the same quotient metric.
The calculation of the embedding and the convergence tests are given in \smfile{4}.

\subsection{Inner horizon and analytic extension}\sectionlabel{sm:sec:reference-interior}
We continue the non-extremal reference solution through its outer and
inner horizons and construct overlapping Kruskal charts. This reveals
a sequence of exterior regions resembling the extension of Kerr,
together with a deeper region containing closed timelike curves. For the reference parameters in Eq.~\lettereq{eq:member}{4} of the
letter, the next root of $G$ after the outer horizon $v_+=1/4$ is
$v_-=2$. To reach it, we first establish regularity between the two
horizons. The exact polynomial representation gives
\begin{equation}
 C>19925\quad\hbox{on }[-3,-1]\times[1/4,2]~,~
 g^{vv}=\frac{(u-v)^2G(v)}{C}<0\quad(1/4<v<2)~.
 \label{sm:eq:inter-horizon-positivity}
\end{equation}
The lower bound follows from the nine Bernstein coefficients on this
rectangle, with their algebraic rounding bounds. Also $u-v\ne0$.
The polynomial fields and nonzero determinant therefore preserve the
Lorentzian signature reached through the outer horizon. The axis
identities hold with $v$ symbolic, so the polar charts remain regular
at both angular endpoints. Since $v$ is a global time function between
the horizons, this region is stably causal.

At $v=2$, the residue in Eq.~\eqref{sm:eq:boundary-residue} again
has constant rank one. Write it as
$\mathsf R_-=w_-w_-^{\mathsf T}/f_-$, with $f_-<0$.
The exact horizon identities are
\begin{equation}
 N(u,2)w_-=0~,~
 w_-^{\mathsf T}(\partial_vN)(u,2)w_-=
 \frac{4f_-}{G'(2)}C(u,2)^3~,~G'(2)=\frac{105}{4}.
 \label{sm:eq:inner-horizon-identities}
\end{equation}
We normalize the generator as
$\xi_-=w_-/\dd T(w_-)=\partial_T+\Omega_-^i\partial_{\varphi^i}$
and write $k_-=\sqrt{-f_-}/|\dd T(w_-)|$ for the magnitude of
its surface gravity. Replacing $x_2,\kappa_H,\Omega_i$ in
Eqs.~\eqref{sm:eq:horizon-corotating-numerator} to \eqref{sm:eq:reference-ingoing-metric}
by $2,k_-,\Omega_-^i$ gives an analytic nondegenerate inner-horizon
metric. The constant contraction of the potential with $\xi_-$
permits the same horizon gauge subtraction as at the outer horizon.
At either axis intersection, the mixed coefficient has the additional
factor $u-x_i$ required for its polar Cartesian extension. The
shrinking cycles remain $(2,1)$ and $(0,1)$, so spatial sections of
the inner horizon also have topology $L(2,1)$ (see \smfile{4}).

\begin{figure}[tp]
 \centering
 \begin{minipage}[t]{.34\linewidth}
  \vspace{0pt}\centering
  \includegraphics[height=.39\textheight,width=\linewidth,keepaspectratio]{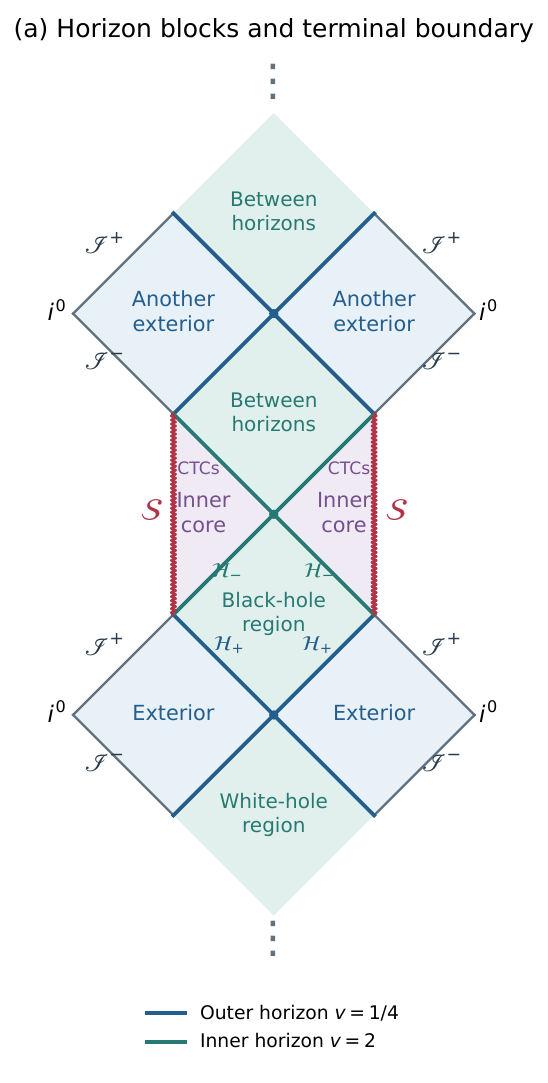}
 \end{minipage}\hfill
 \begin{minipage}[t]{.63\linewidth}
  \vspace{0pt}\centering
  \includegraphics[height=.39\textheight,width=\linewidth,keepaspectratio]{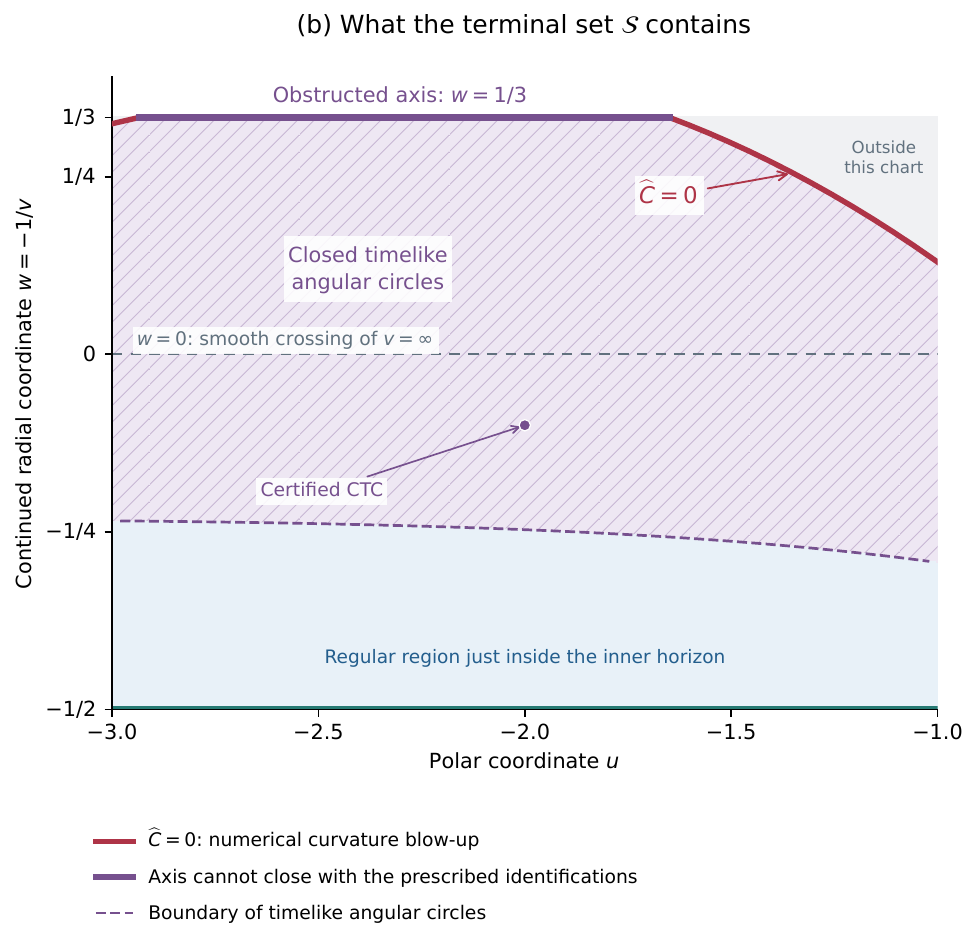}
 \end{minipage}
 \caption{Analytic extension of the reference non-extremal black lens.
 (a, left) Horizon charts. Blue and teal lines denote the outer and inner
 Killing horizons. The crossings of same-colour horizon lines represent
 bifurcation surfaces with topology $L(2,1)$. The jagged set $\mathcal S$
 represents the two deeper boundary types shown in panel (b).
 (b, right) Deeper interior in the reciprocal coordinate $w=-1/v$.
 The surface $w=0$ is smooth. The hatched region admits closed timelike
 angular orbits, with an exactly verified example marked by the purple
 dot. Numerical scans approaching the red boundary $\widehat C=0$
 find curvature divergences. The purple segment has a Dirac-Misner-type
 axis defect. The dashed curve separates the region where all angular
 directions are spacelike from the region admitting closed timelike
 angular orbits.}
 \label{sm:fig:reference-continuation}
 \label{sm:fig:reference-inner-boundary}
\end{figure}

We now join the future and past charts at each horizon.
Write $k_+=\kappa_H$, retain the inner-horizon magnitude $k_-$
defined above, and set
$(\Omega_+^1,\Omega_+^2)=(\Omega_\Phi,\Omega_\Psi)$.
For $\eta=+,-$, use the corresponding corotating angles.
Away from the horizons, define
\begin{align}
 U_\eta&=\epsilon\sqrt{|v-v_\eta|}\,e^{-k_\eta T}~,~
 V_\eta=\epsilon\operatorname{sgn}(v-v_\eta)
                  \sqrt{|v-v_\eta|}\,e^{k_\eta T}~,~\epsilon=\pm1~,
 \notag\\
 U_\eta V_\eta&=v-v_\eta~,~
 T=\frac1{2k_\eta}\log|V_\eta/U_\eta|~,~
 \vartheta_\eta^i=\varphi^i-\Omega_\eta^iT.
 \label{sm:eq:reference-kruskal-map}
\end{align}
The two choices of $\epsilon$ supply both copies on each side.
To see regularity at their common bifurcation surface, evaluate the
coefficients of Eq.~\eqref{sm:eq:horizon-regular-coefficients} for
the chosen horizon and set
$\mathcal F_\eta=S_H/(4k_\eta^2\mathcal D B_H)$. Then
\begin{align}
 \dd s^2={}&\mathcal F_\eta(V_\eta\dd U_\eta+U_\eta\dd V_\eta)^2
 -\frac{\mathsf r_0}{k_\eta^2\mathcal D}\dd U_\eta\dd V_\eta
 -\frac{C}{\delta^2G(u)}\dd u^2\notag\\
 &+\frac{\mathsf r_i}{k_\eta\mathcal D}
       (U_\eta\dd V_\eta-V_\eta\dd U_\eta)\dd\vartheta_\eta^i
 +\frac{\overline N_{ij}}{\mathcal D}
       \dd\vartheta_\eta^i\dd\vartheta_\eta^j~,
 \qquad v=v_\eta+U_\eta V_\eta.
 \label{sm:eq:reference-kruskal-metric}
\end{align}
This metric is regular at $U_\eta=0$, $V_\eta=0$ and their
intersection. For the potential, write its corotating form as
$A=(a_0\dd T+a_i\dd\vartheta_\eta^i)/C$, with all normalization
factors included in $a_A$. Its constant horizon contraction is
$a_\eta=(a_0/C)|_{v_\eta}$. The numerator
$a_0-a_\eta C$ is divisible by $v-v_\eta$, so defining
$Q_\eta=(a_0-a_\eta C)/(v-v_\eta)$ gives the regular gauge
\begin{equation}
 A^{(\eta)}=\frac{Q_\eta}{2k_\eta C}
       (U_\eta\dd V_\eta-V_\eta\dd U_\eta)
       +\frac{a_i}{C}\dd\vartheta_\eta^i.
 \label{sm:eq:reference-kruskal-potential}
\end{equation}
The axis gauge patches are still required. On an overlap between the outer and inner charts, recover $v,T$
from Eq.~\eqref{sm:eq:reference-kruskal-map} and apply the other
horizon's map. The angular and gauge transitions are
\begin{equation}
 \vartheta_-^i=\vartheta_+^i+(\Omega_+^i-\Omega_-^i)T~,~
 A^{(+)}-A^{(-)}=(a_--a_+)\dd T,
 \label{sm:eq:reference-kruskal-overlap}
\end{equation}
where both $a_\pm$ are evaluated in the same starting gauge.
Repeating these analytic overlap maps gives further exterior regions,
without identifying time or the distinct copies. The future and past
branches of each horizon meet at $U_\eta=V_\eta=0$, where its
horizon-generating Killing field vanishes. This three-dimensional
intersection is the bifurcation surface and has topology $L(2,1)$.
With the angular directions suppressed, it appears as a crossing
point of the blue or teal horizon lines in
Figure~\ref{sm:fig:reference-continuation}(a).
The overlapping charts are checked in \smfile{4}. The repeated exterior regions resemble the Kerr extension.

The diagram and the data used to draw it are given in \smfile{4}.
To locate the deeper boundary shown in
Figure~\ref{sm:fig:reference-inner-boundary}(b), we continue past
the apparent end $v=\infty$. Use $w=-1/v$ and the raw coordinates
$q_\tau^A=(\tau,\phi,\psi)$. With
$p_A=(N_t/\alpha,N_\phi,N_\psi)$ from
Eq.~\eqref{sm:eq:potential-poly}, define
\begin{align}
 \widehat C&=w^2C(u,-1/w)~,~
 \widehat N_{AB}=w^6N_{AB}(u,-1/w)~,\notag\\
 \widehat p_A&=w^2p_A(u,-1/w)~,~
 \widehat G(w)=\prod_{i=0}^3(1+x_iw)~.
 \label{sm:eq:reference-reciprocal-polynomials}
\end{align}
The polynomial degrees make these expressions regular at $w=0$.
The metric and potential are
\begin{align}
 \dd s^2={}&\frac{\widehat N_{AB}\dd q_\tau^A\dd q_\tau^B}
                    {(1+uw)^2\widehat C^2}
 +\frac{\widehat C}{(1+uw)^2}
       \left[-\frac{\dd u^2}{G(u)}
                    +\frac{\dd w^2}{\widehat G(w)}\right]~,\notag\\
 A={}&\frac{\sqrt3R_d}{\widehat C}\widehat p_A\dd q_\tau^A~,~
 \det g^{(\tau)}=-\frac{32604\widehat C^2}{(1+uw)^8}.
 \label{sm:eq:reference-reciprocal-fields}
\end{align}
An exact Bernstein bound gives $\widehat C>2000$ on
$[-3,-1]\times[-1/2,0]$. Together with the regular axis charts,
this proves smooth continuation through $w=0$, joining $v=+\infty$
to $v=-\infty$ inside the solution.  Causality does not persist throughout this deeper region (as in the case of the four-dimensional Kerr black hole). At the
regular point $(u,v)=(-2,10)$, exact bounds give
$-22<g(\partial_\Phi,\partial_\Phi)<-21$. The orbit of
$\partial_\Phi$, with period $2\pi$, is therefore a closed timelike
curve (see \smfile{4}). Let $w_s(u)$ be the smaller positive root of
$\widehat C(u,w)$. The connected regular coordinate region reached
from the inner horizon is
\begin{equation}
 -3<u<-1~,~ -\frac12<w<\min\{w_s(u),1/3\}~.
 \label{sm:eq:reference-inner-domain}
\end{equation}
Where $w_s(u)<1/3$, the boundary $\widehat C=0$ can be
approached from the regular region in
Eq.~\eqref{sm:eq:reference-inner-domain} before reaching the
axis at $w=1/3$. At selected such values of $u$, numerical
approaches to $w_s(u)$ from within this region find
$|F_{\mu\nu}F^{\mu\nu}|\sim|w-w_s|^{-4}$ (see \smfile{4}). Since the Ricci scalar
satisfies $R=F_{\mu\nu}F^{\mu\nu}/12$, this provides evidence of curvature
singularities there. The other boundary, $w=1/3$,
has a normalized degenerating vector
$\lambda_*\partial_T+\partial_\Phi+2\partial_\Psi$, with
$393<|\lambda_*|<394$. Its orbit cannot close while $T$ is
noncompact. This boundary has a Dirac-Misner-type axis defect:
its shrinking generator has nonclosed orbits with the prescribed
nonperiodic time coordinate. The obstruction is analogous to the
Misner string in Lorentzian Taub-NUT, where removing the axis defect
requires a periodic identification of time \cite{cgg15}.
Here no such identification is imposed. This obstructed axis and the
numerical curvature boundary are distinguished in the figure. We have not shown that this Kruskal extension is the maximal analytic extension of non-extremal black lenses. It would be interesting to prove maximality and to extend these results to the non-BPS extremal regime in which additional care is needed \cite{armas11}.

\subsection{Extension to a broader family}\sectionlabel{proposal:family}

\sectionlabel{sm:sec:family}

We now deform slightly the reference solution to determine which parameters can
change independently while preserving the lens conditions. An overall
rescaling changes its size. Varying the dimensionless parameters can
also change its geometry, so these variations require us to solve the
lens conditions again. We first establish a local four-parameter
solution of those conditions, then test exterior regularity at
additional parameter values. To change only the size, we introduce
a positive scale factor $\ell$.
For a solution $(g,A)$ with $C_0=-1$ as fixed in
Section~\ref{sm:app:compact-stationary}, expressed in the canonical
coordinates of Section~\ref{sm:sec:compact-metric-forms}, the rescaling
\begin{equation}
 g_\ell=\ell^2g~,~ A_\ell=\ell A~,
 \label{sm:eq:scale-family}
\end{equation}
preserves the field equations and regularity, including the $2\pi$
periods of the angular coordinates and the primitive rod generators
in Eq.~\eqref{sm:eq:lattice}. We restore the normalization of time and
radius at infinity with the rescaling of the coordinates $T_{\rm phys}=\ell T$ and
$r_{\rm phys}=\ell r$.
We next vary the dimensionless root positions and soliton parameters,
keeping the overall scale separate. We use the parametrization
\begin{gather}
 x=(-3,-1,h,2),\quad y=(Y,d,d,d),\quad C_0=-1~,\notag\\*
 a_1=a,\quad a_2=\ii b,\quad a_3=\ii c~,~ d<-3,\quad -1<Y<h<2~.\label{sm:eq:family-chart}
\end{gather}
The four parameters we vary are $\Xi=(h,Y,d,a)$. The lens
conditions determine the remaining real soliton coefficients $b,c$
and the charging parameter $\beta$. To write these conditions as real
equations, we separate the fixed phases of the seed quantities $t_i$
from Section~\ref{sm:sec:member}. The square-root choices give
$t=(\ii\widehat t_0,\ii\widehat t_1,\widehat t_2,\widehat t_3)$,
where all four $\widehat t_i$ are real. Explicitly,
\begin{equation}
 \widehat t_i=
 \begin{cases}
 -\sqrt{(Y-x_i)(x_i-d)^3}/G'(x_i),&i=0,1~,\\
 \sqrt{(x_i-Y)(x_i-d)^3}/G'(x_i),&i=2,3~.
 \end{cases}\label{sm:eq:family-real-roots}
\end{equation}
All roots on the right are positive real roots. Substituting these
parameters into Eq.~\eqref{sm:eq:spatial} and removing their common
nonzero phase gives the two real spatial equations
\begin{equation}
 E(\Xi,b,c)=f_0+f_b b+f_c c+f_pbc=0~.\label{sm:eq:family-spatial}
\end{equation}
Here $E=(E_1,E_2)$ is a two-component vector. Its coefficients are
the following real vectors, written in terms of the real coefficients
$\widehat t_i$ defined above:
\begin{align}
 f_0=\begin{pmatrix}\widehat t_0+\widehat t_1+2a\widehat t_0\\-a(\widehat t_0+\widehat t_1)-2\widehat t_1\end{pmatrix},
 f_b=\begin{pmatrix}a(\widehat t_2-\widehat t_3)-2\widehat t_3\\\widehat t_3-\widehat t_2-2a\widehat t_2\end{pmatrix},\notag\\*
 f_c=\begin{pmatrix}a(\widehat t_3-\widehat t_2)-2\widehat t_2\\\widehat t_2-\widehat t_3-2a\widehat t_3\end{pmatrix},
 f_p=\begin{pmatrix}\widehat t_0+\widehat t_1+2a\widehat t_1\\-a(\widehat t_0+\widehat t_1)-2\widehat t_0\end{pmatrix}.
 \label{sm:eq:family-coefficients}
\end{align}
To express the temporal rod condition using the same real coefficients,
let $E_d$ be the vector obtained from $E$ by replacing every $\widehat t_i$ by
$\widehat t_i/(d-x_i)$ and $E_Y$ use $(R_0/R_d)\widehat t_i/(Y-x_i)$, where
\begin{equation}
 R_0/R_d=-\sqrt{\frac{(Y+3)(Y+1)(h-Y)(2-Y)}
                       {(-3-d)(-1-d)(h-d)(2-d)}}~.
\end{equation}
The temporal rod condition in Eq.~\eqref{sm:eq:time} then becomes
\begin{equation}
 E_T=-(E_Y)_2-3\beta(E_d)_1
             +3\beta^2(E_d)_2+\beta^3(E_Y)_1=0~,
 \label{sm:eq:family-temporal}
\end{equation}
where the subscript on $(E_Y)_1,(E_Y)_2$ or $(E_d)_1,(E_d)_2$
selects the first or second component of the corresponding vector.
Equations~\eqref{sm:eq:family-spatial} and
\eqref{sm:eq:family-temporal} give three real equations for
$(b,c,\beta)$ at each specified value of $\Xi$.

We solve these equations by first treating the product $z=bc$ as an
independent variable. The two spatial equations are then linear in
$b,c$. Substituting their solution back into $z=bc$ gives a quadratic,
whose root is chosen to pass through the reference solution.
Writing $[f_b\ f_c]$ for the matrix with columns $f_b,f_c$,
its inverse gives $(b,c)^{\mathsf T}=q_0+q_1z$.
The coefficients $A_q,B_q,C_q$ impose the remaining equation
$A_qz^2+B_qz+C_q=0$. The solution that continues the reference branch is
\begin{align}
 q_0&=-[f_b\ f_c]^{-1}f_0~,~ q_1=-[f_b\ f_c]^{-1}f_p~,~
 A_q=(q_1)_1(q_1)_2~,~  C_q=(q_0)_1(q_0)_2, \notag\\
 B_q&=(q_0)_1(q_1)_2+(q_1)_1(q_0)_2-1~,~ 
 z=\frac{-B_q-\sqrt{B_q^2-4A_qC_q}}{2A_q}~,~ 
 \begin{pmatrix}b\\c\end{pmatrix}=q_0+q_1z. \label{sm:eq:family-dependent-radicals}
\end{align}
The resulting solitons $(a_1,a_2,a_3)=(a,\ii b,\ii c)$ continue
the values in Eq.~\eqref{sm:eq:roots}. Substituting these $b,c$ into
$E_d,E_Y$ fixes the coefficients of the temporal cubic. We divide
Eq.~\eqref{sm:eq:family-temporal} by $(E_Y)_1$ so that the coefficient
of $\beta^3$ is one. The quantities $p_c,q_c$ remove its quadratic
term under $\beta=x-c_2/3$:
\begin{equation}
 (c_0,c_1,c_2,1)=
 \frac{\big(-(E_Y)_2,-3(E_d)_1,3(E_d)_2,(E_Y)_1\big)}{(E_Y)_1},
 \quad p_c=c_1-\frac{c_2^2}{3},\quad
 q_c=\frac{2c_2^3}{27}-\frac{c_2c_1}{3}+c_0~.
\end{equation}
With these coefficients, the temporal equation is the monic cubic
$\beta^3+c_2\beta^2+c_1\beta+c_0=0$. Its real root is
\begin{equation}
 \beta=\sqrt[3]{-q_c/2+\sqrt{\mathfrak D}}
       +\sqrt[3]{-q_c/2-\sqrt{\mathfrak D}}
       -\frac{c_2}{3}~,~ \mathfrak D=(q_c/2)^2+(p_c/3)^3~.
 \label{sm:eq:family-cardano}
\end{equation}
Both cube roots denote real cube roots. The discriminant $\mathfrak D$
is positive at the reference parameters
$(h,Y,d,a)=(1/4,1/10,-14,5/8)$ and all parameter choices tested below,
so the temporal cubic has one real root there.

To show that the solution persists when $(h,Y,d,a)$ vary slightly,
we examine derivatives of the three constraints with respect to the
unknowns $(b,c,\beta)$. At the reference solution, the spatial
Jacobian determinant and the derivative of the normalized temporal
cubic $\widehat E_T=E_T/(E_Y)_1$ are nonzero:
\begin{equation}
 \det\frac{\partial(E_1,E_2)}{\partial(b,c)}
       \simeq 350.974~,~ \partial_\beta\widehat E_T>1.64
       \quad(-0.570\leq\beta\leq-0.568)~.
\end{equation}
The full constraint Jacobian is block triangular because the spatial
conditions do not depend on $\beta$. Thus the implicit-function theorem
gives a local solution for $(b,c,\beta)$. The following bounds establish
existence and uniqueness throughout a specified parameter box.

\begin{proposition}[Uniform lens-constraint chart]\label{sm:prop:constraint-chart}
For every $\Xi$ in the closed box
\begin{align}
 |h-\tfrac14|&\leq10^{-5}~,~ 
 |Y-\tfrac1{10}|\leq10^{-5}~,~
 |d+14|\leq10^{-3}~,~ 
 |a-\tfrac58|\leq10^{-5}, \label{sm:eq:constraint-box}
\end{align}
the two components of Eq.~\eqref{sm:eq:family-spatial} and
Eq.~\eqref{sm:eq:family-temporal} have exactly one solution $(b,c,\beta)$
in the following neighbourhood of the reference values. Each of
$b,c,\beta$ differs by at most $10^{-2}$ from its respective rational
centre given in \smfile{5}. These three centres approximate the values
in Eq.~\eqref{sm:eq:roots} to more than forty decimal places.
The selected solution depends real analytically on $(h,Y,d,a)$ in a
neighbourhood of the displayed parameter box and equals the exact
reference solution at $(1/4,1/10,-14,5/8)$.
\end{proposition}

\begin{proof}
For this proof, let $z=(b,c,\beta)$ and
$\mathcal E=(E_1,E_2,E_T)$, where $E_1,E_2$ are the components of
Eq.~\eqref{sm:eq:family-spatial}. Here $z$ is a vector, distinct from
the product $bc$ used in the quadratic solution above.
The vector $z_0$ consists of the three rational centres in the
proposition, meaning that each component is an exact ratio of integers.
The allowed $z$ form the closed box $|z_i-(z_0)_i|\leq10^{-2}$.
We choose a nonsingular rational matrix $\mathsf B_0$ approximating
the inverse constraint Jacobian at the reference point. Its entries
are given in \smfile{5}.
To solve $\mathcal E=0$,
we use the iteration $z\mapsto z-\mathsf B_0\mathcal E(\Xi,z)$.
Interval bounds that include all rounding errors give, uniformly on both boxes,
\begin{equation}
 \|I-\mathsf B_0\partial_z\mathcal E\|_\infty<0.423~,~ |[z-\mathsf B_0\mathcal E(\Xi,z)-z_0]_i|
  <(0.000394,\,0.000941,\,0.00835)_i<0.01~.
\end{equation}
The second bound keeps each iterate inside the closed box for
$(b,c,\beta)$. The first makes the distance between two iterates at
most $0.423$ times the distance between their previous values (see \smfile{5}).
Consequently repeated iteration converges to one fixed point, and
two distinct fixed points are impossible. This is the contraction
principle~\cite{krantz-parks}. Since $\mathsf B_0$ is invertible, a fixed point solves
$\mathcal E=0$. The same derivative bound makes
$\partial_z\mathcal E$ nonsingular. The analytic implicit-function
theorem~\cite{krantz-parks} then states that these analytic equations determine
$(b,c,\beta)$ as locally convergent power series in $(h,Y,d,a)$.
Substitution of the exact reference radicals identifies the selected branch.
\end{proof}
This proves local solvability of the lens conditions throughout the
box in Eq.~\eqref{sm:eq:constraint-box}. It does not by itself establish regularity
of the resulting fields, which we test next. The relation to independent physical charges is examined in
Section~\ref{proposal:inverse}. For the sampled values of $(h,Y,d,a)$, we evaluate the branch formulas
\eqref{sm:eq:family-dependent-radicals} and
\eqref{sm:eq:family-cardano} and reconstruct $C$ and
$-\mathcal N_T$. These are the polynomials used in
Section~\ref{sm:sec:positivity} to test exterior regularity and the
existence of a global time function. We test parameter values in
\begin{equation}
 0.22\leq h\leq 0.28~,~ 0.08\leq Y\leq 0.12~,~ -16\leq d\leq-12~,~ 0.55\leq a\leq 0.70~~.
 \label{sm:eq:sampled-box}
\end{equation}
At every tested parameter value in these intervals, the asymptotic
radial coefficient $k_\infty$ defined in
Section~\ref{sm:sec:boundary} and all Bernstein coefficients of
$C$ and $-\mathcal N_T$ are positive. We repeated the calculation
at higher precision for the sample with the smallest lower bound on
$C$ and found the same signs as shown in \smfile{5}.
The sixteen endpoint combinations of the four intervals also pass
boundary, Maxwell patch and field equation checks, with positive
area and surface gravity.
We expect regularity throughout the box~\eqref{sm:eq:sampled-box},
but the numerical checks cover only the sampled solutions.

\FloatBarrier

\section{Charges, magnetic data and the first law}\sectionlabel{proposal:charges}
We compute the conserved charges at infinity and compare them with
the surface charges on the horizon. We evaluate the disc contribution
directly from the fields so that we can test the first law and the
Smarr relation.

\sectionlabel{sm:sec:thermodynamics}

\subsection{Conserved charges at infinity}
We compute the mass, angular momenta and electric charge from the fields
at infinity, then express them directly in terms of $(h,Y,d,a)$.
We first identify the asymptotic coefficients that determine these
charges, and then evaluate them using the field formulas of
Section~\ref{sm:app:compact-stationary}. We use the time-translation generator $K=\partial_T$ and the angular
generators $m_i=\partial_i$, $i=\Phi,\Psi$, with their normalization
and $2\pi$ periods fixed in Section~\ref{sm:sec:compact-metric-forms}.
Lowering their indices with the metric gives the one-forms
$K^\flat=g_{\mu\nu}K^\nu\dd x^\mu$ and
$m_i^\flat=g_{\mu\nu}m_i^\nu\dd x^\mu$.
For an oriented three-surface $\mathcal S$, we define the gravitational
Komar quantities
\begin{equation}
 M_K[\mathcal S]=-\frac{3}{32\pi G_5}\int_{\mathcal S}\star\dd K^\flat~,~ J_i^K[\mathcal S]=\frac{1}{16\pi G_5}
                    \int_{\mathcal S}\star\dd m_i^\flat~.
 \label{sm:eq:komar-def}
\end{equation}
At infinity these agree with the ADM mass and angular momenta.
The ADM linear momentum vanishes in this stationary asymptotic frame.
For the electric charge, we use the gauge
$A^{(o)}=A-A_\infty$ of Section~\ref{sm:sec:compact-metric-forms},
in which the potential vanishes at infinity:
\begin{equation}
 Q=\frac{1}{16\pi G_5}\int_{S^3_\infty}
       \left(\star F+\frac{A^{(o)}\wedge F}{\sqrt3}\right)
   =\frac{1}{16\pi G_5}\int_{S^3_\infty}\star F~.
 \label{sm:eq:electric-charge}
\end{equation}
This normalization follows from Eq.~\lettereq{eq:action}{1} of the letter. We evaluate these surface integrals by reading the leading departures
from the asymptotically flat metric and vanishing potential.
We write $u=-1-\epsilon(1-q)$, $v=-1+\epsilon q$ and
$r^2=k_\infty/\epsilon$, where $q=\sin^2\theta$ and
$k_\infty$ is fixed in Section~\ref{sm:sec:boundary}.
The required large-$r$ expansions are
\begin{align}
 g_{TT}&=-1+\frac{\mu}{r^2}+O(r^{-4})~,~
 g_{T\Phi}=-\frac{\jmath_\Phi\sin^2\theta}{r^2}+O(r^{-4})~,~
 g_{T\Psi}=-\frac{\jmath_\Psi\cos^2\theta}{r^2}+O(r^{-4})~,\notag\\
 A_T^{(o)}&=\frac{e_\infty}{r^2}+O(r^{-4})~.
\end{align}
Their coefficients give $G_5M=3\pi\mu/8$,
$G_5J_i=\pi\jmath_i/4$ and $G_5Q=-\pi e_\infty/4$.

\sectionlabel{sm:sec:metric-charge-derivatives}
Only the first derivatives of these field components at infinity
are needed. We use $C,\mathcal J$ from Eq.~\eqref{sm:eq:compact-CJ}
and the one-form $\boldsymbol R=R_\phi\dd\phi+R_\psi\dd\psi$ from
Eq.~\eqref{sm:eq:compact-rotation}. We express the seed differentials
in terms of the canonical ones through $\dd q^A=P^A{}_B\dd X^B$,
as in Section~\ref{sm:sec:compact-metric-forms}.
Thus $P^t{}_i$ is the coefficient of $\dd X^i$ in $\dd t$,
with $i=\Phi,\Psi$. The components to be expanded are
\begin{align}
 g_{TT}=-\frac{\alpha^2\mathcal J}{C^2}~,~
 A_T^{(o)}=\alpha\sqrt3\left[\frac{\beta}{\alpha}
                  +\frac{\partial_\beta C}{2C}\right]-A_{T,\infty}~,~
 g_{Ti}=-\frac{\alpha}{C^2}\left(
 \mathcal J P^t{}_i+R_\phi P^\phi{}_i+R_\psi P^\psi{}_i\right)~~.
 \label{sm:eq:compact-charge-components}
\end{align}
Here $A_{T,\infty}$ is the constant value subtracted at infinity as done in \smfile{3}.
The derivative $\partial_\beta C$ holds the seed parameters and
coordinates fixed, before imposing the lens constraints or applying $P$.
It is the parameter derivative in the potential formula
\eqref{sm:eq:compact-generated-potential}, distinct from the
coordinate derivatives used to extract the charges.

To obtain the derivative formulas in Eq.~\lettereq{eq:charges}{9}
of the letter, set $s=x_1=-1$. The radial coefficient is
$k_\infty=4C(s,s)/G'(s)$ at $C_0=-1$.
Indeed, $K_p(u,v)=-K_p(v,u)$, so $K_p(s,s)=0$.
Equation~\eqref{sm:eq:compact-CJ} then gives
$C(s,s)=\alpha H_p(s,s)$, with $H_p=\delta^2H$ as defined in
Eq.~\eqref{sm:eq:compact-seed-polynomials}.
We evaluate the field components after cancelling any removable
factors in their rational expressions.
Along $u=s$, we have $v-s=k_\infty/r^2$ and $\theta=\pi/2$.
The first $v$ derivatives of $g_{TT},A_T^{(o)},g_{T\Phi}$ at
$(s,s)$ therefore give $\mu,e_\infty,-\jmath_\Phi$, respectively,
after multiplication by $k_\infty$.
Along $v=s$, we have $u-s=-k_\infty/r^2$ and $\theta=0$,
so $-\jmath_\Psi=-k_\infty\partial_u g_{T\Psi}(s,s)$.
This explains the positive sign in the formula for $J_\Psi$
and the negative sign in that for $J_\Phi$ in
Eq.~\lettereq{eq:charges}{9}.
The factors $\sin^2\theta$ and $\cos^2\theta$ in their respective
metric components equal one on these two paths.

\sectionlabel{sm:sec:explicit-charges}
We now evaluate these asymptotic derivatives algebraically, so that
the charges can be computed without taking numerical limits at infinity.
The independent parameters are $(h,Y,d,a)$, and
$b,c,\beta$ are fixed by Eqs.~\eqref{sm:eq:family-dependent-radicals}
and \eqref{sm:eq:family-cardano}.
We use $x=(-3,-1,h,2)$, $y=(Y,d,d,d)$,
$g_i=\prod_{j\ne i}(x_i-x_j)$ and $g=G'(s)=6(h+1)$. The mass and electric charge require two derivatives of the seed
polynomials: $\mathcal H=\tfrac12(\partial_vH_p-\partial_uH_p)(s,s)$
and $\mathcal K=\partial_vK_p(s,s)$.
Here $H_p=\delta^2H$ and $K_p=\delta^2K$ come from
$H=H_{01},K=K_{01}$ in Eq.~\eqref{sm:eq:explicit-basic-functions}.
The charging parameter $\beta$ mixes these two contributions in
$M$ and $Q$. The first derivative combination evaluates to
\begin{align}
 \mathcal H=\frac{Y-d}{2}\bigg[
 &\gamma_0(d+1)^2
 -\frac{3\gamma_1(h+1)(d+3)^2}{5(h+3)}
 +\frac{2\gamma_2(h+1)(d-2)^2}{5(2-h)}
 -\frac{6\gamma_3(d-h)^2}{(2-h)(h+3)}\bigg], \label{sm:eq:explicit-H}\\
 (\gamma_0,\gamma_1,\gamma_2,\gamma_3)
 &=\big(1+a^2b^2c^2,\ a^2+b^2c^2,
          -b^2-a^2c^2,\ -c^2-a^2b^2\big). \notag
\end{align}
To compute $\mathcal K$ and the angular coefficients, we reuse the six
root pairs $01,02,03,12,13,23$ of Section~\ref{sm:app:aux}.
We write $e=\{i,j\}$ for one pair and $\bar e$ for its complement.
The following quantities evaluate the pair functions and their parameter
derivatives. In particular, $r_e(w)=r_{ij}(w,w)$ uses the pair
function $r_{ij}(u,v)$ defined in Section~\ref{sm:app:aux},
and $R_e=a_e r_e(s)$:
\begin{align}
 a_{\{0,j\}}&=a_j~,~  a_{\{i,j\}}=-a_k\quad
       (\{i,j,k\}=\{1,2,3\})~,~
 q_{ne}=\sqrt{y_n-x_i}\sqrt{y_n-x_j}~,~ 
 Q_e=\prod_{n=0}^3q_{ne},\notag\\
 \Delta_e&=(x_i-x_j)^2~,~ r_e(w)=\sum_{i\in e}\frac{(w-x_i)^2}{g_i}~,~ 
 R_e=a_e r_e(s)~,~ 
 \Lambda_{ne}=\frac12\sum_{i\in e}\frac1{y_n-x_i}. \label{sm:eq:charge-pair-data}
\end{align}
The index $n=0,1,2,3$ selects $y_n$, and
$\partial_{y_n}q_{ne}=\Lambda_{ne}q_{ne}$.
We use the square-root prescription of Section~\ref{sm:sec:member},
in which a negative real argument has root $\ii\sqrt{|x|}$.
The two roots in $q_{ne}$ are multiplied separately, with those
choices, just as in the field construction.

The soliton operators $S_i$ of Section~\ref{sm:app:aux} evaluate
these functions at transformed coordinates. To perform the same
operations at infinity, we write their maps as
$h_{\mathfrak m}(z)=(A_{\mathfrak m}z+B_{\mathfrak m})/(C_{\mathfrak m}^{\rm m}z+D_{\mathfrak m}^{\rm m})$.
The index ${\mathfrak m}=0$  denotes the identity map, with
$(A_0,B_0,C_0^{\rm m},D_0^{\rm m})=(1,0,0,1)$.
For ${\mathfrak m}=1,2,3$ and $\{j,k\}=\{1,2,3\}\setminus\{{\mathfrak m}\}$,
the existing maps $h_{\mathfrak m}$ have the coefficients below.
The superscript $\mathrm m$ distinguishes the map coefficients
$C_0^{\rm m},D_0^{\rm m}$ from the metric normalization $C_0$
and the replacement $D_0$ defined before Eq.~\eqref{sm:eq:time}.
\begin{align}
 A_{\mathfrak m}&=x_jx_k-x_0x_{\mathfrak m}~,~ D_{\mathfrak m}^{\rm m}=-A_{\mathfrak m}, \notag\\
 B_{\mathfrak m}&=x_0x_{\mathfrak m}(x_j+x_k)-x_jx_k(x_0+x_{\mathfrak m})~,~ 
 C_{\mathfrak m}^{\rm m}=x_j+x_k-x_0-x_{\mathfrak m}, \notag\\
 d_{\mathfrak m}&=A_{\mathfrak m}D_{\mathfrak m}^{\rm m}-B_{\mathfrak m}C_{\mathfrak m}^{\rm m}~,~ 
 \mathfrak z_{\mathfrak m}=C_{\mathfrak m}^{\rm m}s+D_{\mathfrak m}^{\rm m}~,\notag\\*
 \lambda_{{\mathfrak m} n}&=(A_{\mathfrak m}-C_{\mathfrak m}^{\rm m}y_n)s+B_{\mathfrak m}-D_{\mathfrak m}^{\rm m}y_n~,~ 
 \nu_{{\mathfrak m} n}=A_{\mathfrak m}-C_{\mathfrak m}^{\rm m}y_n. \label{sm:eq:charge-mobius-data}
\end{align}
Here $d_{\mathfrak m}$ is the determinant of the map coefficients and $\mathfrak z_{\mathfrak m}$
is its denominator at $s$. The factors $\lambda_{{\mathfrak m} n}$ and $\nu_{{\mathfrak m} n}$
are the value and derivative at $s$ of the numerator of $h_{\mathfrak m}(z)-y_n$.
The image $z_{\mathfrak m}=h_{\mathfrak m}(s)$ is another root, whose index $\iota_{\mathfrak m}$ is
defined by $z_{\mathfrak m}=x_{\iota_{\mathfrak m}}$. Explicitly,
$(z_0,z_1,z_2,z_3)=(s,x_0,x_3,x_2)$ and
$(\iota_0,\iota_1,\iota_2,\iota_3)=(1,0,3,2)$.

Expanding $S_1S_2S_3$ selects either the original or the transformed
term from each factor. A subset $I\subset\{1,2,3\}$ records which
transformed terms are selected. Its weight is $\sigma_I\eta_I$,
where $\eta_I=\prod_{i\in I}a_i^2$ and $\sigma_I=(-1)^{|I|}$.
The combined coordinate map is labelled by $\mu(I)$:
\begin{equation}
 \begin{array}{c|cccc}
 {\mathfrak m}=\mu(I)&0&1&2&3\\\hline
 I&\varnothing,\{1,2,3\}&\{1\},\{2,3\}&
           \{2\},\{1,3\}&\{3\},\{1,2\}
 \end{array}.
\end{equation}
Thus each unrestricted subset sum below has eight terms.
For the pair-dependent operator $S'$ only two operations contribute.
Their labels form $S_{\{0,j\}}=\{1,2,3\}\setminus\{j\}$ and
$S_{\{i,j\}}=\{i,j\}$ for $i,j\ne0$.
These map evaluations give the combination $\mathcal K$ needed
for $M$ and $Q$:
\begin{equation}
 \mathcal K=-\sum_e a_e q_{0e}q_{1e}q_{2\bar e}q_{3\bar e}
       \sum_{I\subset S_e}\eta_I\frac{\mathfrak z_{\mu(I)}^2}{d_{\mu(I)}}
                    r_e(z_{\mu(I)}).
 \label{sm:eq:explicit-K}
\end{equation}

For the angular momenta we need the asymptotic rotation terms as well
as the mass coefficient. We obtain them from the seed functions
$Z,\omega_i^\phi,\omega_i^\psi$ in
Eqs.~\eqref{sm:eq:explicit-basic-functions} and
\eqref{sm:eq:explicit-omega}.
We expand these auxiliary functions along the path
$u=s-\epsilon/2$, $v=s+\epsilon/2$, corresponding to $q=1/2$
in the radial map. Thus $u$ and $v$ approach $s$ from opposite
sides at equal rates as $\epsilon\to0$. The functions can contain
negative powers of $\epsilon$.
We expand each function and denote its constant term by
$\mathcal Z,\mathsf P_i,\mathsf W_i$, respectively.
The charging parameter combines them into two rotation coefficients
$\mathcal B_J,\mathcal C_J$. We then use $L_v$ and $L_u$, the primitive $2\pi$-periodic Killing
vectors that vanish on the axes $v=x_1$ and $u=x_1$.
They define $\partial_\Phi=L_v$ and $\partial_\Psi=L_u$ in
Section~\ref{sm:sec:compact-metric-forms}, fixing the angular
directions used to measure the momenta.

For the angular sums we use the contraction $\mathfrak c$ of
the six root-pair entries defined in Section~\ref{sm:app:aux}.
To evaluate a pair contribution at $s=x_1$, we distinguish the pair
containing the root label $1$ from its complement.
For each $e$, let $p_e$ be the member of $\{e,\bar e\}$ containing
$1$, let $t_e$ be its other index, and let $j_e,k_e$ be the two
indices in its complement. We denote the constant Laurent coefficient
of $\mathcal T_e(s-\epsilon/2,s+\epsilon/2)$ by
$\mathcal T_e^{(0)}$, where $\mathcal T_e$ is the root-pair entry defined in
Section~\ref{sm:app:aux}.
The factor $\Gamma=G''(s)/(2G'(s))$ comes from expanding the
denominator $G(v)$:
\begin{align}
 \mathcal T_e^{(0)}=\frac{a_e^2-1}{g^2}
 \big[(s-x_{j_e})(s-x_{k_e})
      -(s-x_{t_e})(2s-x_{j_e}-x_{k_e})\big]~,~
 V_e^{(0)}=\Delta_{\bar e}Q_e\mathcal T_e^{(0)}~,~
 \Gamma=\frac16-\frac1{h+1}.
\end{align}
The factor $V_e^{(0)}$ inserts this constant term into the contraction
in $Z$. With $R_i$ as in Section~\ref{sm:app:aux}, we have
$\omega_i^\phi=R_i\partial_{y_i}Z$ and hence
$\mathsf P_i=R_i\partial_{y_i}\mathcal Z$ for $i=0,1$,
keeping the four $y_i$ independent during differentiation and setting
$y=(Y,d,d,d)$ afterward. In the following sums ${\mathfrak m}=\mu(I)$ and the indices
on $y$ run from $0$ to $3$. Products of pair-indexed lists are
taken entry by entry, so
$(V^{(0)}\Lambda_i)_e=V_e^{(0)}\Lambda_{ie}$:
\begin{align}
 \mathcal Z={}&-\sum_{I\subset\{1,2,3\}}
 \frac{\sigma_I\eta_I}{g d_{\mathfrak m}^2}
 \left[\sum_j\nu_{{\mathfrak m} j}\prod_{k\ne j}\lambda_{{\mathfrak m} k}
                      -\Gamma\prod_j\lambda_{{\mathfrak m} j}\right]
 +\mathfrak c(R,R,V^{(0)}),\label{sm:eq:explicit-Z}\\
 \mathsf P_i={}&R_i\bigg\{
 \sum_{I\subset\{1,2,3\}}\frac{\sigma_I\eta_I}{g d_{\mathfrak m}^2}
 \bigg[(C_{\mathfrak m}^{\rm m}-\Gamma\mathfrak z_{\mathfrak m})\prod_{j\ne i}\lambda_{{\mathfrak m} j}
       +\mathfrak z_{\mathfrak m}\sum_{j\ne i}\nu_{{\mathfrak m} j}
                         \prod_{k\ne i,j}\lambda_{{\mathfrak m} k}\bigg]
 +\mathfrak c(R,R,V^{(0)}\Lambda_i)\bigg\}.\label{sm:eq:explicit-P}
\end{align}
The remaining coefficients $\mathsf W_i$ use the same maps.
Their factor $\tau_{{\mathfrak m} e}$ has two forms according to whether the
transformed root $z_{\mathfrak m}=x_{\iota_{\mathfrak m}}$ belongs to the pair $e$.
If it does, a denominator in the transformed pair function vanishes
there and must be expanded before taking the constant term.
Combining $\mathsf P_i,\mathsf W_i$ with the powers of $\beta$ in
Eq.~\eqref{sm:eq:inverse-numerators} gives the charged rotation
coefficients $\mathcal B_J,\mathcal C_J$:
\begin{align}
 \tau_{{\mathfrak m} e}&=
 \begin{cases}
 \displaystyle\frac{d_{\mathfrak m}}{\mathfrak z_{\mathfrak m}^2
               \prod_{j\in e}(z_{\mathfrak m}-x_j)},&\iota_{\mathfrak m}\notin e,\\[5pt]
 \displaystyle\frac{C_{\mathfrak m}^{\rm m}}{\mathfrak z_{\mathfrak m}(z_{\mathfrak m}-x_j)}
       +\frac{d_{\mathfrak m}}{\mathfrak z_{\mathfrak m}^2(z_{\mathfrak m}-x_j)^2},
       &e=\{\iota_{\mathfrak m},j\},
 \end{cases}\notag\\
 \mathsf W_i&=\sum_e R_e q_{i\bar e}
           \prod_{j\ne i}q_{je}
           \sum_{I\subset S_e}\eta_I\tau_{\mu(I)e}~,~ i=0,1,\notag\\
 \mathcal B_J&=\mathsf P_0-3\beta^2\mathsf P_1
                       +\beta^3\mathsf W_0-3\beta\mathsf W_1,\notag\\
 \mathcal C_J&=-\mathsf W_0+3\beta^2\mathsf W_1
                       -\beta^3\mathsf P_0+3\beta\mathsf P_1.
 \label{sm:eq:explicit-BC}
\end{align}

Finally, the conversion to the canonical angular directions requires
the components of $L_v$ and $L_u$, as specified in
Section~\ref{sm:sec:compact-metric-forms}.
Their spatial components are determined by $U=U_1,V=V_1$ of
Eq.~\eqref{sm:eq:UV}, evaluated with
$(a_1,a_2,a_3)=(a,\ii b,\ii c)$.
For the time components we use the replacements of
Eq.~\eqref{sm:eq:time}, with $R_1=R_d$.
Thus $(U_Y,V_Y)=D_0(U,V)$ and
$(U_d,V_d)=D_d(U,V)$. The rod formulae give
$\tau_v=L_v^t/(2\sqrt{C_0})$ and
$\tau_u=L_u^t/(2\sqrt{C_0})$ as
\begin{equation}
 \tau_v=U_Y+3\beta V_d-3\beta^2U_d-\beta^3V_Y~,~ \tau_u=-V_Y-3\beta U_d+3\beta^2V_d+\beta^3U_Y.
 \label{sm:eq:explicit-time-components}
\end{equation}
With the specified square-root choices,
$U,V,\tau_u,\tau_v$ are imaginary, whereas
$\mathcal H,\mathcal K,\mathcal Z,\mathcal B_J,\mathcal C_J$ are real.
The four conserved charges are
\begin{equation}
 \begin{aligned}
 G_5M&=\frac{3\pi\ell^2}{g}
           \big[(1+\beta^2)\mathcal H+2\beta\mathcal K\big]~,~
 G_5Q=-\frac{\sqrt3\pi\ell^2}{g}
           \big[(1+\beta^2)\mathcal K+2\beta\mathcal H\big]~,\\
 G_5J_\Phi&=-2\pi\ii\ell^3
           \big[U\mathcal B_J+V\mathcal C_J-\mathcal Z\tau_v\big]~,~
 G_5J_\Psi=-2\pi\ii\ell^3
           \big[V\mathcal B_J+U\mathcal C_J+\mathcal Z\tau_u\big]~,
 \end{aligned}
 \label{sm:eq:explicit-family-charges}
\end{equation}
where we have restored the factors of $\ell$ introduced in Eq.~\eqref{sm:eq:scale-family} in the expressions of the charges. The factors of $\ii$ in the angular formulas therefore give real
angular momenta. To obtain these expressions, we substitute
$C,\mathcal J$ from Eq.~\eqref{sm:eq:compact-CJ} and
$R_\phi,R_\psi$ from Eq.~\eqref{sm:eq:compact-rotation}
into Eq.~\eqref{sm:eq:compact-charge-components}, extract
the first coordinate derivatives at $(s,s)$, and use
Eq.~\lettereq{eq:charges}{9} of the letter.
All ingredients are explicit functions of $(h,Y,d,a)$ and the
dependent parameters fixed by
Eqs.~\eqref{sm:eq:family-dependent-radicals} and
\eqref{sm:eq:family-cardano}.
We compare independent evaluations of the sums for the charges at infinity
in \smfile{6}.

\subsection{Horizon charges and magnetic data}
We compare the charges measured on the horizon with those at infinity
and compute the disc contribution to the first law independently of the
Smarr relation.
We first evaluate the surface integrals numerically for the
reference solution. For the general non-extremal family we then
derive the temperature, angular velocities and potentials from
the rods and evaluate the horizon Komar charges and the disc
conjugate in closed form.

\sectionlabel{sm:sec:horizon-observables}
We work in the canonical coordinates of
Section~\ref{sm:sec:compact-metric-forms}, with $g_{TT}\to-1$ at
infinity and both angles of period $2\pi$. In the parametrization
of Eq.~\eqref{sm:eq:family-chart}, the horizon is at $v=x_2=h$.
Equation~\eqref{sm:eq:regular-horizon-generator} fixes
$\xi=K+\Omega_i m_i$ and $T_H=\kappa_H/(2\pi)$. For the induced
metric $\gamma$ in Eq.~\eqref{sm:eq:horizon-bundle-metric}, the
spacetime determinant and Eq.~\eqref{sm:eq:extension-identities}
give the volume density in $(u,\Phi,\Psi)$ coordinates
\begin{equation}
 \sqrt{\det \gamma}=\frac{|\det P|\,|G'(x_2)|}
                         {2\kappa_H(u-x_2)^2}.
\end{equation}
Integrating over $x_0\leq u\leq x_1$ and the two angular periods
$0\leq\Phi,\Psi<2\pi$ gives
the area in Eq.~\lettereq{eq:horizon}{8} of the letter (\smfile{6}).

The Komar integrals in Eq.~\eqref{sm:eq:komar-def} measure the
gravitational contributions to the mass and angular momenta on $H$.
For each Killing vector $k=K,m_\Phi,m_\Psi$ we write
$k^\flat=g_{\mu\nu}k^\nu\dd x^\mu$ for its dual one-form.
Its components along $T,\Phi,\Psi$ are
$g_{Ak}=g_{AB}k^B$. Integrating over the angles gives
\begin{equation}
 \int_H\star\dd k^\flat
 =4\pi^2\int_{x_0}^{x_1}
     \sqrt{-g}\,g^{vv}g^{TA}\partial_v g_{Ak}\,\dd u~,~ k=K,m_\Phi,m_\Psi.
\end{equation}
Before setting $v=h$, we cancel the zero of $g^{vv}$ against
the pole of $g^{TA}$. The product $\sqrt{-g}\,g^{vv}g^{TA}$ then
has a finite horizon limit. The one-form dual to the horizon generator
is $\xi^\flat=K^\flat+\Omega_i m_i^\flat$. We check the three integrals
using $\int_H\star\dd\xi^\flat=-2\kappa_HA_H$~\cite{klfirstlaw}.
With the normalizations in Eq.~\eqref{sm:eq:komar-def} this gives
\begin{equation}
 M_K[H]=\frac{3\kappa_H A_H}{16\pi G_5}
                   +\frac32\Omega_i J_i^K[H].
 \label{sm:eq:horizon-komar}
\end{equation}

The Maxwell flux can change between the horizon and infinity since
$\dd\star F=-F\wedge F/\sqrt3$. The Page three-form is closed wherever the
potential is defined. In the gauge $A^{(o)}$ that vanishes at infinity
the two horizon charges are
\begin{equation}
 Q_H^{\rm Max}=\frac{1}{16\pi G_5}\int_H\star F~,~
 Q_H^{\rm Page,(o)}=\frac{1}{16\pi G_5}\int_H
 \left(\star F+\frac{A^{(o)}\wedge F}{\sqrt3}\right).
 \label{sm:eq:horizon-electric-integrals}
\end{equation}
For the Maxwell integral we replace $\partial_v g_{Ak}$
in the Komar integrand by $F_{vA}=\partial_v A_A^{(o)}$.
For the Page integral we also include the coefficient of
$\dd u\wedge\dd\Phi\wedge\dd\Psi$ in $A^{(o)}\wedge F/\sqrt3$,
namely $(A_\Psi^{(o)}\partial_u A_\Phi^{(o)}
-A_\Phi^{(o)}\partial_u A_\Psi^{(o)})/\sqrt3$.

To compare the Page integral with $Q$ we must account for the change
of gauge patch at the finite axis~\cite{hot07}. The potential $A^{(o)}$
is regular on the outer axes. On the finite axis, the circle generated
by $m_D=2m_\Phi+m_\Psi$ shrinks to zero size. This axis represents a
disc $D$ ending on the horizon. With $\Phi_D$ the disc potential
of the letter, $A^{(o)}(m_D)|_D=-\Phi_D$. As in
Eq.~\eqref{sm:eq:gauge-cert}, we use a local angle $\chi_D$
generated by $m_D$. The regular potential on this axis is
$A^{(D)}=A^{(o)}+\Phi_D\dd\chi_D$.
Applying Stokes' theorem separately in these two patches leaves a
term on their common boundary. We denote its contribution to the
electric charge by $Q_{\rm seam}$.
Let $A_{\Phi,DH}^{(o)}=A^{(o)}(m_\Phi)|_{D\cap H}$ at the
disc-horizon junction. With the patch and surface orientations fixed
above, the boundary term and the conserved charge are
\begin{equation}
 G_5Q_{\rm seam}=-\frac{\pi\Phi_D A_{\Phi,DH}^{(o)}}{4\sqrt3}~,~
 Q_H^{\rm Page,(o)}+Q_{\rm seam}=Q.
 \label{sm:eq:page-seam}
\end{equation}
The difference $Q-Q_H^{\rm Max}$ is therefore the sum of
$Q_{\rm seam}$ and the $A^{(o)}\wedge F$ contribution to the
Page integral in Eq.~\eqref{sm:eq:horizon-electric-integrals}.

We now evaluate the two potentials entering the first law.
With $\varphi=-\iota_\xi A^{(o)}$ we have $\varphi|_\infty=0$
and $\Phi_e=\varphi|_H$. In the same gauge the disc potential is
\begin{equation}
 \Phi_D=-A^{(o)}(m_D)|_D.
 \label{sm:eq:disc-potential}
\end{equation}
By Eq.~\eqref{sm:eq:gauge-cert}, $A^{(o)}(\xi)$ is constant on the
horizon and $A^{(o)}(m_D)$ is constant on the disc. We can thus
evaluate $\Phi_e$ at $(u,v)=(-2,h)$ and $\Phi_D$ at $(-3,(h-1)/2)$.

To compute the conjugate $\mathcal Q_D$ in the first law~\cite{klfirstlaw},
we introduce a magnetic potential $U_\Phi$. We orient $D$ by
$\dd v\wedge\dd\Phi$ and use the primitive complementary circle
generated by $m_\Phi$ with period $2\pi$. With these conventions
\begin{equation}
 \Theta=\tfrac12\iota_\xi\star F-\frac{\varphi F}{\sqrt3}~,~
 \widehat\Theta=\Theta+\frac{\Phi_e F}{\sqrt3}~,~
 \dd U_\Phi=\iota_{m_\Phi}\widehat\Theta~,~
 G_5\mathcal Q_D=-\frac{\pi}{2}\,U_\Phi|_H.
 \label{sm:eq:disc-conjugate}
\end{equation}
The Maxwell equation stated above, the Bianchi identity $\dd F=0$,
and stationarity imply
$\dd\widehat\Theta=0$. In particular,
$\dd\varphi=\iota_\xi F$ cancels the two contributions to $\dd\Theta$.
Axial symmetry then implies that $\iota_{m_\Phi}\widehat\Theta$ is
closed. We fix $U_\Phi=0$ on the outer $m_\Phi$ axis and integrate
from this axis to the horizon along $u=-2$, within the outer gauge
patch. Equation~\eqref{sm:eq:disc-conjugate} then gives
$G_5\mathcal Q_D=-\tfrac{\pi}{2}\int_{-1}^h
\partial_v U_\Phi(-2,v)\,\dd v$. To evaluate this integral directly
from the fields, we take the $v$ component of
$\dd U_\Phi=\iota_{m_\Phi}\widehat\Theta$ and obtain
\[
 \partial_v U_\Phi
 =\frac{\sqrt{-g}}{2}\big(F^{\Psi u}-\Omega_\Psi F^{Tu}\big)
 -\frac{\Phi_e-\varphi}{\sqrt3}\,\partial_v A_\Phi^{(o)}~.
\]

\emph{Direct numerical evaluation.}
For the reference solution in Eq.~\lettereq{eq:member}{4} of the letter
we use Gauss-Legendre integration in $u$ from $-3$ to $-1$ for the
horizon charges and in $v$ from $-1$ to $h$ for $U_\Phi|_H$.
These one-dimensional integrals require only the fields and their
first derivatives. We cancel common factors before evaluating a
quotient at a zero of its denominator.
For the reference lens, \smfile{6} gives the patch contribution and
compares the exact horizon charges and disc conjugate with direct integration.
Table~\ref{sm:tab:lens-charges} gives the results in units of the
length scale $\ell$ of Eq.~\eqref{sm:eq:scale-family}.
The horizon Komar mass accounts for only a small fraction of the
mass at infinity. The horizon Maxwell charge has the opposite
sign to $Q$. Including the potential and patch contributions in
Eqs.~\eqref{sm:eq:horizon-electric-integrals} and \eqref{sm:eq:page-seam}
recovers the charge at infinity.
\begin{table}[htbp]
\centering
\begin{tabular}{lrr}
\toprule
Gravitational charge & Infinity & Horizon (Komar)\\
\midrule
$G_5M/\ell^2$, $G_5M_K[H]/\ell^2$ & $12092.1$ & $38.1911$\\
$G_5J_\Phi/\ell^3$, $G_5J_\Phi^K[H]/\ell^3$ & $-136553$ & $-1105.92$\\
$G_5J_\Psi/\ell^3$, $G_5J_\Psi^K[H]/\ell^3$ & $-476644$ & $-1273.93$\\
\midrule
Horizon geometry & \multicolumn{2}{r}{Value}\\
\midrule
$\ell\kappa_H$ & \multicolumn{2}{r}{$1.77785\times10^{-4}$}\\
$\ell T_H$ & \multicolumn{2}{r}{$2.82954\times10^{-5}$}\\
$A_H/\ell^3$ & \multicolumn{2}{r}{$651365$}\\
$\ell\Omega_\Phi$ & \multicolumn{2}{r}{$-0.00831788$}\\
$\ell\Omega_\Psi$ & \multicolumn{2}{r}{$-0.00914820$}\\
\midrule
Electric contributions & \multicolumn{2}{r}{Value}\\
\midrule
$G_5Q/\ell^2$ & \multicolumn{2}{r}{$6387.08$}\\
$G_5Q_H^{\rm Max}/\ell^2$ & \multicolumn{2}{r}{$-56.1986$}\\
$G_5Q_H^{\rm Page,(o)}/\ell^2$ & \multicolumn{2}{r}{$3793.40$}\\
$G_5Q_{\rm seam}/\ell^2$ & \multicolumn{2}{r}{$2593.68$}\\
\bottomrule
\end{tabular}
\caption{Dimensionless horizon quantities and surface charges of the
reference solution. The two quantities in each gravitational row
correspond to the infinity and horizon columns. Horizon Komar charges
contain only the gravitational surface contribution. The difference
from infinity is supported by the exterior matter fields. The electric
entries distinguish the Maxwell integral, the outer-gauge Page integral
and its patch-boundary correction.}
\label{sm:tab:lens-charges}
\end{table}

For the potentials and the disc conjugate we obtain
\begin{align}
 \Phi_e&\simeq 0.601624~,~
 \Phi_D/\ell\simeq 199.213~,~
 G_5\mathcal Q_D/\ell\simeq -0.0178603~. \label{sm:eq:potentials-values}
\end{align}
As a check, we solve the Smarr relation in
Eq.~\lettereq{eq:firstlaw}{10} of the letter for $\mathcal Q_D$.
For $\Phi_D\ne0$ this gives
\begin{equation}
 G_5\mathcal Q_D=
 \frac{2G_5M-3\kappa_HA_H/(8\pi)-3\Omega_iG_5J_i-2\Phi_eG_5Q}{\Phi_D}.
 \label{sm:eq:family-disc-smarr-explicit}
\end{equation}
This agrees with the value obtained by integrating $\dd U_\Phi$.

\sectionlabel{sm:sec:family-surfaces}

\emph{Temperature, angular velocities and potentials.}
We now consider a general regular non-extremal lens at $\ell=1$.
The time component of the horizon rod fixes the temperature
and its direction fixes the angular velocities. To compute
both we evaluate the rod coefficients at $x_2=h$. The analogues
of $U_1,V_1$ in Eq.~\eqref{sm:eq:UV} are
\begin{equation}
 U_2=-t_2-a_2a_3t_3+a_1(a_3t_0-a_2t_1)~,~ V_2=-a_1a_2a_3t_2-a_1t_3+a_2t_0-a_3t_1.
\end{equation}
We make the replacements preceding Eq.~\eqref{sm:eq:explicit-time-components}
in $U_2,V_2$ to obtain $U_{Y,2},V_{Y,2},U_{d,2},V_{d,2}$.
We denote the time component of the rod in the seed frame by $\tau_H$
and transform to the canonical frame with $P^{-1}$. In the rod
normalization following Eq.~\eqref{sm:eq:UV}, the factor $4C_0=-4$
relates the resulting vector $w$ to the rank-one residue
$\mathsf R_H$ of Eq.~\eqref{sm:eq:boundary-residue}, now expressed in $(T,\Phi,\Psi)$. Dividing its
$T$ column by its $TT$ entry fixes $\xi^T=1$. Using Eq.~\eqref{sm:eq:regular-horizon-generator}
and Eq.~\lettereq{eq:horizon}{8} of the letter we obtain
\begin{align}
 \tau_H&=U_{Y,2}+3\beta V_{d,2}-3\beta^2U_{d,2}-\beta^3V_{Y,2}~,~ 
 w=P^{-1}(\tau_H,U_2,-V_2)^{\mathsf T}, \notag\\
 \mathsf R_H&=-4ww^{\mathsf T}~,~ \kappa_H=(-\mathsf R_H^{TT})^{-1/2}~,~ 
 \xi^A=\mathsf R_H^{AT}/\mathsf R_H^{TT}~,~
 D_P=|\det P|~,~  A_H=4\pi^2D_P(2-h)/\kappa_H. \label{sm:eq:family-horizon-algebraic}
\end{align}
We write $(w_0,w_\Phi,w_\Psi)$ for the components of $w$ in
the canonical basis, with $w_0=\dd T(w)$. Since $\xi=w/w_0$,
the temperature and angular velocities are
\[
 T_H=\frac{1}{4\pi|w_0|}~,~
 \Omega_\Phi=\frac{w_\Phi}{w_0}~,~
 \Omega_\Psi=\frac{w_\Psi}{w_0}~.
\]

We can also read off the electric and disc potentials from
the time components of the rods. Let $L$ be a rod vector in
the seed frame. On the rod, $g(\partial_t,L)=0$ implies
$(\dd t+\boldsymbol\omega)(L)=0$ by Eq.~\lettereq{eq:fields}{2}
of the letter wherever $\mathcal J\ne0$. At fixed seed data
the angular components of $L$ are independent of $\beta$.
Differentiating and using Eq.~\eqref{sm:eq:compact-generated-potential}
gives
\[
 (\partial_\beta\boldsymbol\omega)(L)=-\partial_\beta L^t~,~
 \sqrt3\,A(L)=\frac{3\beta}{\alpha}L^t+\partial_\beta L^t~,~
 \alpha=1-\beta^2~.
\]
The resulting contraction is constant and extends by continuity
along each rod.
At infinity $A_t=0$ since $C(-1,-1)=\alpha H_p(-1,-1)$.
To obtain $A^{(o)}(w)$ we therefore subtract
$w_\Phi A(L_v)+w_\Psi A(L_u)$, evaluated on the outer axes,
from $A(Pw)$ on the horizon. Since $w_\Phi,w_\Psi$ are independent
of $\beta$ and $\tau_H-w_\Phi L_v^t-w_\Psi L_u^t=\alpha w_0$,
this gives $\sqrt3\,A^{(o)}(w)=3\beta w_0+\partial_\beta(\alpha w_0)$.

For the disc the same subtraction gives the combination
$L_0^t-2L_v^t-L_u^t=2\ii E_T^{\rm unscaled}$, where
$E_T^{\rm unscaled}$ is the cubic on the left of
Eq.~\eqref{sm:eq:time}. It vanishes on a balanced lens, so
only its derivative contributes to $\Phi_D$. Using
$\Phi_e=-A^{(o)}(w)/w_0$ and Eq.~\eqref{sm:eq:disc-potential}
we obtain
\[
 \Phi_e=-\frac{1}{\sqrt3}\left(\beta+\alpha\frac{\partial_\beta w_0}{w_0}\right)~,~
 \Phi_D=-\frac{2\ii}{\sqrt3}\,\partial_\beta E_T^{\rm unscaled}~.
\]
We differentiate before imposing $E_T^{\rm unscaled}=0$,
including the $\beta$ dependence of $P$ in $w_0$.
Equation~\eqref{sm:eq:scaling-observables} restores the scale.

\emph{Analytic evaluation of the surface integrals.}
The Komar integrands on $v=h$ are rational functions of $u$,
and $\partial_v U_\Phi$ on $u=-2$ is a rational function of $v$.
We write the fields in polynomial form to identify the poles
and integrate in terms of powers and logarithms.
Let $\mathbb M$ be the matrix
in Eq.~\eqref{sm:eq:metric} multiplying $1/\chi$ and $P$ the change
of frame in Section~\ref{sm:sec:compact-metric-forms}. Inverting
$\mathbb M$ using its adjugate and transforming to the canonical
coordinates gives the polynomial numerators $N$ and $R$ of the
Killing block and its inverse. In particular, $N$ here is in
the $(T,\Phi,\Psi)$ frame, whereas Eq.~\eqref{sm:eq:covariant-polynomial-numerators}
uses $(\tau,\phi,\psi)$. We denote the numerator of the potential
before subtraction at infinity by $\mathsf a$.
With the warp polynomial $C$ we have
\begin{align}
 C(u,v)&=\delta^2\chi,&\mathsf a(u,v)&=C(u,v)A^{\rm can}(u,v),\notag\\
 N(u,v)&=\delta^2G(u)G(v)P^{\mathsf T}\adj(\mathbb M)P,&
 R(u,v)&=\delta^2G(u)G(v)P^{-1}\mathbb M P^{-\mathsf T}.
 \label{sm:eq:family-surface-arrays}
\end{align}
Here $\operatorname{adj}\mathbb M$ is the matrix of cofactors transposed,
so that $\mathbb M\operatorname{adj}\mathbb M=(\det\mathbb M)I$.
Thus $g_{AB}=N_{AB}/(\delta^2C^2)$,
$g^{AB}=R^{AB}/[CG(u)G(v)]$ and $A_A^{\rm can}=\mathsf a_A/C$.
For an independent check of the electric and disc potentials
we evaluate the Maxwell potential directly on the horizon and
the disc (see \smfile{6}). In the gauge that vanishes at infinity,
\begin{align}
 A_\infty&=\mathsf a(-1,-1)/C(-1,-1),&
 A^{(o)}(u,v)&=\mathsf a(u,v)/C(u,v)-A_\infty,\notag\\
 \Phi_e&=-\xi\cdot A^{(o)}(-2,h),&
 \Phi_D&=-(0,2,1)\cdot A^{(o)}(-3,(h-1)/2).
 \label{sm:eq:family-potentials-algebraic}
\end{align}

To take the horizon limit in the Komar integrals, let $C_H(u)=C(u,h)$,
$g_H=G'(h)$ and $r_H$ be the $T$ row of $\mathsf R_H$.
Using $\chi=C/\delta^2$ in Eq.~\eqref{sm:eq:boundary-residue}
and $\sqrt{-g}=D_PC/\delta^4$, we find
\[
 R(u,h)=\tfrac14 (u-h)^2G(u)g_H^2\mathsf R_H~,~
 \left.\sqrt{-g}\,g^{vv}g^{TA}\right|_{v=h}
 =\frac{D_Pg_H^2}{4C_H(u)}\,r_H^A~.
\]
When we differentiate $g_{Ak}=N_{Ak}/(\delta^2C^2)$ with respect
to $v$, the term from differentiating the denominator drops out
because the horizon generator is null and orthogonal to the Killing
directions, so $\mathsf R_HN(u,h)=0$. The three Komar densities have
the common denominator $(u-h)^2C_H(u)^3$ and numerators proportional
to the components of $r_H(\partial_v N)(u,h)$.

To compute $N_v=\partial_v N$ on the horizon we can use values of
$N$ strictly inside the exterior. Each entry of $N$ and $R$ has degree
at most six in each variable. Interpolation at seven distinct points
in $u$ therefore determines each entry at fixed $v$. Repeating this
step in $v$ gives the full polynomial. We choose the nodes
\begin{equation}
 u_i=-3+\frac{2(i+1)}8~,~ v_i=-1+\frac{(h+1)(i+1)}8~,~ i=0,\ldots,6.
 \label{sm:eq:surface-nodes}
\end{equation}
We evaluate $N(u_i,v_j)$ and $R(u_i,v_j)$ from
Eq.~\eqref{sm:eq:family-surface-arrays} at all $7\times7=49$ pairs
$(u_i,v_j)$ with $i,j=0,\ldots,6$. The polynomial $C$ and each
component of $\mathsf a$ have degree at most two in each variable,
so the nine pairs with $i,j\in\{0,3,6\}$ suffice for them.
We cancel removable factors before evaluating the finite sums.

To reconstruct the polynomials $N$, $R$, $C$ and $\mathsf a$ of
Eq.~\eqref{sm:eq:family-surface-arrays} and evaluate their derivatives,
we use the Taylor coefficients of the Lagrange basis. For distinct
nodes $z_0,\ldots,z_n$ we define
\begin{equation}
 L_j^{[r]}(z)=\frac{
 \displaystyle\sum_{\substack{S\subset\{0,\ldots,n\}\setminus\{j\}\\|S|=r}}
 \prod_{k\notin S\cup\{j\}}(z-z_k)}
 {\displaystyle\prod_{k\ne j}(z_j-z_k)}~,~ r=0,1,2.
 \label{sm:eq:surface-cardinals}
\end{equation}
Thus $L_j^{[0]}$ is the $j$th Lagrange basis polynomial and
$L_j^{[r]}$ is its $r$th derivative divided by $r!$.
For example, the matrix $N$ and its first $v$ derivative are
\begin{equation}
 N(u,v)=\sum_{i,j}L_i^{[0]}(u)L_j^{[0]}(v)N(u_i,v_j)~,~ N_v(u,v)=\sum_{i,j}L_i^{[0]}(u)L_j^{[1]}(v)N(u_i,v_j).
 \label{sm:eq:surface-polynomial-values}
\end{equation}
The same interpolation gives $R,C,\mathsf a$ and their derivatives.
This reconstruction is exact for the degrees above and agrees with
the finite sums of Section~\ref{sm:app:aux}.

Including the angular integral and the Komar normalizations in
Eq.~\eqref{sm:eq:komar-def}, the numerators for
$G_5M_K[H],G_5J_\Phi^K[H],G_5J_\Psi^K[H]$ at the nodes $u_i$ are
\begin{equation}
 (n_M,n_\Phi,n_\Psi)_i=\frac{\pi D_Pg_H^2}{16}
 \left(-\tfrac32(r_HN_v)_T,(r_HN_v)_\Phi,(r_HN_v)_\Psi\right)_{(u_i,h)}.
\end{equation}
Each is of degree at most six in $u$, so these seven values determine
the full numerator.

For the disc integral, set $u_*=-2$ and $C_D(v)=C(u_*,v)$.
Differentiating $A_A^{(o)}=\mathsf a_A/C-A_{\infty,A}$ gives
$\partial_u A_A^{(o)}=(\mathsf a_{A,u}C-\mathsf a_AC_u)/C^2$,
and similarly for $\partial_v A_A^{(o)}$. After substituting these
derivatives we denote the numerator of the disc integrand by
$\mathcal D(v)$, so that
$\partial_v U_\Phi(u_*,v)=\mathcal D(v)/[(v+2)^2G(v)C_D(v)^3]$.
We write $n_D(v)$ for the numerator left after cancelling the factors
$v+1$ and $v-h$ common to $\mathcal D(v)$ and $G(v)$.
The two terms in $\mathcal D(v)$ come from $\star F$ and $F$,
respectively, in Eq.~\eqref{sm:eq:disc-conjugate}. Evaluating the
fields at $(u_*,v)$ gives
\begin{align}
 \mathcal D(v)={}&\tfrac12D_P(R^{\Psi A}-\Omega_\Psi R^{TA})
                       (\mathsf a_{A,u}C-\mathsf a_AC_u)\notag\\
 &-\frac{[(\Phi_e-A_\infty\cdot\xi)C+\mathsf a\cdot\xi]
              (\mathsf a_{\Phi,v}C-\mathsf a_\Phi C_v)}{\sqrt3}(v+2)^2G(v),\notag\\
 n_D(v)&=\mathcal D(v)/[(v+1)(v-h)].
 \label{sm:eq:family-disc-numerator}
\end{align}
The second term in $\mathcal D(v)$ vanishes at both endpoints
because it contains $G(v)$.
In the first term the combination $R^{\Psi A}-\Omega_\Psi R^{TA}$
vanishes there. At $v=-1$ the residue is along $m_\Phi$, and at
$v=h$ it is along $\xi$. Cancelling the two endpoint factors of
$G(v)=(v+3)(v+1)(v-h)(v-2)$ leaves
\[
 \left.\partial_v U_\Phi\right|_{u=-2}
 =\frac{n_D(v)}{(v+2)^2(v+3)(v-2)C_D(v)^3}~.
\]
The polynomial $n_D$ has degree at most nine. We therefore evaluate
it at the ten points $z_j=-1+(h+1)(j+1)/11$, $j=0,\ldots,9$,
using Eq.~\eqref{sm:eq:surface-polynomial-values} for the field
derivatives.

\emph{Evaluation at the endpoints.}
To evaluate the four integrals by partial fractions, we write
$n(z)$ for the polynomial numerator of the integrand.
For the three Komar charges we have $z=u$ and the numerators
$n_M(u)$, $n_\Phi(u)$ and $n_\Psi(u)$. For the disc conjugate
we have $z=v$ and $n(v)=n_D(v)$.

Let $n_j=n(z_j)$ and write the denominator as
$\lambda\prod_p(z-p)^{m_p}$, with leading coefficient $\lambda$
and distinct roots $p$ of multiplicities $m_p$. We denote the set
of pairs $(p,m_p)$ by $\mathcal P$. When the roots of $C_H$ and
$C_D$ are simple and distinct from the other zeros of the respective
denominators, $m_p\leq3$. The degree of $n$ is lower than that of
the denominator and no pole lies on the integration interval.

To find the coefficients $C_{p,k}$ of $(z-p)^{-k}$ we multiply the
integrand by $(z-p)^{m_p}$ and expand at $p$ through order $m_p-1$.
We therefore need at most two derivatives of $n(z)$. Its Taylor
coefficients $T_r(p)=n^{(r)}(p)/r!$ follow from
Eq.~\eqref{sm:eq:surface-cardinals}. Expanding the remaining
denominator factors gives
\begin{align}
 T_r(p)&=\sum_jn_jL_j^{[r]}(p)~,~ B_p=[\lambda\prod_{q\ne p}(p-q)^{m_q}]^{-1}~,~
 S_r(p)=\sum_{q\ne p}\frac{m_q}{(p-q)^r}~,~ C_{p,m_p}=B_pT_0, \notag\\
 C_{p,m_p-1}&=B_p(T_1-S_1T_0)\quad(m_p\geq2), \notag\\
 C_{p,m_p-2}&=B_p[T_2-S_1T_1+(S_1^2+S_2)T_0/2]\quad(m_p=3). 
\end{align}
A simple pole integrates to a logarithm and a higher order pole to
an inverse power. The integral from $b$ to $c$ is therefore
\begin{equation}
 \mathcal E_{b,c}(n;\lambda,\mathcal P)=\sum_{(p,m_p)\in\mathcal P}
 \left[C_{p,1}\log\frac{c-p}{b-p}
 +\sum_{k=2}^{m_p}\frac{C_{p,k}}{1-k}
   ((c-p)^{1-k}-(b-p)^{1-k})\right].
 \label{sm:eq:family-endpoint-function}
\end{equation}
The logarithms are continued along that interval, pairing conjugate
poles to give a real integral. Coincident-pole or lower-degree cases
follow by a continuous limit when the integral remains regular.

For the solutions tested, the roots of each quadratic are distinct.
For $q(z)=q_0+q_1z+q_2z^2$ we obtain the leading coefficient and
the two roots from three values of $q$,
\begin{equation}
 q_0=q(0),\quad q_1=\tfrac12[q(1)-q(-1)],\quad
 q_2=\tfrac12[q(1)+q(-1)]-q_0,\quad
 p_\pm=\frac{-q_1\pm\sqrt{q_1^2-4q_2q_0}}{2q_2}.
 \label{sm:eq:family-quadratic-poles}
\end{equation}
For $q=C_H$ we denote these by $c_{H,2}$ and $p^H_\pm$. The
factor $(u-h)^2$ supplies the entry $(h,2)$ in $\mathcal P$. Applying
Eq.~\eqref{sm:eq:family-endpoint-function} to each of the three
Komar densities gives
\begin{equation}
 {\begin{aligned}
 &(G_5M_K[H],G_5J^K_\Phi[H],G_5J^K_\Psi[H])\\
 &\quad=\mathcal E_{-3,-1}\left((n_M,n_\Phi,n_\Psi);c_{H,2}^3,
                  \{(p^H_-,3),(p^H_+,3),(h,2)\}\right).
 \end{aligned}}
 \label{sm:eq:family-komar-explicit}
\end{equation}
For $q=C_D$ we similarly obtain $c_{D,2}$ and $p^D_\pm$.
The factor $(v+2)^2(v+3)(v-2)$ in the denominator of
$\partial_v U_\Phi$ gives the last three entries in $\mathcal P$.
Integrating from the axis to the horizon and using
Eq.~\eqref{sm:eq:disc-conjugate} gives
\begin{equation}
 {G_5\mathcal Q_D=-\frac\pi2\,
 \mathcal E_{-1,h}\left(n_D;c_{D,2}^3,
 \{(p^D_-,3),(p^D_+,3),(-2,2),(-3,1),(2,1)\}\right).}
 \label{sm:eq:family-disc-explicit}
\end{equation}
For the reference solution we recover the direct numerical integrals.
We also evaluated the disc integral for the two deformations in
Section~\ref{sm:sec:first-law-period} and at the vertices of
Eq.~\eqref{sm:eq:sampled-box}. In all these cases $\mathcal Q_D$
agrees with Eq.~\eqref{sm:eq:family-disc-smarr-explicit} and the
coefficients of the logarithms vanish within numerical precision as we show in \smfile{6}.

\subsection{First law and Smarr relation}\label{sm:sec:first-law-period}
To test the first law and Smarr relation in
Eq.~\lettereq{eq:firstlaw}{10} of the letter, we separate changes of
scale from variations of the four shape parameters.
For a variation of the scale $\ell$ at fixed shape, the first law
reduces to the Smarr relation since Eq.~\eqref{sm:eq:scale-family} gives
\begin{equation}
 \begin{aligned}
 M,Q&\propto\ell^2~,~  J_i,A_H\propto\ell^3~,~
 T_H,\kappa_H,\Omega_i\propto\ell^{-1}~,~ 
 \Phi_D,\mathcal Q_D\propto\ell~,~  \Phi_e\propto\ell^0~. 
\end{aligned}
 \label{sm:eq:scaling-observables}
\end{equation}
The combination $\kappa_H A_H^{1/3}$ is unchanged by this rescaling.
Its variation across the sampled family of solutions therefore distinguishes changes
in geometry from a change of overall size. For dimensionless comparisons, we use $e,j_i,\rho,a_H$ defined in
Eq.~\lettereq{eq:reduced}{12} of the letter and introduce
\begin{equation}
 c_A=\frac3{16}\sqrt{\frac3\pi}~,~ t_H=T_H\sqrt{G_5M}~.
 \label{proposal:eq:reduced}
\end{equation}
We also write $\widehat\Phi_D=\Phi_D/\sqrt{G_5M}$ and
$\widehat{\mathcal Q}_D=G_5\mathcal Q_D/\sqrt{G_5M}$.
For the numerical test we use the mass $M$, electric charge $Q$ and angular momenta
$J_\Phi,J_\Psi$ at infinity from Eq.~\eqref{sm:eq:explicit-family-charges}
and compute $\mathcal Q_D$ independently from the disc integral in
Eq.~\eqref{sm:eq:family-disc-explicit}. As we vary each of
$(h,Y,d,a_1)$, we solve the spatial and temporal rod conditions
in Eqs.~\eqref{sm:eq:family-spatial} and \eqref{sm:eq:family-temporal}
for $(b,c,\beta)$. We also recompute the canonical frame $P$ defined
before Eq.~\eqref{sm:eq:lattice} and the radial normalization
$k_\infty$ in Eq.~\eqref{sm:eq:radial-normalization}. For the reference solution and the two deformations
$(h,Y,d,a_1)=(0.24,0.11,-15,0.60)$ and $(0.27,0.09,-13,0.67)$,
the surface integrals satisfy the Smarr relation and the numerical
derivatives satisfy the first law along five independent variations
of $(M,J_\Phi,J_\Psi,Q,\Phi_D)$ as demonstrated in \smfile{6}.
\FloatBarrier

\section{Physical parameters and nonuniqueness}\sectionlabel{proposal:inverse}

Can we reconstruct a black lens from its mass, electric charge,
angular momenta and disc potential? We first show numerically how to
recover the scale $\ell$ and the four parameters $(h,Y,d,a_1)$
of Eq.~\eqref{sm:eq:family-chart} near the reference solution.
We then find two lenses with the same five physical quantities and
different entropies. We connect them by
varying the disc potential at fixed conserved charges.

\subsection{A local inverse from physical data to the metric}
At a generic point the four conserved charges leave one
parameter undetermined.
We use $\Phi_D$ as the fifth input and keep the angular orientations
and gauge of Section~\ref{sm:sec:family-surfaces}. We first determine
the shape from four dimensionless ratios and then fix the scale
from the mass.
\sectionlabel{sm:sec:physical-inverse}
The map we wish to invert is
\begin{equation}
 \Xi=(h,Y,d,a_1)~,~ (\ell,\Xi)
 \longmapsto (G_5M,G_5J_\Phi,G_5J_\Psi,G_5Q,\Phi_D)~.
 \label{sm:eq:physical-input}
\end{equation}
By Eq.~\eqref{sm:eq:scaling-observables}, the scale cancels from
\begin{equation}
 f(\Xi)=\left(\frac{Q}{M},\frac{G_5J_\Phi}{(G_5M)^{3/2}},
                    \frac{G_5J_\Psi}{(G_5M)^{3/2}},\widehat\Phi_D\right)~.
 \label{sm:eq:inverse-reduced}
\end{equation}
We write $f_{\rm given}$ for these ratios evaluated on the prescribed
data and $M(1,\Xi)$ for the mass at unit scale. For a prescribed
mass $M$, the shape and scale then satisfy
\begin{equation}
 { f(\Xi)=f_{\rm given}~,~ \ell=\sqrt{\frac{M}{M(1,\Xi)}}~. }
 \label{sm:eq:inverse-system}
\end{equation}
We compute $f$ from Eqs.~\eqref{sm:eq:explicit-family-charges}
and \eqref{sm:eq:family-potentials-algebraic}, following the roots in
Eqs.~\eqref{sm:eq:family-dependent-radicals} and
\eqref{sm:eq:family-cardano} continuously from
$\Xi_0=(1/4,1/10,-14,5/8)$. Where these roots are simple and
the denominators are nonzero, $f$ is real analytic. We therefore
test local invertibility by differentiating the four ratios with
respect to $(h,Y,d,a_1)$. At the reference solution we find
\begin{align}
 f(\Xi_0)&\simeq (0.528201,\,-0.102694,\,-0.358459,\,1.81161), \notag\\
 \det J_0&\simeq 5.02715\times10^{-11}~,~ J_0=\left.\frac{\partial f}{\partial\Xi}\right|_{\Xi_0}. \label{sm:eq:inverse-jacobian}
\end{align}
The determinant remains nonzero as we increase the numerical
precision (see \smfile{7}). This supports a local inverse, although
small errors in the ratios can lead to appreciable errors in the
recovered shape.

We solve Eq.~\eqref{sm:eq:inverse-system} by Newton iteration,
reducing the step when necessary to stay on the same real branch.
We recover the reference solution, the two deformations used to test
the first law in Section~\ref{sm:sec:first-law-period} and all
sixteen choices of endpoints of the four intervals in
Eq.~\eqref{sm:eq:sampled-box}. For each solution we use the
recovered $(\ell,\Xi)$ to compute $M,Q,J_\Phi,J_\Psi$ from
Eq.~\eqref{sm:eq:explicit-family-charges} and $\Phi_D$ from
Eq.~\eqref{sm:eq:family-potentials-algebraic}, restoring its
scale with Eq.~\eqref{sm:eq:scaling-observables}. We recover all
five prescribed values to numerical precision (see \smfile{7}
for the Jacobian, local Taylor expansion and numerical solutions).

The recovered parameters specify the full metric and Maxwell potential.
Let $g_{\Xi},A^{\rm can}_{\Xi}$ be the unit-scale canonical fields,
$A_\infty$ the constant asymptotic potential, and
$S_\ell=\operatorname{diag}(\ell^{-1},1,1,1,1)$. In coordinates
$(T_{\rm phys},\Phi,\Psi,u,v)$,
\begin{equation}
 {g=\ell^2 S_\ell^{\mathsf T}g_{\Xi} S_\ell~,~ A^{(o)}=\ell S_\ell^{\mathsf T}
                 (A_{\Xi}^{\rm can}-A_\infty).}
 \label{sm:eq:physical-metric}
\end{equation}
Here $T_{\rm phys}=\ell T$ restores the normalization of time at
infinity and both angles retain period $2\pi$. We use the outer
gauge patch in Eq.~\eqref{sm:eq:physical-metric} and the regular
patch of Section~\ref{sm:sec:boundary} on the finite axis.

\subsection{Two lenses with the same conserved charges and disc potential}
\sectionlabel{sm:sec:alternative-regularity}
To test whether the inverse is unique away from the reference
solution, we repeat the calculation with different initial values
of $\Xi$. We find two solutions and compare their horizon areas,
magnetic fluxes and rod lengths to determine which quantities
distinguish them. The first lens has
\begin{equation}
 (\ell,h,Y,d,a_1)=(1,0.22,0.12,-16,0.70)
\end{equation}
We use a prime to denote quantities for the second lens.
Solving Eq.~\eqref{sm:eq:inverse-system} for the same physical
inputs gives
\begin{align}
 \ell'&\simeq 0.294508~,~ h'\simeq -0.0829998~,~
 Y'\simeq -0.141871~,~ d'\simeq -28.7653~,~
 a_1'\simeq 0.662298. \label{sm:eq:alternative-controls}
\end{align}
Equation~\eqref{sm:eq:alternative-controls} shows rounded values.
For the comparison we retain all digits of $(\ell',h',Y',d',a_1')$
given in \smfile{7}. We compute $M,Q,J_\Phi,J_\Psi$ at infinity
and $\Phi_D$ on the disc independently for each lens. All five
quantities agree to numerical precision. Both solutions use the same
roots in Eqs.~\eqref{sm:eq:family-dependent-radicals} and
\eqref{sm:eq:family-cardano}, but the determinants of their
Jacobians have opposite signs. Their horizon areas are
$A_H\simeq1.12661\times10^6$ and $A'_H\simeq1.12128\times10^6$.
The first lens thus has the higher entropy, with
$S'/S=A'_H/A_H\simeq0.995270$.

The first lens passes the numerical tests of
Section~\ref{proposal:family}. For the second, we find positive
$C$ and $-\mathcal N_T$ throughout the exterior by computing their
Bernstein coefficients. We also check the axes, the gauge patches,
the asymptotically flat end and the extension through the horizon,
including its poles. We find $\kappa'_H\simeq1.18617\times10^{-4}$
and $T'_H\simeq1.88785\times10^{-5}$. These tests and the checks of
the field equations provide numerical evidence for regularity
(see \smfile{7}).

\paragraph{Which magnetic flux is fixed by $\Phi_D$?}
The uniqueness theorem of Ref.~\cite{a15} for a single horizon
requires the flux $\Phi_B$ through the disc $D$ as part of the
magnetic data on the spatial rods. Our two lenses have the same
disc potential $\Phi_D$ but different $\Phi_B$. To see why, we
compare $\Phi_B$ with the flux $\Phi^+$ on the semi-infinite
axis adjacent to $D$, used in the uniqueness argument for a
lens in Ref.~\cite{ah10}.

We identify the angles $(\phi,\psi)$ of Refs.~\cite{ah10,a15}
with $(\Psi,\Phi)$ and order the rods from left to right as
the $m_\Psi$ axis, the horizon, the disc and the $m_\Phi$ axis.
In the gauge fixed at infinity the angular components of
$A^{(o)}$ are $A_\Phi=\sqrt3\,\psi_\psi$ and
$A_\Psi=\sqrt3\,\psi_\phi$ in their notation.

On the disc, the vanishing vector is
$m_D=\partial_\phi+2\partial_\psi$, so $k=2$ in Eq.~(2.19)
of Ref.~\cite{a15}. The rod runs from the horizon to the corner
$(-3,-1)$, opposite to the direction of increasing $v$.
With the orientation $\dd v\wedge\dd\Phi$ of
Section~\ref{sm:sec:horizon-observables} and
$F_{v\Phi}=\partial_v A_\Phi$, we obtain
\[
 \Phi_B=2\pi(1-k)\big[A_\Phi(-3,-1)-A_\Phi(-3,h)\big]
       =\int_D F.
\]
Since $A_\Phi(-3,-1)=0$, $\Phi_B$ depends only on $A_\Phi$
at the disc-horizon junction $DH=(-3,h)$. By Eq.~\eqref{sm:eq:disc-potential},
fixing $\Phi_D$ fixes the combination $2A_\Phi+A_\Psi=-\Phi_D$
along $D$, so the two lenses can have different values of
$A_\Phi$ at $DH$. At the corner we have $A_\Psi(-3,-1)=-\Phi_D$.
Sweeping the $m_\Psi$ orbit from the corner to infinity on the
right axis then gives, by Eq.~(4.42) of Ref.~\cite{ah10} and
Eq.~(2.12) of Ref.~\cite{a15},
\[
 \Phi^+=-2\pi A_\Psi(-3,-1)=2\pi\Phi_D.
\]

We now relate $\Phi^+$ to the flux through a closed
two-cycle. The boundary of $D$ is the primitive $m_\Phi$ orbit
at $DH$. Since $2m_\Phi+m_\Psi$ and $m_\Psi$ vanish at the
two poles of the horizon, this orbit generates
\mbox{$H_1(L(2,1);\mathbb Z)=\mathbb Z_2$}. We therefore close two
copies of $D$ with a cap $E$ on the horizon. We sweep the
$m_\Psi$ orbit from the pole at $u=-1$, where it collapses,
to $DH$, where $m_\Psi=-2m_\Phi$. Thus
\begin{equation}
 \partial E=-2\partial D~,~ \partial(2D+E)=0.
\end{equation}
Since $\dd F=0$, we may move the cycle slightly into the smooth
exterior without changing its flux. Using $A_\Psi(-1,h)=0$
and applying Stokes' theorem on each patch, we find
\begin{align}
 \Phi_B&=2\pi A_\Phi(-3,h)~,~
 \int_E F=2\pi A_\Psi(-3,h),\notag\\
 \int_{2D+E}F&=2\Phi_B+\int_E F
       =2\pi(2A_\Phi+A_\Psi)\big|_{DH}
       =-2\pi\Phi_D=-\Phi^+.
 \label{sm:eq:closed-magnetic-period}
\end{align}
For $\Phi_D\ne0$, the nonzero period shows that $2D+E$ is
nontrivial in real homology.

\noindent\begin{minipage}{\linewidth}
On the left axis the $m_\Phi$ orbit sweeps out a surface from
infinity to the horizon with flux $2\pi A_\Phi(-1,h)$.
Using the parameters in \smfile{7}, we obtain the following
fluxes in units of $4\pi\sqrt{G_5M}$.
\begin{center}
\begin{tabular}{l@{\qquad}r@{\qquad}r@{\qquad}r@{\qquad}r}
\toprule
Lens & Disc $\Phi_B$ & Right axis $\Phi^+$ & Left axis & Horizon cap $\int_E F$\\
\midrule
First  & $-0.10594$ & $0.91022$ & $-0.28319$ & $-0.69834$\\
Second & $-0.10061$ & $0.91022$ & $-0.28459$ & $-0.70900$\\
\bottomrule
\end{tabular}
\end{center}
\end{minipage}\par\smallskip
Both the disc flux and the flux on the left axis distinguish the
two lenses. The change in the cap flux cancels twice the change
in $\Phi_B$, leaving the period in
Eq.~\eqref{sm:eq:closed-magnetic-period} unchanged.

\paragraph{The remaining uniqueness data.}
For three axis rods, Corollary~2.4 of Ref.~\cite{akk22}
requires one independent dipole charge. To construct the
two-sphere described after Eq.~(5.6) of that reference, we
sweep the $m_\Psi$ orbit along an exterior arc from the
$m_\Psi$ axis to the corner $(-3,-1)$. The orbit collapses
at both ends. Deforming the arc onto the horizon and the disc
gives $E$ followed by $2D$, since on the disc the arc runs
towards the corner and $m_\Psi=-2m_\Phi$. The winding vector
$w=(0,1)$ in the $(\Phi,\Psi)$ basis has $|w|=1$. With this
orientation the dipole charge in the exterior two-cycle is
\[
 \frac{1}{2\pi |w|}\int_{2D+E}F=-\frac{\Phi^+}{2\pi}=-\Phi_D.
\]
The two lenses share this dipole charge. None of the three
uniqueness results requires the cap flux separately.

All three results also specify the rod lengths~\cite{ah10,a15,akk22}.
The same axial generators vanish in the same order for both
lenses, but the ratio of the disc and horizon rod lengths in
Weyl coordinates is $1.71348$ for the first lens and $1.10058$
for the second (see Eq.~\eqref{sm:eq:collapse-rod-lengths}).
Thus the two lenses share the asymptotic charges and $\Phi^+$
while differing in both $\Phi_B$ and the rod lengths.

\subsection{Connected solutions with the same conserved charges}
\sectionlabel{sm:app:domain-atlas}
We now show how the two lenses arise on a single curve at fixed
$M,Q,J_\Phi,J_\Psi$. The disc potential reaches a maximum along
the curve. A value just below this maximum is attained twice, at
different horizon areas.

\begin{figure}[tbp]
 \centering
 \includegraphics[width=\textwidth]{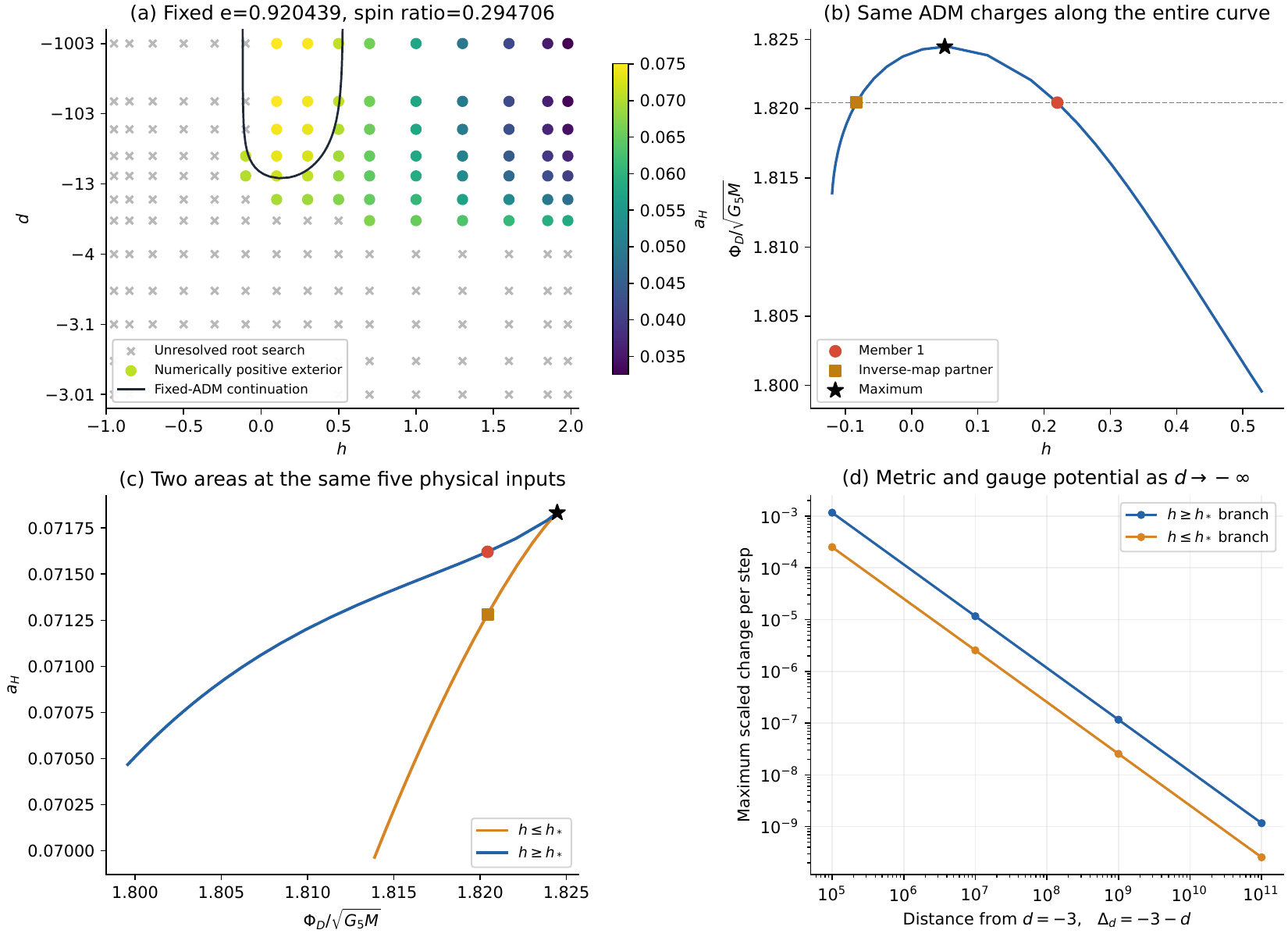}
 \caption{Black lenses at fixed reduced charge and spin ratio.
 (a) The vertical axis shows $d$ with logarithmic spacing in
 $-3-d$. The colour gives $a_H$ and grey crosses mark unresolved
 searches. The black curve also fixes both reduced spins.
 (b) The red circle and orange square mark the two lenses of
 Section~\ref{sm:sec:alternative-regularity}. The star marks
 the maximum of the disc potential.
 (c) The same two lenses have different areas.
 (d) On each branch we compare the metric and gauge potential
 at $\Delta_d=-3-d$ with their values at $\Delta_d/100$, keeping the mass fixed.}
 \label{sm:fig:domain-atlas}
\end{figure}

We use the reduced charge $e$, spins $j_i$, spin ratio
$\rho$ and area $a_H$ of
Eq.~\lettereq{eq:reduced}{12} of the letter. For the two lenses,
both spins are negative in our angular coordinates and
\begin{equation}
 (e,\rho,|j_\Psi|)=
 (0.920439,\,0.294706,\,0.577745).
\end{equation}
Figure~\ref{sm:fig:domain-atlas}(a) first shows a larger set of
solutions with only $e$ and $\rho$ fixed. For each $(h,d)$ we solve
for $(Y,a_1)$, using the same choices of $b,c$ and $\beta$ as in
Section~\ref{sm:sec:physical-inverse}. The colour gives the reduced
area where we found a solution with $C>0$ and $\mathcal N_T<0$
in the exterior. At the grey crosses the search was inconclusive.
Other roots of the lens conditions could also give solutions there.

The black curve in panel (a) also fixes $|j_\Psi|$.
To trace it we set $G_5M=1$ and use coordinates that enforce
$-1<Y<h<2$ and $d<-3$,
\begin{equation}
 z=\left(\log\frac{h+1}{2-h},\,
          \log\frac{Y+1}{h-Y},\,\log(-3-d),\,a_1\right).
\end{equation}
We write $\mathcal F(z)=f(\Xi(z))$ for the map in
Eq.~\eqref{sm:eq:inverse-reduced}. Its first three components fix
the conserved charges at this mass. The fourth gives
the reduced disc potential $\widehat\Phi_D$.
Starting at $h=0.22$, we take a step along the curve and correct
the parameters to restore the three charge ratios. Repeating
this procedure, we reach the second lens at $h\simeq-0.083$.
Along the way we follow the real roots continuously, requiring
$|\beta|<1$, positive temperature, area and $k_\infty$, and
the exterior signs tested in panel (a). A separate path connects
the reference solution to the first lens when the charges are
allowed to vary (see \smfile{7}).

Panel (b) shows why the inversion admits two solutions.
The horizontal line at $\widehat\Phi_D\simeq1.82043$ crosses
the curve on either side of the maximum at
\begin{align}
 h_*&\simeq 0.0501669~,~ Y_*\simeq -0.0358733~,~
 d_*\simeq -15.8151~,~ a_{1*}\simeq 0.694324, \label{sm:eq:physical-fold-shape}\\
 \widehat\Phi_{D*}&\simeq 1.82447~,~ 
 a_{H*}\simeq 0.0718335~,~
 T_H\sqrt{G_5M}\big|_*\simeq 0.00326048. \notag
\end{align}
At this point the three charge constraints remain independent,
while adding $\widehat\Phi_D$ leaves the numerical rank of the
Jacobian of $\mathcal F$ equal to three.

We parametrize the curve at fixed conserved charges by its arc
length $s$ in the $z$ coordinates. For any quantity $X(s)$ along
this curve we write $X'=\dd X/\dd s$ and $X''=\dd^2 X/\dd s^2$.
At the maximum of $\widehat\Phi_D$ we find
\begin{equation}
 \widehat\Phi_D''\simeq-0.0554892~,~ a_H''\simeq-0.00478854.
\end{equation}

At each common value of $\widehat\Phi_D$ in panel (c), we denote
the areas on the branches $h>h_*$ and $h<h_*$ by $a_{H,+}$ and
$a_{H,-}$, respectively.
To see how their difference vanishes at the maximum, we use
the first law at fixed conserved charges. With the reduced
quantities of Section~\ref{sm:sec:first-law-period} we obtain
$a_H'=K_{\rm th}\widehat\Phi_D'$, 
where $K_{\rm th}=-4c_A\widehat{\mathcal Q}_D/t_H$.
Since $\widehat\Phi_D'=0$ at the maximum, $a_H'=0$ there as well.
Expanding on the two sides of the maximum at the same
$\eta=\widehat\Phi_{D*}-\widehat\Phi_D>0$ gives
\begin{equation}
 |a_{H,+}-a_{H,-}|=
 \frac{4\sqrt2\,|(K_{\rm th})_*'|}{3\sqrt{-\widehat\Phi_{D*}''}}
 \eta^{3/2}+O(\eta^2).
 \label{sm:eq:fixed-flux-fold-gap}
\end{equation}
The subscript $*$ on both derivatives denotes evaluation at
the maximum in Eq.~\eqref{sm:eq:physical-fold-shape}.
For the four pairs checked in \smfile{7}, the lens with $h>h_*$
has the larger area. As $\eta$ decreases, the ratio of the area
difference to $\eta^{3/2}$ approaches $1.34391$, the coefficient
computed independently from the disc integrals.

Finally, both ends of the black curve in panel (a) extend
to large negative $d$. In panel (d) we use $\Delta_d=-3-d$ to measure
how far we have followed each end. At $\Delta_d=10^{11}$ and $G_5M=1$
we find
\begin{center}
\begin{tabular}{c|rrrr}
 & $h$ & $a_H$ & $t_H$ & $\widehat\Phi_D$\\\hline
 larger-$h$ end & $0.528253$ & $0.0704672$ & $0.00708599$ & $1.79957$\\
 smaller-$h$ end & $-0.119780$ & $0.0699643$ & $0.00245160$ & $1.81388$
\end{tabular}
\end{center}
Panel (d) tests whether the fields converge as $d\to-\infty$.
Since the horizon position $v=h$ varies, we hold $u$ fixed and
compare points at the same fraction $(v+1)/(h+1)$ of the
interval from the axis $v=-1$ to the horizon. For example, at $u=-1.3$ we always use the midpoint $v=(h-1)/2$.
At each of the three sample points we compare the metric and
gauge potential of successive solutions on the same branch.
For each component $X$ of $g_{\mu\nu}$ or $A^{(o)}_\mu$ we compute
\[
 \frac{|X(\Delta_d)-X(\Delta_d/100)|}{\max\{1,|X(\Delta_d/100)|\}}~.
\]
This gives the relative change when $|X(\Delta_d/100)|>1$. Otherwise
we use the absolute change to avoid dividing by a small number.
Panel (d) shows the largest of these changes over all components
and all three points. On both branches, increasing $\Delta_d$ by a factor of $100$ reduces
this maximum by approximately the same factor. The fields thus
appear to converge at the sampled points, with finite horizon
area and positive temperature along both sequences. 
At the maximum of $\widehat\Phi_D$ and at $\Delta_d=10^3$ on each
branch, we independently checked the field equations and
boundary conditions and recomputed the conserved charges,
horizon area and temperature (see \smfile{7}).

\FloatBarrier

\section{Extremal limits and bounds on angular momenta}\sectionlabel{proposal:extremal}\sectionlabel{alg:s6}
We obtain two extremal limits by merging the roots $x_2=h$ and
$x_3=2$ of $G$. In the first we recover the supersymmetric black
lens (\smfile{8}). In the second the mass stays above the BPS
bound (\smfile{9}). We compute
the conserved charges in each limit and ask whether extremality
maximises the angular momenta of the non-BPS lens at fixed mass,
electric charge and spin ratio. We then derive lower bounds on both
reduced spins for the non-extremal family and its extremal limits.

\subsection{The supersymmetric limit}\sectionlabel{sm:sec:lens-bps}
We seek a path from the reference solution of
Eq.~\lettereq{eq:member}{4} of the letter to the supersymmetric
$L(2,1)$ lens of Ref.~\cite{kl14}. We first identify the scaling
that makes the temperature and the gap to the BPS bound vanish
together. We then determine the parameters of the limiting lens,
compare the full metric and Maxwell potential on this path and
compute the charges of the supersymmetric solution.

\paragraph{Extremality and the BPS bound.}
By Eq.~\eqref{sm:eq:family-horizon-algebraic},
$\kappa_H A_H=4\pi^2|\det P|(2-h)$ at $\ell=1$.
Thus if $A_H$ tends to a finite nonzero value and $|\det P|$
stays bounded, merging the roots sends $T_H=\kappa_H/(2\pi)$
to zero. Supersymmetry also requires $M=\sqrt3Q$ for $Q>0$.
Combining the mass and charge in Eq.~\eqref{sm:eq:explicit-family-charges}
gives
\begin{equation}
 G_5(M-\sqrt3Q)=\frac{3\pi\ell^2}{6(h+1)}
                         (1+\beta)^2(\mathcal H+\mathcal K)~.
 \label{sm:eq:lens-bps-gap}
\end{equation}
There is no factor of $2-h$ forcing this gap to vanish. We therefore
look for a solution of the lens conditions with $\beta\to-1$
and finite $\mathcal H,\mathcal K$. To determine how the parameters
must approach this limit, we first take
\begin{equation}
 h=2-\nu\epsilon~,~a_1=-1+\epsilon~,~Y,d\ \hbox{fixed}~,~\nu>0~,~\epsilon\to0^+~.
 \label{sm:eq:lens-bps-path}
\end{equation}
For $-1<Y<2$ and $d<-3$ we solve the spatial equations
\eqref{sm:eq:family-spatial} for $b,c$ and the temporal equation
\eqref{sm:eq:family-temporal} for $\beta$. On the branch of
interest $\beta=-1+B\epsilon+O(\epsilon^2)$ with $B>0$, so the
gap in Eq.~\eqref{sm:eq:lens-bps-gap} is $O(\epsilon^2)$.
We set $\ell=1$ until we restore the overall scale.

\paragraph{The supersymmetric lens.}
\sectionlabel{alg:s6:bps-map}
To identify the limit we write the solution of
Refs.~\cite{kl14,tn16} in Gibbons-Hawking coordinates
$(r,\theta,\phi,\psi)$. The two centres lie at $r=0$ and at
$r=a_B$, $\theta=0$. We denote the distance to the second centre
by $r_B$. The separation $a_B$, the magnetic coefficient $k$ and
the electric coefficient $\lambda_B$ determine the four harmonic
functions
\begin{align}
 H_B&=\frac2r-\frac1{r_B}~,~K_B=k\left(\frac1r-\frac1{r_B}\right),\notag\\
 L_B&=1+\frac{\lambda_B}{r}+\frac{k^2}{r_B}~,~M_B=\frac{-k^3/2-3k(\lambda_B+a_B)/2}{r}-\frac{k^3}{2r_B},\notag\\
 r_B&=\sqrt{r^2+a_B^2-2a_Br\cos\theta}.
 \label{sm:eq:bps-target-harmonics}
\end{align}
The residue $2$ of $H_B$ at $r=0$ gives the lens horizon.
The second centre has residue $-1$, so that the total charge of
the Gibbons-Hawking base is one and spatial infinity is spherical.
The residues of $L_B$ and $M_B$ at $r_B=0$ cancel the poles in
the warp factor and rotation one-form there.
Writing $c=\cos\theta$ and $c_B=(rc-a_B)/r_B$ in the following
expressions, we have
\begin{align}
 f_B^{-1}&=L_B+K_B^2/H_B~,~\omega_{B,\psi}=M_B+\frac{3K_BL_B}{2H_B}+\frac{K_B^3}{H_B^2},\notag\\
 \boldsymbol\chi_B&=(2c-c_B)\dd\phi~,~\zeta=(-kc+kc_B)\dd\phi,\notag\\
 \widehat\omega_B&=\frac{3k}{2}
       \left[1-c+c_B-\frac{r-a_Bc}{r_B}\right]\dd\phi~,~\omega_B=\omega_{B,\psi}(\dd\psi+\boldsymbol\chi_B)+\widehat\omega_B.
\end{align}
With the normalization of the action in
Eq.~\lettereq{eq:action}{1} of the letter and in the gauge in
which the potential vanishes at infinity, the fields are
\begin{align}
 ds^2&=-f_B^2(\dd T+\omega_B)^2+
 f_B^{-1}\left[H_B^{-1}(\dd\psi+\boldsymbol\chi_B)^2+
          H_B(\dd r^2+r^2\dd\theta^2+r^2\sin^2\theta\dd\phi^2)\right],\notag\\
 A^{(o)}&=\sqrt3\left[f_B(\dd T+\omega_B)
       -\frac{K_B}{H_B}(\dd\psi+\boldsymbol\chi_B)-\zeta-\dd T\right].
 \label{sm:eq:bps-target-fields}
\end{align}

To compare these fields with the limit of our non-extremal lens,
we express the Gibbons-Hawking coordinates in terms of
$(u,v,\Phi,\Psi)$, keeping $T$ fixed. The angles $\phi,\psi$
here belong to the Gibbons-Hawking metric and are distinct from
the seed angles of Section~\ref{sm:sec:compact-metric-forms}.
The change of coordinates is
\begin{align}
 r&=\frac{2a_B(2-u)(2-v)}{15(v-u)}~,~\cos\theta=-\frac{uv+2u+2v+3}{v-u},\notag\\
 r_B&=-\frac{a_B(8uv-u-v-28)}{15(v-u)}~,~\psi=\Phi+\Psi~,~\phi=-\Phi+\Psi.
 \label{sm:eq:bps-lens-coordinates}
\end{align}
Both $\Phi,\Psi$ retain period $2\pi$, giving the rods $(1,0)$,
$(2,1)$ and $(0,1)$ without imposing another quotient.
In particular, $v=2$ maps to the horizon $r=0$, and the corner
$(u,v)=(-3,-1)$ maps to the second centre.

\paragraph{Solving the lens conditions.}
We now determine $(a_B,k,\lambda_B)$ from $(Y,d,\nu)$.
First we need the limiting soliton parameters $b_*,c_*$,
where $a_2=\ii b$ and $a_3=\ii c$ as in
Eq.~\eqref{sm:eq:family-chart}. Of the real coefficients in
Eq.~\eqref{sm:eq:family-real-roots}, $\widehat t_0,\widehat t_1$
have finite limits $t_0^*,t_1^*$. The other two diverge with
opposite signs. We write
$\widehat t_3=T_*/(\nu\epsilon)$ and
$\widehat t_2=-T_*/(\nu\epsilon)+S_*+O(\epsilon)$,
and put $D_*=t_0^*-t_1^*$.

We add the two components $E_1=0$ and $E_2=0$ of
Eq.~\eqref{sm:eq:family-spatial} and divide their sum by
$1+a_1=\epsilon$. Taking the limit gives the first relation
below. Substituting it into the term of order $\epsilon^0$
in $E_1=0$ gives the second.
\begin{equation}
 D_*(1-b_*c_*)=S_*(b_*+c_*)~,~(T_*/\nu+S_*)b_*=(T_*/\nu-S_*)c_*.
\end{equation}
The second relation determines $r_*=c_*/b_*$. The first is then
a quadratic in $b_*$. Using Eq.~\eqref{sm:eq:family-coefficients}
and choosing the positive solution gives
\begin{align}
 t_0^*&=\frac{\sqrt{(Y+3)(-3-d)^3}}{50}~,~t_1^*=-\frac{\sqrt{(Y+1)(-1-d)^3}}{18}~,~D_*=t_0^*-t_1^*,\notag\\
 T_*&=\frac{\sqrt{(2-Y)(2-d)^3}}{15}~,~S_*=T_*\left[\frac1{2(2-Y)}+\frac3{2(2-d)}-\frac15-\frac13\right],\notag\\
 r_*&=\frac{T_*/\nu+S_*}{T_*/\nu-S_*}~,~b_*=\frac{-S_*(1+r_*)+\sqrt{S_*^2(1+r_*)^2+4D_*^2r_*}}
                 {2D_*r_*}~,~c_*=r_*b_*.
 \label{sm:eq:bps-limiting-solitons}
\end{align}
We consider $T_*/\nu\ne S_*$ and $r_*>0$, so that $D_*>0$ and
both soliton parameters are real and positive.

To find the slope $B$, we expand the temporal equation
\eqref{sm:eq:family-temporal} to first order in $\epsilon$.
For $q=Y,d$ the vectors $E_q$ defined above that equation
have weights $R_0/R_d,1$, whose limits we denote by $w_Y,w_d$,
\begin{align}
 R_d^*&=(2-d)\sqrt{(-3-d)(-1-d)}~,~
 R_0^*=-(2-Y)\sqrt{(Y+3)(Y+1)}~,~(w_Y,w_d)=(R_0^*/R_d^*,1).
\end{align}
We denote the limit of $(E_q)_1$ by $\mathcal E_q$ and the
coefficient of $\epsilon$ in $(E_q)_1+(E_q)_2$ by $F_q$.
The sum has no constant term because it is proportional to
$1+a_1$. Consequently $\beta=-1$ solves the leading temporal
equation. At the next order we obtain
$3B(\mathcal E_Y+\mathcal E_d)=F_Y-3F_d$.
Writing $D_q,T_q,S_q$ for the weighted counterparts of
$D_*,T_*,S_*$, we find
\begin{align}
 D_q&=w_q\left(\frac{t_0^*}{q+3}-\frac{t_1^*}{q+1}\right)~,~T_q=\frac{w_qT_*}{q-2}~,~
 S_q=w_q\left(\frac{S_*}{q-2}+\frac{T_*}{(q-2)^2}\right),\notag\\
 \mathcal E_q&=-D_q(1-b_*c_*)-S_q(b_*+c_*)-\frac{2T_q}{\nu}(b_*-c_*),\notag\\
 F_q&=D_q(1-b_*c_*)-S_q(b_*+c_*)~,~B=\frac{F_Y-3F_d}{3(\mathcal E_Y+\mathcal E_d)}.
 \label{sm:eq:bps-boost-slope}
\end{align}
At $\beta=-1$ the derivative of the limiting cubic
\eqref{sm:eq:family-temporal} with respect to $\beta$ is
$3(\mathcal E_Y+\mathcal E_d)$. We require it to be nonzero
so that $\beta=-1$ is a simple root and the slope $B$ is fixed.

\paragraph{Identifying the three parameters.}
We determine the centre separation from the length of the
finite axis in Weyl coordinates. This length is $2a_B$ for
Eq.~\eqref{sm:eq:bps-target-fields} and
$5(h+1)|\det P|/2$ for the non-extremal lens
(see Eq.~\eqref{sm:eq:collapse-rod-lengths}). With the chosen
orientation we obtain
$a_B=15\lim_{\epsilon\to0}\det P/4$, where $P$ is the change
of frame defined before Eq.~\eqref{sm:eq:lattice}.
To determine $k$ we match the disc potential. On the finite axis
the supersymmetric fields give $\Phi_D=2\sqrt3 k$.
For the non-extremal lens we use the expression for $\Phi_D$
derived in Section~\ref{sm:sec:horizon-observables}. Writing
$c_j^T$ for the coefficients of the cubic in Eq.~\eqref{sm:eq:time}
gives
\begin{equation}
 \Phi_D=-\frac{2\ii\sqrt3}{3}
       (c^T_1+2c^T_2\beta+3c^T_3\beta^2)~,~E_T^{\rm unscaled}=c^T_0+c^T_1\beta+c^T_2\beta^2+c^T_3\beta^3~.
 \label{sm:eq:disc-potential-cubic}
\end{equation}
Here $E_T^{\rm unscaled}=\ii R_d E_T$ in the real variables of
Eq.~\eqref{sm:eq:family-temporal}. Taking the limits of the
determinant and the potential gives
\begin{equation}
 a_B=60BS_*^2(b_*+c_*)^2~,~k=R_d^*(\mathcal E_Y+\mathcal E_d).
 \label{sm:eq:bps-a-k}
\end{equation}

Finally we match the mass to fix $\lambda_B$. We cancel the terms
singular in $2-h$ in Eqs.~\eqref{sm:eq:explicit-H} and
\eqref{sm:eq:explicit-K} before taking the limits $H_*,K_*$ of
$\mathcal H,\mathcal K$. Equation~\eqref{sm:eq:explicit-family-charges}
and the asymptotic expansion of Eq.~\eqref{sm:eq:bps-target-fields}
then give
\begin{equation}
 G_5M\longrightarrow\frac\pi3(H_*-K_*)
       =3\pi(\lambda_B+k^2)~,~G_5Q\longrightarrow\sqrt3\pi(\lambda_B+k^2).
 \label{sm:eq:bps-limiting-charges}
\end{equation}
With $\gamma=(1+b_*^2)(1+c_*^2)$ we obtain explicitly
\begin{align}
 q_0&=\sqrt{(Y+3)(-3-d)}~,~q_1=\sqrt{(Y+1)(-1-d)}~,~q_2=\sqrt{(2-Y)(2-d)},\notag\\
 H_*&=\frac{2(Y-d)(d-2)}{25\nu}
       [\gamma(4d+7)\nu+15(d-2)(c_*^2-b_*^2)],\notag\\
 K_*&=\frac{2\gamma}{25}
       [q_0q_1(2-d)^2-q_2^2(d+3)(d+1)]\notag\\
 &\quad+\frac{6(b_*-c_*)(1-b_*c_*)q_2(2-d)}{5\nu}
                      [q_0(-1-d)+q_1(-3-d)],\notag\\
 \lambda_B&=\frac{H_*-K_*}{9}-k^2.
 \label{sm:eq:bps-electric-map}
\end{align}
Equations~\eqref{sm:eq:bps-a-k} and \eqref{sm:eq:bps-electric-map}
determine the supersymmetric lens for each admissible choice of
$(Y,d,\nu)$. Restoring the scale sends $(a_B,k,\lambda_B)$ to
$(\ell^2a_B,\ell k,\ell^2\lambda_B)$.

\paragraph{The path from the reference solution.}
We next verify that the limiting metric and Maxwell potential
coincide component by component with Eq.~\eqref{sm:eq:bps-target-fields}.
To start at the reference solution we now allow $Y$ and $d$ to
vary as well. We choose
\sectionlabel{sm:sec:bps-exact-path}
\begin{align}
 h(s)&=\frac14+\frac74s~,~Y(s)=\frac1{10}+\frac9{10}s~,~
 d(s)=-14+10s~,~a_1(s)=\frac58-\frac{13}{8}s~,~0\leq s<1.
 \label{sm:eq:bps-connecting-path}
\end{align}
At $s=0$ we take the roots in Eq.~\eqref{sm:eq:roots} and
follow them continuously. Solving $1+a_1(s)=\epsilon$ for
$s=1-8\epsilon/13$ and substituting in the other three functions
gives
\begin{equation}
 h=2-\frac{14}{13}\epsilon~,~Y=1-\frac{36}{65}\epsilon~,~d=-4-\frac{80}{13}\epsilon~,~a_1=-1+\epsilon.
 \label{sm:eq:bps-exact-epsilon}
\end{equation}
The limiting values are therefore $(Y,d,\nu)=(1,-4,14/13)$.
The $O(\epsilon)$ changes in $Y,d$ leave the leading spatial
equations and the slope $B$ unchanged. We obtain
$b_*\simeq0.492972$, $c_*\simeq0.793042$ and $B\simeq0.363849$,
giving $a_B\simeq1.62712$, $k\simeq4.98286$ and
$\lambda_B\simeq-11.4098$. The spatial quadratic has distinct
roots and $\partial_\beta E_T$ is nonzero at the limiting root.
Hence we can expand $b,c,\beta$ in powers of $\epsilon$ about
this solution.

\sectionlabel{alg:s6:compact}
The factor $1-\beta^2$ relating $\partial_T$ to $\partial_t$
vanishes as $\beta\to-1$. We must combine it with the factors multiplying
$\dd t$ in Eq.~\lettereq{eq:fields}{2} of the letter.
To display the powers of $1+\beta$ in these factors we use
\begin{equation}
 q_\beta=\frac{1+\beta}{1-\beta}~,~\beta=\frac{q_\beta-1}{q_\beta+1}~,~1-\beta^2=\frac{4q_\beta}{(1+q_\beta)^2}.
\end{equation}
Thus $q_\beta=B\epsilon/2+O(\epsilon^2)$. With
$H_\pm=H_p-\widetilde H_p\pm2K_p$ and
$H_\Sigma=H_p+\widetilde H_p$, Eq.~\eqref{sm:eq:compact-CJ} becomes
\begin{equation}
 (1+q_\beta)^2C=H_-+2q_\beta H_\Sigma+q_\beta^2H_+~,~4\mathcal J=H_\Sigma^2-H_-H_+.
 \label{sm:eq:compact-BPS-adapted-warp}
\end{equation}
Similarly, $(1+q_\beta)^3\boldsymbol R$ is cubic in $q_\beta$.
Substituting Eq.~\eqref{sm:eq:bps-exact-epsilon} and cancelling
common powers of $\epsilon$ gives the limit of the negative
squared norm $-g_{TT}$ of $\partial_T$,
\begin{equation}
 (1-\beta^2)^2\frac{\mathcal J}{C^2}\longrightarrow f_B^2.
 \label{sm:eq:compact-BPS-norm-limit}
\end{equation}
For the remaining components we
use $\dd q^A=P^A{}_B\dd X^B$ as in
Section~\ref{sm:sec:compact-metric-forms}. In the potential
\eqref{sm:eq:compact-generated-potential} we first differentiate
at fixed seed, then transform to $(T,\Phi,\Psi)$ and subtract
$A_\infty$ as in Eq.~\eqref{sm:eq:family-potentials-algebraic}.

For an exact check we expand the finite sums of
Section~\ref{sm:app:compact-stationary}, keeping $u,v$ arbitrary.
All coefficients can be calculated by rational arithmetic in
$u,v$ and three positive square roots. We denote the set of
such expressions by
\begin{equation}
 \mathbb Q(u,v)(r,z,q)~,~r^2=6~,~q^2=3~,~z^2=\frac{851r}{3042}+\frac{689081}{152100}~,~r,z,q>0.
 \label{sm:eq:bps-proof-field}
\end{equation}
Here $r$ denotes a square root only in this algebraic calculation.
The individual terms may contain negative powers of $\epsilon$.
All such powers cancel in the metric and the potential after the
change of frame and gauge.

We denote the constant term by a star and set
$G_*(w)=(w+3)(w+1)(w-2)^2$. As in
Eq.~\eqref{sm:eq:family-surface-arrays}, $C=\delta^2\chi$,
$g_{AB}=N_{AB}/(\delta^2 C^2)$ and $A_A$ are the canonical
potential components before the subtraction at infinity.
Writing $g_B,A_B^{(o)}$ for Eq.~\eqref{sm:eq:bps-target-fields}
in the coordinates of Eq.~\eqref{sm:eq:bps-lens-coordinates}, we find
\begin{align}
 -\frac{C_*}{\delta^2G_*(u)}&=(g_B)_{uu}~,~\frac{C_*}{\delta^2G_*(v)}=(g_B)_{vv},\notag\\
 (N_{AB})_*&=\delta^2C_*^2(g_B)_{AB}~,~\left(\frac{A_A-(A_\infty)_A}{\sqrt3}\right)_*
 =\frac{(A_B^{(o)})_A}{\sqrt3}~~.
 \label{sm:eq:bps-exact-component-identities}
\end{align}
The $uu$ and $vv$ components, the six independent components along
$(T,\Phi,\Psi)$ and the three potential components agree
identically (see \smfile{8}). The expansion gives smooth convergence
on compact subsets of the open exterior for every $\ell>0$.
At the horizon we use the regular extension of the supersymmetric
solution~\cite{kl14}.

\paragraph{Regularity and scope of the limit.}
We check that the parameters obtained on this path satisfy the
regularity conditions of the known lens~\cite{kl14,tn16}.
Near $r=0$, $f_B^{-1}\sim F_B/r$ and
$\omega_{B,\psi}\sim W_B/r$. The horizon area is proportional to
$\sqrt{\Delta_B}$, where
\begin{equation}
 F_B=\lambda_B+\frac{k^2}{2}~,~W_B=-\frac{k^3}{4}-\frac{3k\lambda_B}{4}-\frac{3ka_B}{2}~,~\Delta_B=\frac{F_B^3}{2}-W_B^2.
\end{equation}
Algebraic bounds give $F_B\simeq1.00462>0$ and
$\Delta_B\simeq0.303446>0$ at the horizon, and
$1+\lambda_B/a_B\simeq-6.01228<0$ at the smooth second centre.
For this particular lens we can also establish stable causality
throughout the exterior. In the canonical frame the numerator is
$\mathcal P_T=\lim_{\epsilon\to0}(\mathcal N_T/\alpha^2)$, with
$\mathcal N_T$ defined in Eq.~\eqref{sm:eq:causal-numerator}.
Since $\alpha\to0$, we cancel the common zero before taking
the limit. The Bernstein coefficients of $C_*$ and $-\mathcal P_T$
are strictly positive on
$[-3,-1]\times[-1,2]$ (see \smfile{8}), so the gradient of $T$ is
timelike,
\begin{equation}
 (g_B)^{TT}=\frac{\mathcal P_T}
 {C_*(u-2)^2(v+3)(v-2)^2}<0~,
 \label{sm:eq:extremal-time-norm}
\end{equation}
and therefore the solution is causal.
The exact field comparison applies to the path
\eqref{sm:eq:bps-connecting-path}. We test regularity of its
non-extremal members numerically at selected points.
To test the parameter formulas away from this path, we also
take $(Y,d,\nu)=(0.5,-4,1),(0.6,-4.2,0.7),(0.8,-3.8,1.5)$
in Eq.~\eqref{sm:eq:lens-bps-path}. In all three cases the fields
converge numerically to Eq.~\eqref{sm:eq:bps-target-fields},
$\kappa_H,\Omega_i,\mathcal Q_D$ tend to zero and the electric
horizon potential $\Phi_e$ of Eq.~\eqref{sm:eq:family-potentials-algebraic}
tends to $\sqrt3$ (see \smfile{8}). The global conditions on the
supersymmetric solutions are discussed in
Refs.~\cite{kl14,tn16,to17,bl19}. Lenses with Kaluza-Klein
asymptotics~\cite{t18} have different boundary conditions.
Section~\ref{sm:sec:complex-saddle} treats the complex
supersymmetric limit with finite thermal period~\cite{crt25,beim25}.

\paragraph{Charges of the supersymmetric lens.}
We read off the conserved charges by expanding the fields in
Eq.~\eqref{sm:eq:bps-target-fields} at large $R$, with $R^2=4r$.
For the Komar integrals on the horizon we use the leading terms
of $f_B$ and $\omega_{B,\psi}$ at $r=0$ given above. In the
$(\Phi,\Psi)$ basis we find
\begin{align}
 G_5M&=3\pi(\lambda_B+k^2)~,~G_5Q=\sqrt3\pi(\lambda_B+k^2),\notag\\
 G_5J_\Phi&=-\pi k(2k^2+3\lambda_B)~,~G_5J_\Psi=-\pi k(2k^2+3\lambda_B+6a_B),
 \label{sm:eq:bps-endpoint-adm}\\
 G_5M_K[H]&=0~,~G_5J^K_\Phi[H]=0~,~
 G_5J^K_\Psi[H]=-\frac{4\pi W_B\Delta_B}{F_B^3}~,~G_5\mathcal Q_D=0.
 \label{sm:eq:bps-endpoint-surfaces}
\end{align}
The horizon area, temperature, angular velocities and potentials are
\begin{equation}
 A_H=32\pi^2\sqrt{\Delta_B}~,~\kappa_H=T_H=\Omega_\Phi=\Omega_\Psi=0~,~\Phi_e=\sqrt3~,~\Phi_D=2\sqrt3k.
 \label{sm:eq:bps-endpoint-thermo}
\end{equation}
Thus $M=\sqrt3 Q$. For $W_B\ne0$ the horizon carries angular
momentum along $m_\Psi$.
The vanishing of $\mathcal Q_D$ follows from
Eq.~\eqref{sm:eq:disc-conjugate} since $U_\Phi$ takes the same
value on the outer axis and the horizon.
In \smfile{10} we give the exact BPS charges and the surface
integrals from which we obtain them.

Regularity also excludes a vanishing ADM angular momentum.
Indeed, $a_B>0$, $F_B>0$ and $1+\lambda_B/a_B<0$ imply
$-k^2/2<\lambda_B<-a_B<0$. Hence $k\ne0$ and
$2k^2+3\lambda_B>k^2/2$. Writing $x_B=-\lambda_B/k^2$ and using
Eq.~\eqref{sm:eq:bps-endpoint-adm} in Eq.~\lettereq{eq:reduced}{12}
of the letter gives
\begin{equation}
 |j_\Psi|>|j_\Phi|=\frac{2-3x_B}{\sqrt{32}\,(1-x_B)^{3/2}}>\frac14~,~
 0<x_B<\frac12~.
 \label{sm:eq:spin-bps}
\end{equation}
The expression for $|j_\Phi|$ decreases to $1/4$ as $x_B\to1/2$.
Thus both ADM angular momenta are nonzero even though
$J_\Phi^K[H]=0$ and both angular velocities vanish. This argument
applies to the regular two-centre BPS lens independently of
the path used to reach it.

\subsection{A regular extremal lens above the BPS bound}\sectionlabel{sm:sec:nonbps-extremal}
We now merge the same two roots of $G$ while keeping the charging
parameter $\beta$ strictly inside $(-1,1)$. The time normalization
$1-\beta^2$ then has a nonzero limit. We first solve the lens
conditions and determine when the horizon retains finite area.
For one explicit choice of parameters we establish regularity
and evaluate the charges to check that $M>\sqrt3 Q$. We then
vary the parameters to test whether both spins can increase
at fixed $M,Q$ and spin ratio.

\paragraph{The limiting soliton parameters.}
We take $h=2-\epsilon$, $\epsilon\to0^+$, holding $-1<Y<2$
and $d<-3$ fixed. It is convenient to prescribe the limiting
value $\beta_*$ and solve for $a=a_1$. We assume $a\ne-1$.
As in Section~\ref{sm:sec:lens-bps}, only $\widehat t_2$ and
$\widehat t_3$ in Eq.~\eqref{sm:eq:family-real-roots} diverge.
We use the same coefficients $t_0^*,t_1^*,T_*,S_*,D_*$ as in
Eq.~\eqref{sm:eq:bps-limiting-solitons}, now with $\nu=1$. Thus $\widehat t_3=T_*/\epsilon$
and $\widehat t_2=-T_*/\epsilon+S_*+O(\epsilon)$.

The spatial rod conditions are the two components $E_1=0$ and
$E_2=0$ of Eq.~\eqref{sm:eq:family-spatial}. The terms proportional
to $(1+a)(b-c)/\epsilon$ force $b-c=O(\epsilon)$. Writing $b_*$
for the common limit of $b,c$, we add the two equations to obtain
$(t_0^*-t_1^*)(b_*^2-1)+2S_* b_*=0$. The sign $\sigma$ labels
the two roots of this quadratic,
\begin{align}
 b_*&=\frac{-S_*+\sigma\sqrt{S_*^2+D_*^2}}{D_*}~,~\sigma=\pm1.
\end{align}

\sectionlabel{alg:s6:nonbps-controls}
Although $b$ and $c$ approach the same value, the product
$(b-c)\widehat t_3$ can have a nonzero limit. The finite part of the
component $E_1=0$ of Eq.~\eqref{sm:eq:family-spatial} gives
$T_*(1+a)\lim_{\epsilon\to0}(b-c)/\epsilon=X(a)$, where
\begin{align}
 X(a)&=a(t_0^*+b_*^2t_1^*)+t_1^*+b_*^2t_0^*.
\end{align}
For the temporal equation \eqref{sm:eq:family-temporal} we use
the same $w_Y,w_d$ and $S_q$ as in the derivation of
Eq.~\eqref{sm:eq:bps-boost-slope}. For $q=Y,d$ the weighted
limits of $\widehat t_0,\widehat t_1$ are
\begin{align}
 t_{q0}&=\frac{w_qt_0^*}{q+3}~,~t_{q1}=\frac{w_qt_1^*}{q+1}.
\end{align}
The weighted sum of $\widehat t_2$ and $\widehat t_3$ tends to
$S_q$. Its term proportional to $T_*/(q-2)^2$ arises because
the two divergent terms have divisors $q-2+\epsilon$ and $q-2$.
We now substitute the solution of the spatial rod conditions into
the weighted vectors $E_Y,E_d$ of Eq.~\eqref{sm:eq:family-temporal}.
For $q=Y,d$ and $i=1,2$ we write
$E_{q,i}^*(a)=\lim_{\epsilon\to0^+}(E_q)_i$.
Thus $E_{Y,2}^*$ is the limit of the second component of
$E_Y$. Writing $\beta=\beta_*$ in the limiting expressions,
we obtain the coefficients and the time equation $E_{T,*}=0$,
\begin{align}
 E_{q,1}^*(a)&=-2S_qb_*-\frac{2w_qX(a)}{q-2}
            +2a(b_*^2t_{q1}+t_{q0})+(1+b_*^2)(t_{q0}+t_{q1}),\notag\\
 E_{q,2}^*(a)&=-2S_qab_*+\frac{2w_qX(a)}{q-2}
            -a(1+b_*^2)(t_{q0}+t_{q1})-2b_*^2t_{q0}-2t_{q1},\notag\\
 E_{T,*}(a,\beta)&=-E_{Y,2}^*(a)-3\beta E_{d,1}^*(a)
                   +3\beta^2E_{d,2}^*(a)+\beta^3E_{Y,1}^*(a).
\end{align}
This equation is linear in $a$ at fixed $(Y,d,\beta_*,\sigma)$.
We thus obtain $a_*$ and the leading term of $b-c$,
\begin{equation}
 a_*=-\frac{E_{T,*}(0,\beta)}{E_{T,*}(1,\beta)-E_{T,*}(0,\beta)}~,~\frac{b-c}{\epsilon}\longrightarrow
 \frac{X(a_*)}{T_*(a_*+1)}.
 \label{sm:eq:extremal-spin-controls}
\end{equation}
We require the displayed denominators to be nonzero and the
root $\beta_*$ of the temporal cubic to be simple. For
$\epsilon>0$ we hold $a_1=a_*$ fixed, solve
Eq.~\eqref{sm:eq:family-spatial} on the chosen branch and
follow the root of Eq.~\eqref{sm:eq:family-temporal} that
tends to $\beta_*$.

\paragraph{Area and angular velocities.}
\sectionlabel{alg:s6:horizon}
To see how a finite area survives the merger, we take the limit
of the horizon formulas in Eq.~\eqref{sm:eq:family-horizon-algebraic}
at $\ell=1$. We need the change of frame $P_*=\lim P$ and the
coefficient $W=\lim\epsilon w$ of the divergent horizon vector
$w$. Put $a=a_*$ and $b=b_*$. The contribution from the difference
of the two soliton parameters is $L=T_*\lim(b-c)/\epsilon$.
The real angular coefficients $U,V$ obtained from
$U_1/\ii,V_1/\ii$ in Eq.~\eqref{sm:eq:UV} are then
\begin{align}
 L&=\frac{X(a)}{a+1}~,~U=-t_1^*-b^2t_0^*+aL-a\,b\,S_*~,~V=a(b^2t_1^*+t_0^*)-L-bS_*.
\end{align}
For the time components of the axial generators we need the
weights in Eq.~\eqref{sm:eq:time} before division by $R_d$.
For $(q,R)=(Y,R_0^*),(d,R_d^*)$ the corresponding coefficients are
\begin{align}
 \bar t_0&=\frac{Rt_0^*}{q+3}~,~\bar t_1=\frac{Rt_1^*}{q+1}~,~
 \bar S=R\left(\frac{S_*}{q-2}+\frac{T_*}{(q-2)^2}\right)~,~\widehat L=\frac{RL}{q-2},\notag\\
 U_q&=-\bar t_1-b^2\bar t_0+a\widehat L-ab\bar S~,~
 V_q=a(b^2\bar t_1+\bar t_0)-\widehat L-b\bar S.
\end{align}
In terms of Eq.~\eqref{sm:eq:explicit-time-components} we write
$t_u=\lim\tau_u/\ii$ and $t_v=\lim\tau_v/\ii$.
The time components of $L_u,L_v$ are then $-2t_u,-2t_v$.
Writing $H_t$ for the time component of the leading horizon
vector after extracting $(1+b^2)T_*$, we obtain
\begin{align}
 t_u&=-V_Y-3\beta U_d+3\beta^2V_d+\beta^3U_Y~,~
 t_v=U_Y+3\beta V_d-3\beta^2U_d-\beta^3V_Y,\notag\\
 P_*&=\begin{pmatrix}1-\beta^2&-2t_v&-2t_u\\0&-2U&2V\\0&2V&-2U\end{pmatrix}~,~
 H_t=\frac{R_0^*}{Y-2}(1+a\beta^3)-3\frac{R_d^*}{d-2}\beta(a+\beta),\notag\\
 W&=(1+b^2)T_* P_*^{-1}\begin{pmatrix}H_t\\1\\a\end{pmatrix}.
\end{align}
For $\det P_*\ne0$ and $W_0\ne0$, the time component of $w$
therefore grows as $W_0/\epsilon$. Since
$\kappa_H=1/(2|w_0|)$, the surface gravity vanishes linearly
and cancels the factor $2-h$ in the area formula. We find
\begin{equation}
 {
 \Omega_i=\frac{W_i}{W_0}~,~A_H=8\pi^2|\det P_*\,W_0|~,~\kappa_H=0~,~\lim_{\epsilon\to0^+}\frac{\kappa_H(\epsilon)}{\epsilon}
       =\frac1{2|W_0|}.}
\end{equation}
The coefficient $k_\infty$ relating $u,v$ to the asymptotic
radius in Eq.~\eqref{sm:eq:radial-normalization} tends to
$18\det P_*$. Equation~\eqref{sm:eq:scaling-observables}
restores the scale dependence.

\paragraph{The fields of an exact solution.}
We construct the limiting metric and Maxwell potential in
Eq.~\lettereq{eq:nonbps-fields}{11} of the letter. For
$\epsilon>0$ we form $C,N_{AB},\mathsf a_A$ in the canonical
coordinates $X^A=(T,\Phi,\Psi)$ using
Eq.~\eqref{sm:eq:family-surface-arrays}.
We subtract the constant potential at infinity as in
Eq.~\eqref{sm:eq:family-potentials-algebraic}, so that
$\sqrt3\,p_A=\mathsf a_A-C(A_\infty)_A$.
We expand these expressions in $\epsilon$, including the
difference in Eq.~\eqref{sm:eq:extremal-spin-controls}, and
cancel the negative powers before taking the constant terms.
This yields $C_*,p_A^*$ of bidegree $(2,2)$ and $N_{AB}^*$
of bidegree at most $(6,6)$. For general $(Y,d,\beta_*,\sigma)$
we evaluate their coefficients numerically. Both roots of
the quadratic for $b_*$ give extremal lenses. After matching
the angular orientations, we find two such lenses with
opposite signs of $\sigma$ and the same $M,Q,J_\Phi,J_\Psi$
to numerical precision. Their disc potentials differ, and the
horizon area for $\sigma=-1$ is about $3.6\%$ smaller than
for $\sigma=+1$ (see \smfile{9}).

For an exact calculation we choose
$(Y,d,\beta_*,\sigma)=(1,-4,-2/3,+1)$. Then
$t_0^*=1/25$, $t_1^*=-\sqrt6/6$, $T_*=2\sqrt6/5$,
$S_*=13\sqrt6/150$ and
\begin{align}
 a_*&=-\frac{E_{T,*}(0,-2/3)}{E_{T,*}(1,-2/3)-E_{T,*}(0,-2/3)}
       \simeq 0.142842~,~
 b_*=\frac{\sqrt{S_*^2+D_*^2}-S_*}{D_*}
       \simeq 0.632881.
 \label{sm:eq:nonbps-exact-parameter}
\end{align}
The coefficients of the polynomials can now be computed using
rational numbers and the three square roots $\sqrt6,\sqrt3$
and $z_t=\sqrt{S_*^2+D_*^2}>0$. We denote the set of numbers
obtained by rational operations on these roots by
$\mathbb Q(\sqrt6,\sqrt3,z_t)$. The explicit polynomials are
given in \smfile{1} and their derivation in \smfile{9}.

\sectionlabel{sm:sec:compact-endpoints}
Equivalently, we can take the same limit directly in the metric
of Eq.~\lettereq{eq:fields}{2} of the letter. With stars denoting
the finite limits of the functions in Eqs.~\eqref{sm:eq:compact-CJ}
and \eqref{sm:eq:compact-rotation}, $\beta_*=-2/3$ gives
\begin{align}
 C_*&=H_{p,*}-\frac49\widetilde H_{p,*}-\frac43K_{p,*}~,~\mathcal J_*=H_{p,*}\widetilde H_{p,*}+K_{p,*}^2,\notag\\
 G_*(z)&=(z+3)(z+1)(z-2)^2~,~\boldsymbol\omega_*=\boldsymbol R_*/\mathcal J_*.
 \label{sm:eq:compact-nonbps-limit}
\end{align}
For the Maxwell potential we take the $\beta$ derivatives in
Eq.~\eqref{sm:eq:compact-generated-potential} before substituting
$\beta(\epsilon)$. We then use $P_*$ to express the limiting
fields in $(T,\Phi,\Psi)$ and subtract $A_\infty$. The two
representations agree wherever both stationary coordinate
expressions are defined (\smfile{9}).

\paragraph{Exterior regularity.}
For the solution in Eq.~\eqref{sm:eq:nonbps-exact-parameter} we
can check the signs of the metric throughout the exterior by the
method of Section~\ref{sm:sec:positivity}. We omit the stars on
$C,N_{AB},p_A$ and retain the sign of the determinant
$d_P=\det P_*$, so that $|d_P|$ is the extremal limit of
$D_P$ in Eq.~\eqref{sm:eq:family-horizon-algebraic}. Inverting the
$(T,\Phi,\Psi)$ block of the metric gives
\begin{equation}
 \det N=d_P^2\delta^2 C^6G_*(u)G_*(v)~,~R^{AB}=\frac{(\adj N)^{AB}}{d_P^2C^3}~,~\mathcal P_T=\frac{R^{TT}}{(u+3)(u+1)(v+1)}.
\end{equation}
Here $\mathcal P_T$ includes the same time normalization as in
Section~\ref{sm:sec:lens-bps}, now with $\alpha\to1-\beta_*^2\ne0$.
Both $R^{AB}$ and $\mathcal P_T$ are polynomials. As in
Eq.~\eqref{sm:eq:extremal-time-norm}, the sign of $g^{TT}$
in the exterior is the sign of $\mathcal P_T/C$. On the whole
rectangle $[-3,-1]\times[-1,2]$, outward-rounded bounds on the
Bernstein coefficients give $C>0$ and $-\mathcal P_T>0$.
Thus $T$ is a time function. At $(u,v)=(-2,0)$ both
$N_{\Phi\Phi}$ and $(\adj N)_{TT}$ are positive, so the
two-dimensional angular metric is positive definite there.
Since the determinant of the metric is nonzero in the open
exterior, the signature remains Lorentzian throughout.

At infinity $k_\infty\simeq2.43431>0$ and $g_{TT}\to-1$.
On $u=-3,u=-1,v=-1$ the primitive generators have components
$(0,2,1),(0,0,1),(0,1,0)$, respectively. Their $2\pi$ periods
give smooth axes and the potential is regular in the corresponding
patches. The determinant of the two axial vectors at the corner
has absolute value one. At the two poles of the horizon it has
absolute value two, giving the $L(2,1)$ topology.

\paragraph{Extension across the extremal horizon.}
At $v=2$ the double zero of $G_*(v)$ produces a double pole in
$g_{vv}$. To remove this coordinate singularity we construct
ingoing coordinates from the coefficients of the double and
simple poles in the inverse metric $g^{AB}$ along
$X^A=(T,\Phi,\Psi)$. Put $\Delta_v=v-2$. We first remove the double
pole by forming $M_{AB}=\Delta_v^2 C g^{AB}/\delta^2$ entry by entry.
Its value and first derivative at the horizon determine the two
constant vectors $a^A,b^A$ needed for the coordinate change,
\begin{align}
 M_{AB}&=\frac{R^{AB}}{\delta^2G_*(u)(v+3)(v+1)}~,~R_2=M|_{v=2}~,~R_1=\partial_vM|_{v=2},\notag\\
 r_2&=(R_2)_{TT}~,~r_1=(R_1)_{TT}~,~a^A=(R_2)_{AT},\notag\\
 b^A&=(R_1)_{AT}+\left(-\frac4{15}-\frac{r_1}{2r_2}\right)a^A~,~k_0^2=-\frac1{15r_2}>0~,~w_{\rm in}^A=a^A+\Delta_v b^A.
\end{align}
The matrices $R_2,R_1$ are independent of $u$ and $R_2$ has
rank one. Thus the shifts depend only on $\Delta_v$ and can be
integrated. Taking $k_0=-\sqrt{k_0^2}$ gives the ingoing choice
\begin{equation}
 dX^A=dX_{\rm in}^A+k_0\left(\frac{a^A}{\Delta_v^2}
                              +\frac{b^A}{\Delta_v}\right)d\Delta_v.
 \label{sm:eq:nonbps-ingoing}
\end{equation}
The mixed and radial metric components are regular if the two
quotients
\begin{align}
 U_A&=\frac{N_{AB}w_{\rm in}^B}{\Delta_v^2}~,~
 V=\frac{k_0^2(v+3)(v+1)w_{\rm in}^AN_{AB}w_{\rm in}^B+C^3\Delta_v^2}{\Delta_v^4}
\end{align}
are polynomials. Exact division gives zero remainder in each case.
Consequently $g_{A\Delta_v}=k_0U_A/(\delta^2C^2)$ and
$g_{\Delta_v\Delta_v}=V/[\delta^2C^2(v+3)(v+1)]$ extend smoothly across
$\Delta_v=0$, with $\det g=-d_P^2C^2/\delta^8$ finite and nonzero.
The regular axis coordinates cover the two poles.

The same shifts add a radial term to the potential. Its singular
part is determined by $j_0=(p_Aw_{\rm in}^A/C)|_{v=2}$ and
$j_1=\partial_v(p_Aw_{\rm in}^A/C)|_{v=2}$. Both are independent of $u$,
so $\sqrt3 k_0(j_0/\Delta_v^2+j_1/\Delta_v)\dd\Delta_v$ is locally exact.
The quotient
\begin{equation}
 U_F=\frac{p_Aw_{\rm in}^A-(j_0+\Delta_v j_1)C}{\Delta_v^2}
\end{equation}
is again a polynomial. Subtracting the exact term leaves the
regular potential
\begin{equation}
 A^{\rm reg}=\frac{\sqrt3}{C}
       \left(p_A dX_{\rm in}^A+k_0U_Fd\Delta_v\right).
\end{equation}
The horizon generator is $\xi^A=a^A/r_2$ and $\kappa_H=0$.
In \smfile{9} we check the field equations outside, on and
just inside the horizon and verify numerically that the
non-extremal fields, charges and area approach their limiting
values as $h\to2$.

\paragraph{Charges and thermodynamics of the non-BPS lens.}
To determine the gap to the BPS bound we apply
Eq.~\lettereq{eq:charges}{9} of the letter to the limiting
fields at the parameters in Eq.~\eqref{sm:eq:nonbps-exact-parameter}.
Since $G_*'(-1)=18$, the radial normalization is
$k_\infty=2C_*(-1,-1)/9$. At $\ell=1$ we obtain
\begin{equation}
 G_5 M\simeq76.2434~,~G_5 Q\simeq42.0713~,~G_5 J_\Phi\simeq-89.7549~,~G_5 J_\Psi\simeq-212.330~.
 \label{sm:eq:nonbps-endpoint-adm}
\end{equation}
At $v=2$ the vector $w_{\rm in}^A$ in the ingoing coordinate
transformation reduces to $a^A$. Contracting the potential
with $\xi^A=a^A/r_2$ therefore gives $\Phi_e=-\sqrt3 j_0/r_2$.
On the disc we evaluate $\Phi_D=-\sqrt3(2p_\Phi+p_\Psi)/C$
at $(u,v)=(-3,0)$. At $\ell=1$ the thermodynamic quantities are
\[
 \begin{aligned}
 T_H&=0~,~ A_H\simeq268.358~,~
 \Omega_\Phi\simeq-0.157605~,~ \Omega_\Psi\simeq-0.113323~,\\
 \Phi_e&\simeq0.257941~,~\Phi_D\simeq14.4459~,~
 G_5\mathcal Q_D\simeq1.11867~.
 \end{aligned}
\]
The gap in Eq.~\eqref{sm:eq:lens-bps-gap} is strictly positive,
$G_5(M-\sqrt3 Q)\simeq3.37371$. The horizon Komar integral gives
$G_5J_\Psi^K[H]\simeq5.294$, so the angular momentum of the
horizon along $m_\Psi$ has the opposite sign to the total.
In \smfile{10} we give the exact charges and
independent surface integrals, and \smfile{1} evaluates the
solutions at any positive scale.

\paragraph{Does extremality maximise the angular momenta?}
For the five-dimensional vacuum family of Ref.~\cite{mp86},
both spin magnitudes are maximal at extremality for fixed $M$
and spin ratio $\rho$. For the non-BPS lenses we vary
$(Y,d,\beta_*)$ at fixed $M,Q,\rho$ within the extremal family.
We find that both spin magnitudes can increase. For example,
starting from the solution above we can increase both by $0.1\%$
as $\widehat\Phi_D$ changes from $1.65441$ to $1.65063$.
Thus extremality need not maximise $|J_\Phi|$ or $|J_\Psi|$
at fixed $M,Q,\rho$ when $\Phi_D$ is free to vary.

If we also fix $\Phi_D$ and move away from extremality, the
first law in Eq.~\lettereq{eq:firstlaw}{10} of the letter gives
$T_H\,\dd S+\Omega_i\,\dd J_i=0$. Since $\rho$ is fixed and
$\Omega_iJ_i\ne0$, we have $\dd J_i/\dd\epsilon=0$ at $T_H=0$
for $\epsilon=2-h$. On the three
paths tested we find $J_i(\epsilon)/J_i(0)=1-c_J\epsilon^2+O(\epsilon^3)$
with $c_J>0$, supporting a local maximum of both spin magnitudes
at extremality along each path (see \smfile{9}).
\FloatBarrier

\subsection{Lower bounds on the angular momenta}\sectionlabel{sm:sec:spin-bounds}
We have seen that extremality need not maximise the angular
momenta. Can one of them vanish? For the supersymmetric lens the
charges themselves answer this question. For the non-extremal
family we use the lens conditions and regularity at the corner
where the disc meets the outer axis. We need a bound independent
of the temperature since a nonzero angular momentum could otherwise
tend to zero at extremality.

\begin{proposition}\label{sm:prop:spin-bounds}
Consider the real family in Eq.~\eqref{sm:eq:family-chart} with
$|\beta|<1$ and the three lens conditions
\eqref{sm:eq:family-spatial} and \eqref{sm:eq:family-temporal}.
Assume a nondegenerate angular frame at infinity, $k_\infty>0$,
$M>0$ and $C(-3,-1)>0$. In the angular basis of
Eq.~\eqref{sm:eq:explicit-family-charges}, the reduced spins of
Eq.~\lettereq{eq:reduced}{12} of the letter satisfy
\begin{equation}
 |j_\Phi|>\frac1{10}~,~ |j_\Psi|>\frac14~,~ J_\Phi J_\Psi>0~.
 \label{sm:eq:spin-bounds}
\end{equation}
The same bounds hold in every extremal limit of this family in
which the ADM charges converge and the limiting mass is finite
and positive.
\end{proposition}

The two semi-infinite rods fix the rotation planes. Reversing
one angular orientation changes the sign of the product in
Eq.~\eqref{sm:eq:spin-bounds} and preserves both magnitude bounds.
The two angular components of $L_0=L_u+2L_v$ give the pair
of real equations in Eq.~\eqref{sm:eq:family-spatial} for $b,c$.
We include both branches of their solutions and every admissible
real root of the time component, Eq.~\eqref{sm:eq:family-temporal}.
We do not restrict the parameters to the neighbourhood of the
reference solution in Section~\ref{proposal:family}.

\paragraph{Reducing the spatial lens conditions.}
We first extract the combinations of the roots that enter the
directions of the rods. In this proof the subscript $s$ labels
auxiliary scalars. We collect the four ratios $\varpi_i$ in
$\varpi=(\varpi_0,\varpi_1,\varpi_2,\varpi_3)$ and write
\begin{equation}
 \varpi_i=\frac{Y-x_i}{x_i-d}~,~ s_\varpi=\sum_i|\varpi_i|~,~
 D_\varpi=\prod_i(1+\varpi_i)~,~
 \frac{\varpi}{s_\varpi}=(\hat r_0^2,\hat r_1^2,-\hat r_2^2,-\hat r_3^2)~,
\end{equation}
where $\hat r_0>\hat r_1>0$ and $\hat r_3>\hat r_2>0$. The ordering follows from
Eq.~\eqref{sm:eq:family-chart}. We use the sums and differences
$\hat r_\pm=\hat r_0\pm \hat r_1$, $\hat h_\pm=\hat r_3\pm \hat r_2$ and set
\begin{align}
 \hat\mu&=\hat r_0\hat r_1~,~\hat\nu=\hat r_2\hat r_3~,~\hat s=\hat\mu+\hat\nu~,~ \hat f=\hat\mu-\hat\nu~,~
 H_0=\hat r_0^2+\hat r_1^2~,~A_\pm=1\pm2\hat f~,\notag\\
 P_s&=\hat\mu+\hat s\hat f~,~Q_s=\hat\mu-\hat s\hat f~,~
 R_s=\hat s\hat f-\hat\nu~,~T_s=\hat\nu+\hat s\hat f~,~
 W_s=\hat\mu^2-H_0\hat s\hat f+\hat s^2\hat f^2~.
\end{align}
Since $|\hat f|<\hat s<1/2$ and $2\hat\mu<H_0<1-2\hat\nu$, we have
$Q_s,T_s>0$. The identities
\begin{equation}
 W_s=\prod_{i=0,1}\prod_{j=2,3}(\hat r_i^2+\hat r_j^2)~,~
 \hat r_+^2T_s^2+\hat h_-^2P_s^2=A_+W_s~,~
 \hat h_+^2Q_s^2+\hat r_-^2R_s^2=A_-W_s
\end{equation}
will fix the normalizations below. Substituting
$x_i=d+(Y-d)/(1+\varpi_i)$ into Eq.~\eqref{sm:eq:family-real-roots}
gives
\begin{equation}
 (\widehat t_0+\widehat t_1,\widehat t_0-\widehat t_1,
 \widehat t_2+\widehat t_3,\widehat t_2-\widehat t_3)
 =\frac{D_\varpi}{(Y-d)s_\varpi^{5/2}W_s}
 \left(-\frac{P_s}{\hat r_+},\frac{Q_s}{\hat r_-},
 \frac{R_s}{\hat h_+},-\frac{T_s}{\hat h_-}\right).
\end{equation}

For $a=\pm1$ the spatial equations force $U_1\pm V_1=0$,
respectively, so the two outer axes cannot define the asymptotic
frame. For the remaining values of $a$ we set
$X_s=(1+a)/(1-a)$ and write
$\Sigma_+=\arctan b+\arctan c$, $\Sigma_-=\arctan b-\arctan c$.
This parametrises the combinations $1\mp bc$ and $b\pm c$ in
Eq.~\eqref{sm:eq:family-spatial} by two pairs of direction
cosines. Adding the two equations fixes the first pair. We write
the second in terms of two real numbers $m_0,n_0$,
\begin{equation}
 (\cos\Sigma_+,\sin\Sigma_+)=\frac{(\hat r_-R_s,\hat h_+Q_s)}{\sqrt{A_-W_s}}~,~
 (\cos\Sigma_-,\sin\Sigma_-)=\frac{(\hat r_+m_0,\hat h_-n_0)}{X_s\sqrt{A_-W_s}}~,
\end{equation}
up to a common sign which drops out of all the bounds. Subtracting
the equations and imposing the unit norm of the second pair gives
\begin{equation}
 P_sm_0+T_sn_0=-Q_sR_s~,~
 \hat r_+^2m_0^2+\hat h_-^2n_0^2=X_s^2A_-W_s~.
 \label{sm:eq:spin-spatial}
\end{equation}
Evaluating Eq.~\eqref{sm:eq:UV} at $(a,\ii b,\ii c)$, we find
that $(U_1+V_1,U_1-V_1)$ is
proportional to $((P_sm_0-T_sn_0)/X_s,Q_sR_s)$.
Thus $R_s\ne0$. The common imaginary phase cancels in the
ratio. Substituting $H_\infty=-G'(x_1)^2(U_1^2-V_1^2)$
in Eq.~\eqref{sm:eq:radial-normalization}, we see that
$k_\infty>0$ requires $(U_1+V_1)/(U_1-V_1)>0$. We obtain
\begin{equation}
 y_s=\frac{P_sm_0-T_sn_0}{Q_sR_s}
 =X_s\frac{U_1+V_1}{U_1-V_1}~,~ X_sy_s>0~.
 \label{sm:eq:spin-frame}
\end{equation}
Keeping this sign is essential when we use the squared norm
in Eq.~\eqref{sm:eq:spin-spatial}.

\paragraph{The time equation and regularity at the corner.}
For each solution of Eq.~\eqref{sm:eq:family-spatial}, the time
component of the rod condition, Eq.~\eqref{sm:eq:family-temporal},
determines the allowed values of $\beta$. We ask which of these
can give both positive mass and $C(-3,-1)>0$. To separate the
dependence on $\beta$ from that on the roots we introduce
\begin{equation}
 \lambda_s=\frac{\hat f}{\hat sA_+}~,~B_r=\frac{A_-}{A_+}=1-4\hat s\lambda_s~,~
 t_s=\sqrt{B_r}\,\frac{1+\beta}{1-\beta}~,~
 g_s=\frac{B_r^2-\lambda_s^2}{1-\lambda_s^2}~,~m_s=\frac{2\sqrt{B_r} X_s}{g_s}~.
\end{equation}
We treat $\hat f=0$ and $P_s=0$ separately below. Otherwise
$|1-B_r|<2|\lambda_s|<1+B_r$, $\lambda_s\ne\pm1$ and $g_s\ne0$,
since $Q_sR_s\ne0$. To express the two rod
combinations in Eq.~\eqref{sm:eq:spin-frame} we set
\begin{equation}
 \gamma_s=\frac1{\lambda_s}~,~d_s=\frac{\lambda_s^2-B_r^2}{1-B_r^2}~,~
 v_s=\frac{\lambda_s}{d_sy_s}~,~Z_s=-\frac{m_s}{y_s}~,~
 p_r=\gamma_s^2d_sv_s~,~ q_r=d_sv_s~.
\end{equation}
Thus $g_s=d_s /(d_s-1)$, $p_rq_r=1/y_s^2$ and $Z_s$ has the opposite
sign to $g_s$. The norm in Eq.~\eqref{sm:eq:spin-spatial} becomes
\begin{equation}
 m_s^2=(1-y_s)^2+4y_s\theta_s~,~
 \theta_s=\frac{\hat h_-^2P_s^2}{A_+ W_s}~,~
 0<\theta_s<1~.
 \label{sm:eq:spin-theta}
\end{equation}
Dividing by $y_s^2$ gives the useful spatial inequalities
\begin{equation}
 |Z_s^2-1-p_rq_r|<2\sqrt{p_rq_r}~,~
 \operatorname{sgn}\big[(1+p_r)(1+q_r)-Z_s^2\big]=\operatorname{sgn}p_r~,
 \label{sm:eq:spin-spatial-bounds}
\end{equation}
where we used $|p_r+q_r|\ge2\sqrt{p_rq_r}$. For the time equation we make the two replacements defining
$E_Y,E_d$ in Section~\ref{proposal:family}. Eliminating $m_0,n_0$
with Eqs.~\eqref{sm:eq:spin-spatial} and \eqref{sm:eq:spin-frame}
and writing $\zeta_s=t_s^2/B_r$ gives
\begin{equation}
 X_s(3A_-\zeta_s+A_+)=\sqrt{\zeta_s}
 \left[\frac{2\hat s(\hat s^2 A_+A_-\zeta_s+3\hat f^2)}{P_sT_s}
 -g_sy_s(A_-\zeta_s+3A_+)\right].
 \label{sm:eq:spin-time-intermediate}
\end{equation}
Substituting for $y_s$ and $X_s$ reduces this to
\begin{equation}
 Z_s(3t_s^2+1)=2t_s\big[(1+\gamma_s^2v_s)t_s^2+3(1+v_s)\big]~.
 \label{sm:eq:spin-time}
\end{equation}
At the smooth corner $(-3,-1)$ the metric on the orbit space
must remain positive definite in regular radial coordinates.
By Eq.~\eqref{sm:eq:compact-CJ} this requires $C(-3,-1)>0$.
Up to a strictly positive factor we find
\begin{equation}
 C(-3,-1)\ \propto\
 -\frac{B_r(B_r-1)^2g_s}{8(B_r+1)^2\lambda_s^2m_s}
 [\lambda_s m_s+t_s(1+\lambda_s y_s)][m_st_s+y_s+\lambda_s]~.
 \label{sm:eq:spin-corner-factor}
\end{equation}
Using $m_s=-Z_s y_s$, the condition on the corner becomes
\begin{equation}
 p_r[Z_s-t_s(1+p_r)][1+q_r-t_sZ_s]>0~.
 \label{sm:eq:spin-corner}
\end{equation}
Thus the lens conditions restrict $Z_s$ through
Eqs.~\eqref{sm:eq:spin-spatial-bounds} and \eqref{sm:eq:spin-time}.
Regularity at the corner further requires the two brackets in
Eq.~\eqref{sm:eq:spin-corner} to have the same sign for $p_r>0$
and opposite signs for $p_r<0$.

\paragraph{Excluding the negative-mass solutions.}
We now show that the second possibility forces the ADM mass
to be negative. We first evaluate the combinations $\mathcal H\pm\mathcal K$
in Eq.~\eqref{sm:eq:explicit-family-charges}. With the scale
$\ell$ of Eq.~\eqref{sm:eq:scale-family} we define a length $L_s$ and a dimensionless factor $\Delta_s$,
\begin{equation}
 L_s=\frac{\ell(1-\beta)\sqrt{D_\varpi}\,|1-a|\sqrt{(1+b^2)(1+c^2)}}
 {(1+B_r)\sqrt{A_-W_s}\,s_\varpi^{3/2}}~,~
 \Delta_s=|\gamma_s|(1-d_s)v_s~.
 \label{sm:eq:spin-length}
\end{equation}
The two combinations contribute to $M$ with weights
$(1\pm\beta)^2/2$. Substitution of the direction cosines gives
\begin{align}
 K_+&=(1+\gamma_s^2v_s)(1+v_s)+\gamma_s^2(1-d_s)^2v_s^2-Z_s^2/2~,\notag\\
 K_-&=(1+v_s)^2+(1-d_s)(1-\gamma_s^2d_s)v_s^2-Z_s^2/2~,\notag\\
 \frac{G_5M}{\pi}&=\frac{3L_s^2}{8\Delta_s^2}\mathcal S_s~,~
 \mathcal S_s=t_s^2 K_++K_-~.
 \label{sm:eq:spin-mass}
\end{align}
For the sign of $\mathcal S_s$ it is convenient to divide the two
brackets in Eq.~\eqref{sm:eq:spin-corner} by $Z_s$ and $t_sZ_s$,
respectively. We write
\begin{align}
 \hat A_1&=\frac{t_s(1+\gamma_s^2v_s)}{Z_s}~,~
 \hat B_1=\frac{1+v_s}{t_s Z_s}~,~
 L_1=\frac{t_s\gamma_s^2(d_s-1)v_s}{Z_s}~,~K_1=\frac{(d_s-1)v_s}{t_sZ_s}~,\notag\\
 \hat A_2&=\hat A_1+L_1=\frac{t_s(1+p_r)}{Z_s}~,~
 \hat B_2=\hat B_1+K_1=\frac{1+q_r}{t_sZ_s}~,~
 2\hat A_1+6\hat B_1=3+t_s^{-2}~,
 \label{sm:eq:spin-ratios}
\end{align}
where the last equality is the time equation. The mass has
the sign of
\begin{equation}
 \frac{\mathcal S_s}{Z_s^2}
 =t_s^2(\hat A_1\hat B_1+L_1K_1+\hat B_1^2)+K_1(\hat A_2-t_s^2\hat B_1)
 -\frac{1+t_s^2}{2}~.
 \label{sm:eq:spin-mass-sign}
\end{equation}
Suppose $p_r<0$. Equation~\eqref{sm:eq:spin-corner} requires
$(\hat A_2-1)(\hat B_2-1)>0$, while Eq.~\eqref{sm:eq:spin-spatial-bounds}
implies $\hat A_2\hat B_2<1$. Thus $\hat A_2,\hat B_2<1$. Also
\begin{equation}
 K_1=\frac{q_r}{g_st_sZ_s}>0~,~ L_1=t_s^2\gamma_s^2 K_1>0~,~
 \hat A_2-t_s^2\hat B_1=t_s^2\gamma_s^2 B_r^2K_1>0~.
\end{equation}
Keeping $\hat A_1,\hat B_1,t_s$ fixed, we bound the right hand side of
Eq.~\eqref{sm:eq:spin-mass-sign} from above by first increasing
$L_1$ to $1-\hat A_1$ and then $K_1$ to $1-\hat B_1$. Both steps
strictly increase the expression. Using Eq.~\eqref{sm:eq:spin-ratios}
at these upper values gives
$\mathcal S_s/Z_s^2<-t_s^2(2\hat B_1-1)^2\le0$, contradicting $M>0$.

We now check the two cases omitted in the change of variables.
For $\hat f=0$ we have $g_s=1$, $m_s=2X_s$, $Z_s<0$ and
$(B_r-1)/\lambda_s=-4\hat s$ by continuity. The brackets in
Eq.~\eqref{sm:eq:spin-corner-factor} reduce to $t_s$ and
$y_s(1-t_sZ_s)$, giving $C(-3,-1)<0$.

For $P_s=0$ we have $\lambda_s=-1$, $y_s=d_s=1$ and
$p_r=q_r=-1$. To take the limit before dividing by $Z_s$, we use
\begin{equation}
 y_s-1=\frac{2P_sm_0}{Q_sR_s}~,~
 2P_s=\hat sA_+(1+\lambda_s)~,~
 \frac{Z_s}{d_s-1}=-\frac{2\sqrt{B_r} X_s}{d_sy_s}~.
\end{equation}
These identities cancel the zeros in Eq.~\eqref{sm:eq:spin-ratios}.
Combining the two terms in brackets in
Eq.~\eqref{sm:eq:spin-time-intermediate} before setting
$P_s=0$ gives the same relation between $\hat A_1$ and $\hat B_1$.
In Eq.~\eqref{sm:eq:spin-corner-factor} the factor $g_s/m_s$
cancels the factor $Z_s^2$ from the brackets, so we still require
$(\hat A_2-1)(\hat B_2-1)>0$. Similarly $Z_s^2/\Delta_s^2=4B_rX_s^2$ stays positive.
To extend the spatial bound we vary the roots at fixed $m_0$,
solve Eq.~\eqref{sm:eq:spin-spatial} for $n_0$ and keep the sign
of $X_s$. This gives $\hat A_2\hat B_2\le1$ by continuity. The same mass
inequality therefore excludes this case.

Consequently, a regular lens of positive mass must have $p_r>0$
and, since $p_r=\gamma_s^2q_r$, also $q_r>0$. This restriction
holds on both spatial branches.

\paragraph{Bounding the remaining parameters.}
We use these signs to bound the parameters that enter the ADM
angular momenta. If $Z_s<0$ the two brackets in
Eq.~\eqref{sm:eq:spin-corner} have opposite signs. Hence $Z_s>0$
and $g_s<0$. Using $B_r^2=(\lambda_s^2-d_s)/(1-d_s)$, we find
$0<d_s<1$, $\gamma_s^2d_s<1$ and $v_s>0$.
The inequalities $|1-B_r|<2|\lambda_s|<1+B_r$ give
$|1-2/\gamma_s|<B_r<1/\gamma_s$ for $\gamma_s>0$ and
$2/|\gamma_s|-1<B_r<2/|\gamma_s|+1$ for $\gamma_s<0$.
Substitution in $d_s$ gives
\begin{equation}
 1<\gamma_s<3~,~0<d_s<\frac{3-\gamma_s}{4}
 \quad\text{or}\quad
 -1<\gamma_s<0~,~\frac{3+\gamma_s}{4}<d_s<\frac{3-\gamma_s}{4}~.
 \label{sm:eq:spin-sectors}
\end{equation}

The time and spatial equations now bound the charge parameter.
Writing $u_s=t_s^2$, we have
\begin{equation}
 Z_s=Z_0+Z_1v_s<1+|\gamma_s|d_sv_s~,~
 Z_0=\frac{2t_s(u_s+3)}{3u_s+1}~,~
 Z_1=\frac{2t_s(\gamma_s^2u_s+3)}{3u_s+1}~.
\end{equation}
Here $Z_0$ is nondecreasing in $t_s$ and already exceeds one
at $u_s=1/30$. If $|\gamma_s|\ge1$, $Z_1\ge Z_0$ and
$|\gamma_s|d_s<1$. For $|\gamma_s|<1$ and $u_s\le3$,
$(1-|\gamma_s|)(3-|\gamma_s|u_s)\ge0$ gives $Z_1\ge|\gamma_s|Z_0$.
For $u_s>3$ the arithmetic-geometric mean inequality gives
$Z_1\ge4\sqrt3\,u_s|\gamma_s|/(3u_s+1)>|\gamma_s|$.
Thus $u_s\ge1/30$ would contradict the upper bound on $Z_s$ in
all cases.

To obtain polynomial expressions for the spins, we use the
time equation to eliminate $u_s$. We set
\begin{equation}
 E_s=\frac{t_s}{Z_s}~,~ b_s=E_sv_s~,~a_s=\gamma_s^2b_s~,~
 \eta_s=\frac{Z_s^2-1-\gamma_s^2d_s^2v_s^2}{d_sv_s}
 =2\gamma_s(2\theta_s-1)~.
\end{equation}
Equation~\eqref{sm:eq:spin-time} and the definition of $\eta_s$
give two linear equations for $b_s,u_s$ at fixed $E_s,a_s,\eta_s,d_s$,
\begin{equation}
 6b_s=1-6E_s+[3-2(a_s+E_s)]u_s~,~
 u_s=E_s^2+\omega_s b_s~,~\omega_s=d_s\eta_s E_s+a_sd_s^2~.
 \label{sm:eq:spin-linear}
\end{equation}
In particular $E_s+b_s<(1+3u_s)/6<11/60$. We therefore take
$E_s,\xi_s,\eta_s,d_s$ as our four variables, where
$\xi_s=a_s/(11/60-E_s)$. Solving Eq.~\eqref{sm:eq:spin-linear} gives
\begin{align}
 D_s&=6+[2(a_s+E_s)-3]\omega_s~,~
 N_s=6E_s^2+(1-6E_s)\omega_s~,\notag\\
 H_s&=\frac{(1-6E_s)D_s+[3-2(a_s+E_s)]N_s}{6}~,~
 u_s=\frac{N_s}{D_s}~,~b_s=\frac{H_s}{D_s}~.
 \label{sm:eq:spin-denominator}
\end{align}
Since $0<\xi_s<\gamma_s^2$, $|\eta_s|<2|\gamma_s|$ and
$\gamma_s^2d_s<1$, we have $a_s+E_s<9(11/60)$,
$|\eta_s|d_s<2$ and $a_sd_s^2<11/60$. Thus $D_s>0$. We can therefore
eliminate $u_s,b_s$ using Eq.~\eqref{sm:eq:spin-denominator}
throughout the allowed region without losing any solutions.
Every lens satisfying the hypotheses of
Proposition~\ref{sm:prop:spin-bounds} is now represented by a
point in a bounded region of $(E_s,\xi_s,\eta_s,d_s)$.

\paragraph{The reduced angular momenta.}
We now divide each angular momentum by the appropriate power
of the mass before taking any limit. This removes the length
scale and the factors that may individually vanish at extremality.
In the sums in Eq.~\eqref{sm:eq:explicit-family-charges} we first
form $J_\Phi+J_\Psi$ and $J_\Phi-J_\Psi$. With $U,V$ as in
Section~\ref{sm:sec:explicit-charges}, we have
\begin{align}
 \frac{G_5(J_\Phi\pm J_\Psi)}{-2\pi\ii\ell^3}
 &=(U\pm V)(\mathcal B_J\pm\mathcal C_J)
 -\mathcal Z(\tau_v\mp\tau_u)~,\notag\\
 \tau_v\mp\tau_u
 &=(1\mp\beta^3)(U_Y\pm V_Y)
 \pm3\beta(1\mp\beta)(U_d\pm V_d)~.
\end{align}
By Eq.~\eqref{sm:eq:explicit-BC}, the same two charging weights
multiply $\mathsf P_0\mp\mathsf W_0$ and
$\mathsf P_1\mp\mathsf W_1$ in $\mathcal B_J\pm\mathcal C_J$.
The change from $x_i$ to $\varpi_i$ gives the common factors
$D_\varpi/s_\varpi^3$ for the mass and $D_\varpi^{3/2}/s_\varpi^{9/2}$ for the spins.
The terms due to the shift by $d$ cancel between the angular
and time components. To evaluate the remaining sums we eliminate
$n_0$ and $X_s^2$ using Eq.~\eqref{sm:eq:spin-spatial}. The norm
equation after clearing $W_s$ is linear in $H_0$ at fixed
$X_s,m_0,\hat\mu,\hat\nu$. Indeed, at fixed $m_0,\hat\mu,\hat\nu$,
$\partial X_s^2/\partial H_0=-y_s(Q_sR_s)^2/(A_-W_s^2)\ne0$.
This step requires no choice between the two spatial roots.

To obtain the polynomials we use Eq.~\eqref{sm:eq:spin-time}
to remove $Z_s$, then substitute $t_s^2=N_s/D_s$,
$E_sv_s=H_s/D_s$ and $\gamma_s^2 E_sv_s=(11/60-E_s)\xi_s$.
The common denominator of the two spins after removing $L_s^3$
is proportional to $\Delta_s^3 E_s^3 D_s^3$. Clearing it and
recombining the two sums gives the polynomials $\mathcal P_i$,
\begin{equation}
 \frac{G_5J_i}{\pi}
 =\frac{\sigma_J L_s^3\,\mathcal P_i}{16 \Delta_s^3 E_s^3 D_s^3}~,~
 \mathcal R=E_s^2D_s^2\mathcal S_s~,~
 j_i=\frac{\sigma_J\mathcal P_i}{4\mathcal R^{3/2}}~,~
 i=\Phi,\Psi~.
 \label{sm:eq:spin-polys}
\end{equation}
Here $\sigma_J=\pm1$ is the sign of the common prefactor
for a given solution. In particular $Z_s=2|X_s|\sqrt{B_r}\, \Delta_s$ and $\Delta_s>0$ on
the remaining domain. The last equality follows from
Eq.~\eqref{sm:eq:spin-mass}. Substituting $E_s^2 Z_s^2=u_s$
in the same equation gives the mass polynomial
\begin{align}
 \mathcal R={}&N_s\big[(E_s+a_s)(E_sD_s+H_s)+a_sH_s(1-d_s)^2\big]
 -\tfrac12 N_s(N_s+D_s)\notag\\
 &+(E_sD_s+H_s)^2+(1-d_s)H_s(H_s-a_sd_sD_s)~.
 \label{sm:eq:spin-mass-poly}
\end{align}
In the order $(E_s,\xi_s,\eta_s,d_s)$ the degrees of
$\mathcal P_\Phi,\mathcal P_\Psi,\mathcal R$ are
$(10,7,3,6)$, $(10,6,3,6)$ and $(6,4,2,4)$, respectively.
In \smfile{10} we give their rational coefficients and the
algebraic reduction from Eq.~\eqref{sm:eq:explicit-family-charges},
including the checks that all polynomial divisions are exact.

Since $M>0$, Eq.~\eqref{sm:eq:spin-mass} gives $\mathcal S_s>0$
and hence $\mathcal R>0$. Either ADM angular momentum can therefore
vanish at positive temperature only if its numerator
$\mathcal P_i$ vanishes. To exclude a vanishing spin also in the
extremal limit, we bound each $\mathcal P_i$ from below by a
positive multiple of $\mathcal R^{3/2}$.

\paragraph{Uniform bounds and the extremal limit.}
We compare the three polynomials on a collection of boxes
covering the allowed region. The boxes may include points that
do not represent regular lenses. We first use two consequences
of the lens conditions to narrow the ranges of $\xi_s$ and $\eta_s$.

First, solving Eq.~\eqref{sm:eq:spin-linear} with $a_s=\gamma_s^2 b_s$
gives
\begin{equation}
 b_s=\frac{1-6E_s+(3-2E_s)u_s}{6+2\gamma_s^2u_s}~,~
 0<\xi_s<\frac{90\gamma_s^2}{90+\gamma_s^2}~,~
 \xi_s\ge\frac{\gamma_s^2}{2}\quad\text{if}\quad E_s\le\frac3{20}~.
\end{equation}
Indeed, $b_s$ increases with $u_s$ since
$18-2\gamma_s^2+12E_s(\gamma_s^2-1)>0$ in the two domains in
Eq.~\eqref{sm:eq:spin-sectors}. The two inequalities for $\xi_s$
follow by setting $u_s=1/30$ and $u_s=0$, respectively.

Second, the ordering of the roots restricts $\eta_s$ through
Eq.~\eqref{sm:eq:spin-theta}. At fixed $\hat\mu,\hat\nu$ we have
$\partial\theta_s/\partial H_0=-P_s^2T_s^2/(A_+W_s^2)$.
Using $H_0>2\hat\mu$ we obtain
\begin{equation}
 0<\theta_s<\theta_0(B_r)~,~
 \theta_0(B_r)=\frac{(2\lambda_s-1+B_r)(1+B_r)(1+\lambda_s)^2}
 {4\lambda_s(B_r+\lambda_s)^2}~.
\end{equation}
Since $\theta_0(-B_r)<0$, substitution of $\theta_0(\pm B_r)$
in $2\gamma_s(2\theta_s-1)$ bounds $\eta_s$ between
\begin{equation}
 \eta_{s,\pm}=\frac{\gamma_s^2d_s+3d_s-2
 \pm 2\sqrt{(1-d_s)^3(1-\gamma_s^2d_s)}}{d_s^2}~.
\end{equation}
For $\gamma_s<0$, bounding twice the square root by
$(1-d_s)^2+(1-d_s)(1-\gamma_s^2d_s)$ gives the lower bound below.
For $\gamma_s>1$ we rationalise the upper bound and use
$1-\gamma_s^2d_s\le1-d_s$. We find
\begin{align}
 \gamma_s<0:\quad &\eta_s>\frac{6d_s-d_s^2-4+\gamma_s^2d_s(2-d_s)}{d_s^2}~,\notag\\
 \gamma_s>1:\quad &\eta_s<1+\gamma_s^2-
 \frac{(1-d_s)(\gamma_s^2-1)^2}
 {(\sqrt{1-d_s}+\sqrt{1-\gamma_s^2d_s})^2}
 \le1+\gamma_s^2-\frac{(\gamma_s^2-1)^2}{4}~.
 \label{sm:eq:spin-cover}
\end{align}

We intersect these bounds with $|\eta_s|\le2|\gamma_s|$ and use
Eq.~\eqref{sm:eq:spin-sectors} to bound $d_s$. For $\gamma_s<0$
we subdivide $|\gamma_s|$ and $d_s$ in steps of $1/12$. The lower
bound in Eq.~\eqref{sm:eq:spin-cover} increases with $\gamma_s^2$
and $d_s$ on this domain. For $\gamma_s>1$ we use intervals of
width $1/96$ for $j_\Phi$ and $1/8$ for $j_\Psi$. The upper
bound is largest at $\gamma_s^2=3$. We split the $E_s$ interval
at $3/20$ for $j_\Psi$ and for $j_\Phi$ when $\gamma_s\ge5/2$.
Taking the outer bounds on each interval gives the rational
boxes specified in \smfile{10}.

On each box we map the four intervals affinely to $[0,1]$
and use the four-variable version of
Eq.~\eqref{sm:eq:bernstein-expansion}. For a polynomial of
multidegree $m$ let $a_k^{\rm pow}$ and $b_n^{\rm Ber}$ be its
power and Bernstein coefficients, respectively, with
four-component indices $k,n$. Then
\begin{equation}
 b_n^{\rm Ber}=\sum_{k\le n}a_k^{\rm pow}\prod_{j=1}^4
 \frac{\binom{n_j}{k_j}}{\binom{m_j}{k_j}}~,
\end{equation}
where $k\le n$ holds component by component. For each
$i=\Phi,\Psi$ we raise $\mathcal R$ to the multidegree of
$\mathcal P_i$. Since $\mathcal P_\Phi$ and $\mathcal P_\Psi$
have different multidegrees, the coefficients $\mathcal R_{i,n}$
and the common Bernstein weights $\mathcal B_{i,n}$ depend on $i$.
We define $q_i^{\min}$ by comparing the coefficients on all boxes,
\begin{equation}
 \mathcal P_i=\sum_{n}\mathcal B_{i,n}\mathcal P_{i,n}~,~
 \mathcal R=\sum_{n}\mathcal B_{i,n}\mathcal R_{i,n}~,~
 q_i^{\min}=\min_{\text{boxes},n}
 \frac{\mathcal P_{i,n}^2}{16\mathcal R_{i,n}^3}~.
\end{equation}
We verify with exact rational arithmetic that all the coefficients
are positive and $q_\Phi^{\min}>1/100$, $q_\Psi^{\min}>1/16$ (\smfile{10}).
Since $\mathcal B_{i,n}\ge0$ and $\sum_n\mathcal B_{i,n}=1$, convexity
of $x^{3/2}$ for $x>0$ gives
\begin{equation}
 \mathcal P_i\ge4\sqrt{q_i^{\min}}\sum_{n}
 \mathcal B_{i,n}\mathcal R_{i,n}^{3/2}
 \ge4\sqrt{q_i^{\min}}\left(\sum_{n}\mathcal B_{i,n}
 \mathcal R_{i,n}\right)^{3/2}
 =4\sqrt{q_i^{\min}}\,\mathcal R^{3/2}~.
\end{equation}
Thus $|j_i|\ge\sqrt{q_i^{\min}}$, with a strict margin above each
bound in Eq.~\eqref{sm:eq:spin-bounds}. The common sign in
Eq.~\eqref{sm:eq:spin-polys} gives $J_\Phi J_\Psi>0$.
Since the constants $q_i^{\min}$ are independent of the solution, we
can take the limit directly in the reduced spins whenever the
ADM charges converge with $0<M_{\rm ext}<\infty$. This includes
correlated limits of the parameters and the overall scale. The proof uses only necessary conditions for regularity in the
family~\eqref{sm:eq:family-chart}. The bounds in
Eq.~\eqref{sm:eq:spin-bounds} therefore apply to every regular
member of our general solution. Both ADM angular momenta remain nonzero
in the BPS and non-BPS extremal limits.

\section{Entropy at matched conserved charges}\sectionlabel{proposal:entropy}

Does a lens have higher entropy than the spherical CCLP black hole
at the same $M,Q,J_\Phi,J_\Psi$? In Figure~\letterref{fig:entropy}{2}
of the letter the answer depends on which lens we choose. We first
determine when a CCLP black hole exists at these charges and then
vary the disc potential to locate the local entropy maxima.
To test for a change of preference in
Figure~\letterref{fig:mass-envelope}{3}, we repeat the comparison
as we vary the mass.

\subsection{Comparison with CCLP}
\sectionlabel{sm:sec:entropy-comparison}
To compute the entropy ratios in Figure~\letterref{fig:entropy}{2}
of the letter, we express the CCLP parameters in terms of the
conserved charges in our angular basis. For the ungauged solution
of Ref.~\cite{cclp05} with mass and charge parameters $m,q$ and
rotation parameters $a_{\rm C},b_{\rm C}$, we have
$G_5M=3\pi m/4$, $G_5Q=\sqrt3\pi q/4$ and
\begin{equation}
 G_5J_\Phi=\frac\pi4(2ma_{\rm C}-qb_{\rm C})~,~G_5J_\Psi=\frac\pi4(2mb_{\rm C}-qa_{\rm C}).
\end{equation}
These signs follow from the convention
$A=-\sqrt3q\,\Sigma^{-1}(\dd T-a_{\rm C}\sin^2\theta\,\dd\Phi
-b_{\rm C}\cos^2\theta\,\dd\Psi)$, where
$\Sigma=r^2+a_{\rm C}^2\cos^2\theta+b_{\rm C}^2\sin^2\theta$.
Writing $u_C=m-(a_{\rm C}^2+b_{\rm C}^2)/2$, the outer horizon is at
$x_+=r_+^2=u_C+\sqrt{u_C^2-(a_{\rm C}b_{\rm C}-q)^2}$.
With $D_C=(x_++a_{\rm C}^2)(x_++b_{\rm C}^2)-a_{\rm C}b_{\rm C}q$,
its area and temperature are
\begin{equation}
 A_{H,C}=\frac{2\pi^2D_C}{\sqrt{x_+}}~,~T_{H,C}=\frac{x_+^2-(a_{\rm C}b_{\rm C}-q)^2}{2\pi\sqrt{x_+}D_C}.
\end{equation}
Before comparing entropies we must check that CCLP admits a
horizon at the charges of the lens. For $0<e<1$ the condition
$u_C>|a_{\rm C}b_{\rm C}-q|$ for a non-extremal outer horizon
gives the two spin bounds
\begin{equation}
 |j_\Phi+j_\Psi|<B_+=(1-e/2)\sqrt{1+e}~,~|j_\Phi-j_\Psi|<B_-=(1+e/2)\sqrt{1-e}.
 \label{sm:eq:cclp-spin-domain}
\end{equation}
At fixed $e,\rho$ we set $j_\Phi=\rho j_\Psi$. The first bound
saturated as we increase $|j_\Psi|$ gives the extremal CCLP spin
if the horizon radius and area remain positive. This is the dotted
line in Figure~\letterref{fig:entropy}{2}(a). For the extremal lens
in Eq.~\eqref{sm:eq:nonbps-endpoint-adm}, $|j_\Phi+j_\Psi|>B_+$,
so no CCLP black hole has its charges.

\sectionlabel{sm:app:second-lens-continuation}
At fixed $e,\rho$ the lenses form a two-dimensional family.
Fixing $d$ selects a curve along which we vary $j_\Psi$ by the
method of Section~\ref{sm:app:domain-atlas}. We compare two such
curves, labelled I and II, with curve II obtained by continuing the
second solution of Section~\ref{sm:sec:alternative-regularity}.
We reverse both angular coordinates for the lenses and CCLP to
display positive spins, leaving $\rho$ unchanged.

We denote the values of $d$ on curves I and II by $d_{\rm I}$ and
$d_{\rm II}$. The first two rows below correspond to panels (a) and (b)
of Figure~\letterref{fig:entropy}{2}. The third row is closer to the BPS bound.
Since a curve can turn back in spin, we solve for all roots
bracketed on it at each $(e,\rho,j_\Psi)$. We rescale to a
common $M$ and give the largest entropy found on each curve.
\begin{center}
\small
\setlength{\tabcolsep}{5pt}
\begin{tabular}{@{}crrrrrrr@{}}
\toprule
$e$ & $\rho$ & $j_\Psi$ & $d_{\rm I}$ & $d_{\rm II}$ & $S_{\rm I}/S_C$ & $S_{\rm II}/S_C$ & $S_{\rm II}/S_{\rm I}$\\
\midrule
$0.950000$ & $0.379421$ & $0.531356$ & $-4.684673$ & $-8$ & $4.581380$ & $4.500257$ & $0.982293$\\
$0.980000$ & $0.546223$ & $0.463924$ & $-3.034530$ & $-3.2$ & $3.522240$ & $3.975962$ & $1.128817$\\
$0.992793$ & $0.696796$ & $0.418776$ & $-3-1.5230\times10^{-8}$ & $-3.01$ & $3.335457$ & $3.664223$ & $1.098567$\\
\bottomrule
\end{tabular}
\end{center}
The first row gives the ratios at the marked point on curve I in
Figure~\letterref{fig:entropy}{2}(a). In the other two cases
lens II has larger entropy and overtakes CCLP at a lower spin
than lens I. Solving $S_L/S_C=1$ for $j_\Psi$ on each curve gives
\begin{align}
 e=0.98:~& (j_{\Psi,\rm II},j_{\Psi,\rm I})=(0.457721,\;0.458703),\notag\\
 e\simeq 0.992793:~& (j_{\Psi,\rm II},j_{\Psi,\rm I})=(0.413035,\;0.413804).
 \label{sm:eq:second-lens-crossings}
\end{align}
Between the two crossings we find $S_{\rm I}<S_C<S_{\rm II}$.
For example, in the shaded interval of
Figure~\letterref{fig:entropy}{2}(b), at $j_\Psi\simeq0.457982$,
\begin{equation}
 \frac{S_{\rm I}}{S_C}\simeq 0.970775~,~\frac{S_{\rm II}}{S_C}\simeq 1.01170.
\end{equation}
Thus lens II is preferred to CCLP where a comparison with lens I
alone would favour CCLP. We check the exterior along the sampled
curves and the boundaries, field equations and charges for selected
pairs, including the one at the marked point (see \smfile{11}).

\subsection{Maximising the entropy at fixed conserved charges}
\sectionlabel{sm:app:entropy-optimization}
Can we increase the entropy at the marked point on curve I in
Figure~\letterref{fig:entropy}{2}(a) by allowing $d$ to vary?
At fixed $M$, fixing $Q,J_\Phi,J_\Psi$ imposes three conditions
on the four shape parameters. Wherever these conditions are
independent, the lenses with the same charges form a curve.
We use the first law to locate entropy maxima along it. Since $\Phi_D$ need not vary monotonically along the curve,
we use the arc length $s$ in the $z$ coordinates of
Section~\ref{sm:app:domain-atlas}. Primes denote derivatives
with respect to $s$. In the
reduced variables of Section~\ref{sm:sec:first-law-period},
the first law in Eq.~\lettereq{eq:firstlaw}{10} of the letter
with the disc term of Ref.~\cite{klfirstlaw} gives
\begin{equation}
 \frac{t_H}{4c_A}\,a_H'(s)+
       \widehat{\mathcal Q}_D\,\widehat\Phi_D'(s)=0.
 \label{sm:eq:entropy-restricted-law}
\end{equation}
For $t_H>0$, the entropy is stationary if
$\widehat{\mathcal Q}_D=0$ or $\widehat\Phi_D'=0$.
To determine whether it is a maximum, we differentiate again,
\begin{equation}
 \frac{t_H'a_H'+t_Ha_H''}{4c_A}
 +\widehat{\mathcal Q}_D'\widehat\Phi_D'
 +\widehat{\mathcal Q}_D\widehat\Phi_D''=0.
 \label{sm:eq:entropy-second-law-check}
\end{equation}
At $\widehat{\mathcal Q}_D=0$, a positive product
$\widehat{\mathcal Q}_D'\widehat\Phi_D'$ gives $a_H''<0$.
The other possibility occurs in Section~\ref{sm:app:domain-atlas}.
There the disc potential itself reaches a maximum, so
$\widehat\Phi_D'=0$ and $a_H'=0$ even though
$\widehat{\mathcal Q}_D\ne0$. At this point $a_H''<0$ and
$S_L/S_C\simeq0.781$, so CCLP still has higher entropy.

At each of the three charge choices in
Section~\ref{sm:sec:entropy-comparison} we follow the curve
of fixed charges through lens I. On the portion traced we also
find lens II and a single local maximum. At all three maxima
direct integration gives $\widehat{\mathcal Q}_D=0$ to numerical
accuracy, with $\widehat\Phi_D'\ne0$ and $a_H''<0$.
In particular, at the charges of the marked point in panel (a), $S_L/S_C$
increases from $4.58$ to $4.63$ (Table~\ref{sm:tab:entropy-optima}).
\begin{table}[htbp]
\centering
\small
\setlength{\tabcolsep}{6pt}
\begin{tabular}{c|rrrrrr}
 & $e$ & $|j_\Phi|$ & $|j_\Psi|$ & $a_H$ & $t_H$ & $S_L/S_C$\\\hline
 (i) & $0.950000$ & $0.201607$ & $0.531356$ & $0.145011$ & $0.0443935$ & $4.62553$\\
 (ii) & $0.980000$ & $0.253406$ & $0.463924$ & $0.177514$ & $0.0546221$ & $4.17939$\\
 (iii) & $0.992793$ & $0.291801$ & $0.418776$ & $0.162141$ & $0.0454600$ & $4.41125$
\end{tabular}
\caption{Local entropy maxima with $\Phi_D$ free to vary.
Rows (i), (ii) and (iii) use the charges of the three pairs in
Section~\ref{sm:sec:entropy-comparison}, in order of increasing $e$.}
\label{sm:tab:entropy-optima}
\end{table}

\paragraph{Searching for lenses with higher entropy.}
\sectionlabel{sm:app:global-entropy}
We continue each curve beyond the maximum and search the
other roots of the lens conditions. In rows (ii) and (iii) of
Table~\ref{sm:tab:entropy-optima}, $a_3$ diverges. To continue
past this point we write
\begin{equation}
 a_1=\tan\alpha_1~,~a_2=\ii\tan\alpha_2~,~a_3=\ii\tan\alpha_3~,~D_\alpha=\prod_{i=1}^3\cos\alpha_i~.
 \label{sm:eq:entropy-projective-angles}
\end{equation}
As $\alpha_3$ passes through $\pi/2$, the two outer-axis vectors
reverse together. To keep the angular basis continuous, we
multiply both angular momenta and $\Phi_D$ by
$\operatorname{sgn}D_\alpha$. We use $|\det P|$ for the area
on both spatial roots.
In a common gauge the metric and Maxwell potential approach
the same values from both sides. This suggests that the
divergence is due to the choice of parameters. We have no
exact metric at the pole.

The two spatial rod conditions $E_1=0$ and $E_2=0$ in
Eq.~\eqref{sm:eq:family-spatial} give a quadratic in the product
$bc$ with coefficients $A_q,B_q,C_q$ defined in
Eq.~\eqref{sm:eq:family-dependent-radicals}. Further along each
curve the two roots coincide. To continue through this point
we keep $b,c$ as unknowns and solve both spatial conditions
together with the temporal rod condition $E_T=0$ in
Eq.~\eqref{sm:eq:family-temporal} and the three conditions fixing
$e,j_\Phi,j_\Psi$. These last three conditions equate the first
three ratios in Eq.~\eqref{sm:eq:inverse-reduced} to their
prescribed values as in Eq.~\eqref{sm:eq:inverse-system}.
We use the seven variables
\begin{equation}
 \left(\log\frac{h+1}{2-h},\,
 \log\frac{Y+1}{h-Y},\,
 \log(-3-d),\,
 \alpha_1,\alpha_2,\alpha_3,\operatorname{arctanh}\beta\right).
 \label{sm:eq:entropy-seven-controls}
\end{equation}
We take a step along the common tangent and correct the
parameters to satisfy all six equations. At each merger
$\det[\partial(E_1,E_2)/\partial(b,c)]$ vanishes, but the
full Jacobian retains numerical rank six. This gives numerical
evidence that both roots belong to the same curve in each case. We search both spatial roots, the available real temporal roots
and both simultaneous angular orientations. The additional
solutions found near $Y=-1$, $h=2$, $d=-3$ or at large negative
$d$ have smaller areas. We check the exterior along the curves
and the boundaries and field equations at selected points,
including the maxima, where we also check the thermodynamic
relations (see \smfile{11}). No lens passing these tests exceeds
the corresponding maximum in Table~\ref{sm:tab:entropy-optima}.

\subsection{Microcanonical phase transition}
\sectionlabel{sm:sec:extremal-entropy-sm}
If a lens and CCLP have equal entropies, a second lens at the
same charges may still have higher entropy than both. We first
show how this occurs for the charges of an extremal lens.
To locate the transition in Figure~\letterref{fig:mass-envelope}{3}
of the letter we then vary $M$ at fixed $Q,J_\Phi,J_\Psi$ and
compare CCLP with the largest lens entropy we find at each mass.

\begin{figure}[!tp]
\centering
\includegraphics[width=.94\textwidth]{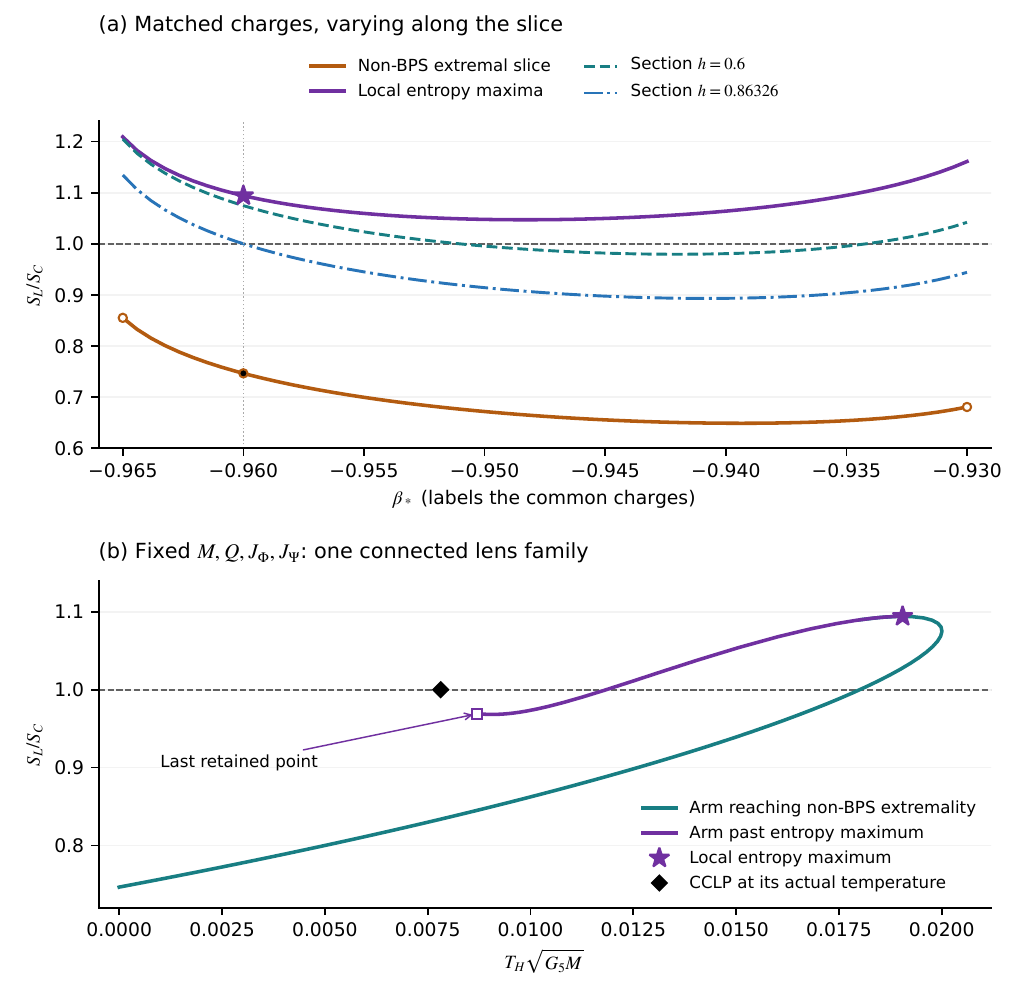}
\caption{Lens entropy in units of the CCLP entropy at the same
$M,Q,J_\Phi,J_\Psi$. (a) At each $\beta_*$
the extremal lens (orange) fixes the charges of the lenses at
$h=0.6$ and $h\simeq0.86326$ and of the local entropy maximum
(purple). Circles mark the three direct checks of the extremal
fields. (b) We hold all four charges fixed at their values for
$\beta_*=-0.96$. Starting at the extremal lens, the temperature
first rises and then falls along the teal curve. The star marks
the entropy maximum and the purple curve continues to the last
computed solution (open square). The diamond marks CCLP at its
temperature. At both crossings of the dashed line the lens
at the star has higher entropy.}
\label{sm:fig:extended-entropy}
\end{figure}

\paragraph{Extremal and non-extremal lenses at the same charges.}
To choose charges for which all three solutions exist, we take
the $\sigma=+1$ extremal branch of
Section~\ref{sm:sec:nonbps-extremal} with $(Y,d)=(0.25,-3.05)$.
In Figure~\ref{sm:fig:extended-entropy}(a) we vary $\beta_*$
from $-0.965$ to $-0.930$. At each $\beta_*$ the leading temporal
equation fixes $a_1$ linearly and the spatial quadratic gives
the remaining parameters. The finite terms of the metric and
gauge polynomials as $h\to2$ determine the extremal fields.

Each extremal lens fixes $e,j_\Phi,j_\Psi$ for the comparison.
For CCLP we set $m=1$, $q=e$ and invert the angular momentum
relations of Section~\ref{sm:sec:entropy-comparison},
\begin{equation}
 a_{\rm C}+b_{\rm C}=\frac{2\sqrt2(j_\Phi+j_\Psi)}{2-e}~,~a_{\rm C}-b_{\rm C}=\frac{2\sqrt2(j_\Phi-j_\Psi)}{2+e}.
\end{equation}
We solve for non-extremal lenses with these reduced charges
and rescale all solutions to $G_5M=1$. The extremal lens has
lower entropy than CCLP at every sampled point. Allowing
$\Phi_D$ to vary, we find a non-extremal local maximum with
$a_H''<0$ and $1.04701\leq S_L/S_C\leq1.20897$.
Thus a non-extremal lens has higher entropy than both competitors
at each of these charge choices.

\sectionlabel{sm:sec:fixed-charge-cooling}
In Figure~\ref{sm:fig:extended-entropy}(b) we fix the four charges to those of the extremal
lens at $\beta_*=-0.96$. Its mass defines $M_0$, with $G_5M_0=1$.
These charges differ from those at the marked point in
Figure~\letterref{fig:entropy}{2}(a) of the letter.
In reduced variables they are
\begin{equation}
 e\simeq 0.999040~,~j_\Phi\simeq 0.332963~,~j_\Psi\simeq 0.372473.
 \label{sm:eq:cooling-charges}
\end{equation}
For each $h=x_2$ we solve for $Y,d,a_1$ by matching
$e,j_\Phi,j_\Psi$ to the values computed for the extremal lens
at $\beta_*=-0.96$. We round these values only for display in
Eq.~\eqref{sm:eq:cooling-charges}. The spatial rod conditions
in Eq.~\eqref{sm:eq:family-spatial} determine $a_2=\ii b$ and
$a_3=\ii c$, and the temporal condition in
Eq.~\eqref{sm:eq:family-temporal} determines $\beta$. We
rescale to keep $M=M_0$. The CCLP black hole is therefore
the same along the curve, with $a_{H,C}\simeq0.113106$ and
$T_{H,C}\sqrt{G_5M_0}\simeq0.00781762$.

At extremality ($h=2$) we find $S_L/S_C\simeq0.746620$.
As we decrease $h$, the entropy first equals that of CCLP at
$h\simeq0.863260$, where $t_H\simeq0.0180076$. The temperature
reaches its maximum at $h\simeq0.596657$. The entropy continues
to increase, reaching the local maximum marked by the star at
\begin{equation}
 h_*\simeq 0.458463~,~\frac{S_{L*}}{S_C}\simeq 1.09411~,~t_{H*}\simeq 0.0190478.
\end{equation}
Continuing past the maximum as in
Section~\ref{sm:app:global-entropy}, we find a second lens
with the same entropy as CCLP at
\begin{equation}
 h\simeq 0.00189913~,~t_H\simeq 0.0118441.
\end{equation}
The two crossings occur at the same four conserved charges.
At both, the lens marked by the star is available and has
higher entropy. Neither crossing changes the preferred solution.
The continuation ends near $d=-3$. We check the exterior along the sampled curves and the
first law at the first crossing. We test the boundary and
field equations directly at both crossings and for the
extremal lenses and local maxima at the ends of the
$\beta_*$ interval and at $\beta_*=-0.96$ (see \smfile{12}).
\FloatBarrier

\paragraph{Varying the mass.}
For Figure~\letterref{fig:mass-envelope}{3} of the letter
we now vary $M$ while holding fixed the electric charge and
angular momenta of the extremal lens in panel (b),
\begin{equation}
 (G_5Q,G_5J_\Phi,G_5J_\Psi)\simeq(0.576796,0.204510,0.228777).
\end{equation}
At each mass we therefore set $e=e_0M_0/M$ and
$j_i=j_{i0}(M_0/M)^{3/2}$, with $e_0,j_{i0}$ the unrounded
values in Eq.~\eqref{sm:eq:cooling-charges}. We find the
local entropy maxima as in Section~\ref{sm:app:entropy-optimization}.
Since $M$ varies, we restore the mass dependence of the entropy
using $c_A$ from Eq.~\eqref{proposal:eq:reduced},
\begin{equation}
 G_5S=\frac{(G_5M)^{3/2}}{4c_A}\,a_H.
\end{equation}
In Figure~\letterref{fig:mass-envelope}{3} we use the fixed temperature unit $1/\sqrt{G_5M_0}$.
The larger of the two lens maxima found crosses CCLP at
\begin{equation}
 G_5M_c\simeq1.0002394.
 \label{sm:eq:mass-envelope-crossing}
\end{equation}
This lens has higher entropy just below $M_c$ and CCLP just
above it. The second maximum stays below CCLP throughout its
computed range. The lower mass bound for a CCLP horizon at
these charges is $G_5M\simeq0.999734$. We denote the entropy at the larger lens maximum by $S_L^*(M)$.
At the crossing, in units of $\sqrt{G_5M_0}$, the slopes are
\begin{equation}
 \left.\frac{\partial S_L^*}{\partial M}\right|_{Q,J_i}
 \simeq50.95~,~\left.\frac{\partial S_C}{\partial M}\right|_{Q,J_i}
 \simeq100.56,
 \label{sm:eq:mass-envelope-slopes}
\end{equation}
corresponding to $T_H\sqrt{G_5M_0}\simeq0.019628$ for the lens
and $T_{H,C}\sqrt{G_5M_0}\simeq0.0099442$ for CCLP.
At the lens maximum $a_H''\simeq-0.035759$ and
$\dd\Phi_D/\dd s\ne0$. Direct integration of
Eq.~\eqref{sm:eq:disc-conjugate} gives $\mathcal Q_D=0$ to
numerical accuracy. The first law therefore predicts
$(\partial S_L^*/\partial M)_{Q,J_i}=1/T_H$, in agreement
with the slope computed by varying $M$.

The highest entropy among these branches is continuous at $M_c$,
but its mass derivative jumps. This supports a first-order
microcanonical transition provided no other solution has higher
entropy there.

We check the exterior along the mass curves and independently
test the boundaries, field equations and thermodynamics at
$M_0$ and $M_c$. At sampled masses spanning
$1\leq G_5M\leq1.001$ we search both spatial roots, the available
real temporal roots and both simultaneous angular orientations.
At $M_c$ and $G_5M=1.0004$ the search covers
$-0.9999\leq h\leq1.999$ (see \smfile{13}). We find no regular
candidate with higher entropy at the crossing. 

\FloatBarrier

\section{Vacuum, collapse and complex limits}\sectionlabel{proposal:limits}

In this appendix, we first ask whether a regular black lens survives in the vacuum limit when the Maxwell
field vanishes, and whether the charged solution we found here can also solve
Einstein-Maxwell theory. We then also let the disc shrink and test
whether the lens can approach a non-extremal spherical black hole therefore connecting to the CCLP black hole.
Finally we continue the fields to complex values to reach a
supersymmetric solution with finite thermal period, thereby constructing a putative saddle for the gravitational path integral.

\subsection{The vacuum limit and its regularity obstruction}
\sectionlabel{sm:app:vacuum-limit}

For a vacuum limit we require $F\to0$ throughout the exterior.
To retain a black lens, the limiting metric must be smooth and
asymptotically flat, the horizon area finite and nonzero, and
the finite axis rod and angular periods preserved. We first
impose the lens conditions on the explicit vacuum solutions and
then examine how far the resulting obstruction extends.

\paragraph{Removing the Maxwell field.}
Setting $\beta=0$ alone leaves $A_t=\sqrt3 K/H$ and generically
nonzero angular components of $A$. To remove the entire field
we consider two specializations,
\begin{equation}
 y_1=y_2=y_3=d=x_k~,~\beta=0~,~k=0,3.
 \label{sm:eq:vacuum-faces}
\end{equation}
The first, $d=x_0=-3$, lies at the boundary of the reference
family $d<-3$. The second has $d=x_3=2$. Before setting $d=x_k$
we cancel the apparent singularities in the contractions.
For distinct indices $i,j,l$ with remaining index $m$,
\begin{equation}
 \frac{G(d)}{q_{ij}(d)q_{jl}(d)q_{li}(d)}=d-x_m.
 \label{sm:eq:vacuum-cancellation}
\end{equation}
The resulting expressions are finite away from metric
singularities. In the notation of
Section~\ref{sm:app:compact-stationary}, each term in $K_{0i}$
and $\Omega^{i0}_\phi$ contains $q_{rs}(d)q_{mn}(d)$, where
$mn$ is the pair of root labels left after choosing $rs$.
For example, $01$ is paired with $23$. Since the two pairs
contain all four labels, one factor vanishes at $d=x_k$.
Also $\sqrt{G(d)}\,\partial_{y_i}H_{i0}\to0$, so
$\Omega^{i0}_\psi=0$. Hence $A=0$ locally and $F=0$ for
$\beta=0$ with either $d=x_0$ or $d=x_3$.

\paragraph{Imposing the lens conditions.}
We take the $x_i$ distinct and $Y\ne x_i$. To use the same
linear combinations in the spatial and temporal equations we set
\begin{equation}
 w_i=\frac{t_i}{Y-x_i}.
\end{equation}
We write $F_U(t),F_V(t)$ for the two combinations in
Eq.~\eqref{sm:eq:spatial} and $F_V(w)$ for the second with
$t_i$ replaced by $w_i$. At $\beta=0$, removing the nonzero
factor $R_0$ from the time equation gives
$F_U(t)=F_V(t)=F_V(w)=0$. For $d=x_0$ we have $t_0=w_0=0$.
To solve the remaining equations we form
\begin{align}
 A_*&=t_1w_2-t_2w_1~,~B_*=t_1w_3-t_3w_1~,~
 D_*=t_2(A_*-3B_*)+t_3(3A_*-B_*).
\end{align}
With $a=a_1$ we first solve linearly for $a_2,a_3,a_2a_3$.
Requiring the last expression to equal the product of the
first two gives the quadratic below,
\begin{align}
 a_2&=\frac{t_1[(2a+1)B_*-A_*]}{aD_*}~,~a_3=-\frac{t_1[(2a+1)A_*-B_*]}{aD_*},\notag\\
 0&=-t_1^2[(2a+1)B_*-A_*][(2a+1)A_*-B_*]\notag\\
 &\hspace{5mm}-aD_*\{a(t_2-t_3)(A_*+B_*)
                   +2(t_2+t_3)(A_*-B_*)\}.
 \label{sm:eq:vacuum-quadratic}
\end{align}
This elimination assumes $aD_*\ne0$ and $a\ne-1$ and leaves
the exceptional cases open. We proceed in the same way for
$d=x_3$. At the reference values $x=(-3,-1,1/4,2)$ and $Y=1/10$ the
two roots for $d=x_0$ give the following soliton parameters
and radial normalization $k_\infty$ at infinity.
\begin{center}
\begin{tabular}{rrrr}
\toprule
$a_1$ & $a_2/i$ & $a_3/i$ & $k_\infty$\\
\midrule
$2.90015$ & $0.350049$ & $0.742571$ & $6.76993$\\
$-0.176073$ & $-2.09723$ & $-1.70471$ & $-22.8793$\\
\bottomrule
\end{tabular}
\end{center}
For the chosen square roots the normalized rods are real with
$C_0=-1$. The vacuum expression for the radial normalization is
\begin{equation}
 k_\infty=4C_0G'(x_1)(U_1^2-V_1^2)~~.
 \label{sm:eq:vacuum-radial}
\end{equation}
The second root has $k_\infty<0$ and therefore fails the
asymptotic flatness condition. For the first root we evaluate
the angular metric at the exterior point $(u,v)=(-2,-7/8)$
in the canonical frame and find
\begin{align}
 g_{\Psi\Psi}&\simeq -0.381732~,~
 \det g_{\mathrm{ang}}\simeq -0.574833~,~g^{TT}\simeq 0.146152.
 \label{sm:eq:vacuum-ctc-witness}
\end{align}
The $2\pi$-periodic orbit of $m_\Psi$ is timelike there.
This sign persists under any positive rescaling and, by
continuity, excludes a causal family approaching this solution
in a regular canonical frame. At $d=x_3$ the two roots have
$a_1\simeq-293.084,-0.148694$. Both give $k_\infty<0$ with
the real-rod choice $C_0=1$.

We also solve both vacuum quadratics at sampled values of
$-0.99\leq h\leq1.99$ and $0.001\leq(Y+1)/(h+1)\leq0.999$
with $x=(-3,-1,h,2)$. Every candidate fails positivity of
$k_\infty$, the orbit-space metric or the angular metric.
We encounter no exceptional elimination case. As an independent
check, we hold the soliton parameters of each reference vacuum
solution fixed and take $d\to x_k$ at $\beta=0$ in the general
fields. At $(u,v)=(-2,-7/8)$ we recover the vacuum metric and
$A=0$ (see \smfile{14}). This checks the limiting fields at that
point. We have not imposed the lens conditions at intermediate
values of $d$, so this calculation does not establish a family
of balanced lenses approaching the vacuum solution.

\paragraph{Scope of the vacuum obstruction.}
The calculation above leaves open the possibility of numerically scanning for other parameter choices, the existence of exceptional
roots to the equations and correlated limits in which roots coalesce or parameters
diverge. To address these possibilities it is useful to compare
with arguments that start from the rod structure alone.

The horizontal line in Figure~\letterref{fig:rods}{1} of the letter
is the boundary of the two-dimensional orbit space, the Weyl
axis $\varrho=0$. Reading the figure from right to left gives
$L_u,H,L_0,L_v$. By Eq.~\eqref{sm:eq:lattice} this is the $n=2$
case of the rod sequence $(0,1),H,(n,1),(1,0)$ in
Ref.~\cite{lt21}. We consider asymptotically flat, stationary,
biaxisymmetric vacuum solutions with $n\geq2$, one connected
horizon and one finite axis rod, under the global exterior
assumptions of Ref.~\cite{ltmoduli}.

For a nondegenerate horizon, the vacuum equations and regularity
of the rods constrain the two angular momenta, the horizon angular
velocities, the rod lengths and the differences of the Ernst
potentials between the ends of the finite axis. In the arXiv
version of Ref.~\cite{lt21}, Eqs.~(26) to (28) relate these
quantities and Eq.~(37) imposes balance at the outer corner.
The rod lengths must be positive and the induced metric on each
axis must be Lorentzian, which fixes the signs of the residues
in Eq.~(19) of that reference. These conditions exclude two
singly spinning cases analytically. For general spins
Ref.~\cite{lt21} gives numerical evidence for the obstruction.

The algebraic argument of Ref.~\cite{irsi26} covers both angular
momenta without restricting their signs. Its elimination identity
(I) and positivity identity (II) leave only one branch, on which
the second angular momentum equation cannot hold. In \smfile{14}
we verify these identities and the contradiction on the remaining
branch. We also reconstruct the axis data using
Ref.~\cite{ltmoduli} and check that the residues at the rod
endpoints give the sign and balance conditions used in
Ref.~\cite{irsi26}.

Does the obstruction persist at extremality? The horizon rod
shrinks to a point on the Weyl axis even when its area remains
finite. We must therefore match the fields on the semi-infinite
axis $L_u$ and the disc axis $L_0$ across the missing horizon
point. In vacuum the rotational twist potentials $\chi_i$ are
constant on each axis. With the orientation of Ref.~\cite{lt21}
and the Komar normalization of Eq.~\eqref{sm:eq:komar-def},
\[
 \dd\chi_i=\star(m_\Phi^\flat\wedge m_\Psi^\flat\wedge\dd m_i^\flat)~,~
 \Delta\chi_i=\chi_i|_{L_0}-\chi_i|_{L_u}=\frac{4G_5J_i}{\pi}~,~
 i=\Phi,\Psi~.
\]
Indeed, integrating over the two angular orbits in the vacuum
Komar integral leaves $(2\pi)^2$ times the difference of the
twist potentials (see also Eqs.~(6) and (23) of Ref.~\cite{lt21}).

We put the horizon point at the origin and integrate the
auxiliary linear system of Eq.~(61) of the arXiv version of
Ref.~\cite{ltmoduli} along a semicircle of radius $r$ from
$L_u$ to $L_0$. At fixed $k\ne0$ we take the branch of the
spectral parameter $\mu$ in Eq.~(60) of that reference for
which $\mu\to2k$ as $r\to0$. In a corotating
basis with time first, the matrix that maps the solution on
$L_u$ to that on $L_0$ then tends to $I+N/(2k)$, where
$N_{i0}=\Delta\chi_i$ and all other entries of $N$ vanish.
This step requires uniform control of the near-horizon expansion
and its first derivatives up to both poles so that the integrated
error is $O(r)$.

We assume that the asymptotically flat reconstruction in
Eqs.~(113) and (119) to (124) of Ref.~\cite{ltmoduli} applies
on the open axes. At the horizon end of the disc, the determinant
of the metric on the two nonvanishing Killing directions now
vanishes quadratically in the Weyl distance from the horizon
point. Its negative reciprocal therefore has a double pole with
positive leading coefficient. This coefficient replaces the
simple residue in the sign argument. With this replacement the
balance and angular momentum equations again give a contradiction
(see \smfile{14}).

The obstruction thus applies even if the parameters of our
solution diverge in the vacuum limit. For an extremal horizon
the conclusion requires the matching and reconstruction
assumptions above, a regular globally hyperbolic exterior,
finite positive mass and horizon area, and the same primitive
rod vectors with one finite axis rod. Additional axis rods,
allowed in the conjecture of the letter above, lie outside this argument.

For $L(5,2)$ we test the necessary vacuum boundary equations
of Ref.~\cite{ltmoduli} for stationary, biaxisymmetric,
asymptotically flat solutions with one nondegenerate horizon.
We examine five minimal five-rod configurations and selected
six- and seven-rod configurations with extra exterior cycles.
Continuation and direct
searches impose positive rod lengths, conical balance, spectral
symmetry and the necessary signature conditions at the rod ends.
All balanced roots we find fail a signature test. We have not scanned the entire parameter space and additional rod structures (see \smfile{14}). These results suggest that if black lenses exist in vacuum gravity, their construction will be of a different type than the one we use in this paper.

\paragraph{Removing the Chern-Simons coupling.}
Can we retain the Maxwell field and solve Einstein-Maxwell
theory with the same metric? Removing the coupling leaves
the Einstein equation unchanged and requires $\dd\star F=0$.
By the Maxwell equation following Eq.~\lettereq{eq:action}{1}
of the letter the fields satisfy both theories precisely when
$F\wedge F=0$. For $A=A_A(u,v)\dd X^A$ this requires
\begin{equation*}
 (\partial_u A_A)(\partial_v A_B)
 -(\partial_v A_A)(\partial_u A_B)=0
 \quad\hbox{for every }A<B.
\end{equation*}
For the exact reference lens, reversing the sign of the
Chern-Simons term leaves a nonzero residual in all three
Killing components of the Maxwell equation (see \smfile{3}).
Since the original equations hold, $F\wedge F\ne0$ and the
reference lens cannot solve Einstein-Maxwell theory. Whether
a regular limit with $F\ne0$ and $F\wedge F=0$ exists remains
open. Our various numerical scans suggest that this is not possible.

\subsection{Disc collapse and the obstruction to a non-extremal CCLP limit}
\sectionlabel{sm:app:balanced-collapse}

Shrinking the finite axis rod would change the horizon topology
from $L(2,1)$ to $S^3$. Before imposing the lens conditions,
a three-parameter charged rotating subfamily of the parent
solution admits a CCLP limit (see \smfile{15}). We ask whether this
limit survives when $L_0=2L_v+L_u$, including its time component,
holds at every finite separation.

To identify the roots that must coalesce, we compare the Weyl
lengths of the disc and horizon rods. For $x=(-3,-1,h,2)$ we use
\begin{equation}
 \varrho_{\rm W}=|\det P|\frac{\sqrt{-G(u)G(v)}}{(u-v)^2}~,~
 \frac{z_{\rm W}}{|\det P|}=\frac{G(v)}{(u-v)^2}+\frac{G'(v)}{2(u-v)}+\frac{G''(v)}{12}.
 \label{sm:eq:collapse-weyl}
\end{equation}
These coordinates satisfy the harmonic-conjugate identities.
Differences of $z_{\rm W}$ at the three finite corners give
\begin{align}
 \ell_D&=\frac52|\det P|(h+1)~,~\ell_H=|\det P|(2-h)=\frac{\kappa_H A_H}{4\pi^2}~,~
 \frac{\ell_D}{\ell_H}=\frac{5(h+1)}{2(2-h)}.
 \label{sm:eq:collapse-rod-lengths}
\end{align}
A non-extremal endpoint of finite positive area has $\ell_H>0$.
Thus $\ell_D\to0$ requires $h\to-1$ independently of the scale.
Since $-1<Y<h$, $Y$ must approach $-1$ as well.
To keep track of their relative separation we set
\begin{equation}
 \epsilon=h+1~,~Y=-1+\epsilon y~,~\epsilon\to0^+~,~0<y<1.
 \label{sm:eq:collapse-generic-path}
\end{equation}
First suppose $y$ has a limit in $(0,1)$, $d$ has a finite
limit below $-3$, and the real parameters $a,b,c$ of
Eq.~\eqref{sm:eq:family-chart} have finite limits with
$|\beta|<1$ in the limit. Writing $r_*=\sqrt{(1-y)/y}$, we find
\begin{equation}
 (\widehat t_0,\widehat t_1,\widehat t_2,\widehat t_3)
 =\frac{(-1-d)^{3/2}\sqrt y}{6\sqrt\epsilon}
       (0,-1,-r_*,0)+o(\epsilon^{-1/2}).
\end{equation}
After removal of the common factor, the two leading spatial equations are
\begin{align}
 \mathcal F&=-1-ar_*b+(a+2)r_*c-(1+2a)bc=0~,~
 \mathcal G=(a+2)+(1+2a)r_*b-r_*c+abc=0.
 \label{sm:eq:collapse-leading-spatial}
\end{align}
To determine the sign of $k_\infty$ we need two combinations
$U_*,V_*$ entering the asymptotic metric and the coefficients
$\mathcal F_Y,\mathcal G_Y$ entering the time equation,
\begin{align}
 U_*&=1+abr_*~,~V_*=c(r_*-ab)~,~
 \mathcal F_Y=ab-(a+2)c~,~\mathcal G_Y=c-(1+2a)b.
 \label{sm:eq:collapse-leading-data}
\end{align}
Recall that $E_Y$ and $E_d$ are obtained from the spatial
rod conditions $E$ in Eq.~\eqref{sm:eq:family-spatial} by
replacing each $\widehat t_i$ in Eq.~\eqref{sm:eq:family-coefficients}
by $(R_0/R_d)\widehat t_i/(Y-x_i)$ and $\widehat t_i/(d-x_i)$,
respectively. The leading term of $E_Y$ is of order
$\epsilon^{-1/2}$ and proportional to $(\mathcal F_Y,\mathcal G_Y)$.
The term of this order in $E_d$ vanishes by
Eq.~\eqref{sm:eq:collapse-leading-spatial}. The temporal rod
condition~\eqref{sm:eq:family-temporal} therefore reduces to
\begin{equation}
 \beta^3\mathcal F_Y-\mathcal G_Y=0.
 \label{sm:eq:collapse-leading-time}
\end{equation}
Exact polynomial reduction by \eqref{sm:eq:collapse-leading-spatial} gives
\begin{equation}
 \mathcal F_Y U_*+\mathcal G_Y V_*=0.
\end{equation}
If $\mathcal F_Y\ne0$, temporal balance therefore implies
\begin{equation}
 U_*+\beta^3V_*=0~,~U_*^2-V_*^2=(\beta^6-1)V_*^2.
 \label{sm:eq:collapse-sign-obstruction}
\end{equation}
For $V_*\ne0$ and $|\beta|<1$ the last expression is negative.
However, expanding the radial normalization gives
\begin{equation}
 k_\infty\longrightarrow
 \frac23(1-\beta^2)(-1-d)^3y\,(U_*^2-V_*^2),
 \label{sm:eq:collapse-radial-obstruction}
\end{equation}
whose prefactor is positive. Under these assumptions the limit
of $k_\infty$ is strictly negative. Thus $k_\infty<0$ for all
sufficiently small positive $\epsilon=h+1$, so the solution
already fails to be asymptotically flat while the disc still
has nonzero length.

\paragraph{Correlated limits.}
The sign argument above leaves open $y\to0,1$, $d\to-3,-\infty$,
divergent soliton parameters and $|\beta|\to1$. It also requires
$\mathcal F_Y V_*\ne0$ and a nondegenerate leading angular frame.
We therefore test correlated approaches to these boundaries at
fixed mass. We include both spatial roots and all real temporal
roots, soliton parameters approaching unit magnitude or diverging,
both limits of $d$ and power laws for $y$ or $1-y$, including
linear scaling with $\epsilon$. For example, consider the path
\begin{equation}
 h=-1+\epsilon~,~Y=h-\epsilon^3~,~d=-3-\epsilon^2~,~a_1=\frac1{10},
 \label{sm:eq:collapse-refined-path}
\end{equation}
where we solve Eqs.~\eqref{sm:eq:family-spatial} and
\eqref{sm:eq:family-temporal} for $a_2=\ii b$, $a_3=\ii c$ and $\beta$.
We find $t_H/\sqrt\epsilon\simeq0.03963$ and
$a_H/\sqrt\epsilon\simeq0.5960$. Both temperature and area
therefore appear to vanish as $\sqrt\epsilon$ at fixed mass.
By Eq.~\eqref{sm:eq:collapse-rod-lengths} the horizon rod then
shrinks along with the disc. At finite separation a CCLP black hole exists at the same charges.
The ratios of its area and temperature to those of the lens
approach one, while its horizon radius and the margins in both
spin inequalities tend to zero. The data thus suggest a
zero-area extremal limit. The refined paths pass exterior
positivity and causality tests, with independent charge and
surface-gravity checks along each path (see \smfile{15}). We find no regular non-extremal CCLP limit with finite, nonzero
horizon area along any of the correlated paths tested. On all
four paths examined in detail, both the area and the temperature
appear to vanish at fixed mass. We have not determined the
limiting metric or excluded other correlated limits.

\subsection{Non-supersymmetric deformations of complex black lens saddles}
\sectionlabel{sm:sec:complex-saddle}
Recent studies of the gravitational path integral for the
supersymmetric index have constructed complex supersymmetric
black lens saddles at finite thermal period~\cite{crt25,beim25}.
Their extremal limit reproduces the real BPS black lens~\cite{crt25}.
Here we ask whether such saddles can themselves be obtained as
supersymmetric limits of non-extremal, non-supersymmetric black
lenses. We show that this is indeed possible by analytically
continuing our family of solutions to complex values of the
parameters.

The index weights bosonic and fermionic states with opposite signs.
In the gravitational path integral a translation around the
Euclidean time circle accompanied by rotations in the two
angular planes implements this relative sign~\cite{crt25}. Suitable
rotations preserve a supercharge even at finite period
$\beta_T$, distinct from the charging parameter $\beta$.
We first construct a family of complex non-extremal lenses and
identify its supersymmetric limit by matching the full metric and
Maxwell potential to a three-centre solution of Ref.~\cite{crt25}.
We then distinguish this finite-period limit from the limit in
which the real BPS lens is recovered and check smoothness of the
complex solutions.

\paragraph{Solving the lens conditions near the complex limit.}
Equation~\eqref{sm:eq:lens-bps-gap} suggests taking $\beta\to-1$
to reach the supersymmetric branch with positive electric charge.
In Section~\ref{sm:sec:lens-bps} we also took $x_2\to x_3$, so
the horizon rod shrank to a point. Here we want a finite thermal
period. We keep the ends of the horizon rod apart and choose
$x=(-3,-1,53/29,2)$, $Y=1$ and $d=-4$ as an explicit example.
We choose the branches of the radicals $\zeta_i$ in
Eq.~\eqref{sm:eq:seed-radical-relations} so that
\begin{equation}
 (\zeta_0,\zeta_1,\zeta_2,\zeta_3)
 =(2\ii,\ii\sqrt6,-26\sqrt6/29,-\sqrt6).
\end{equation}
We continue the fields of Section~\ref{sm:app:compact-stationary}
by allowing $a_1,a_2,a_3$ and $\beta$ to take complex values on
this choice of square roots. The field equations continue to hold
by analyticity. The signs $(a_1,a_2,a_3)=(-1,-1,1)$
give $U_0=V_0=-U_1=-V_1$ in Eq.~\eqref{sm:eq:UV}. They therefore
solve both spatial conditions \eqref{sm:eq:spatial} for any $t_i$.
However, the determinant $U_1^2-V_1^2$ of the angular components
of the two outer rods also vanishes. We must determine how fast
the parameters approach these values to obtain a finite metric
in the canonical coordinates. We introduce a small complex parameter $\varepsilon$ and write
$b,c,w$ for functions of $\varepsilon^2$ in the parametrization
\begin{align}
 a_1&=\frac{\varepsilon-1}{\varepsilon+1}~,~a_2=\frac{b\varepsilon-1}{b\varepsilon+1}~,~a_3=\frac{1-c\varepsilon}{1+c\varepsilon},\notag\\
 \beta&=\frac{w\varepsilon-1}{w\varepsilon+1}~,~C_0=\frac{1}{G(d)\varepsilon^2}.
 \label{sm:eq:complex-chart}
\end{align}
Here $b,c$ replace the real parameters of
Eq.~\eqref{sm:eq:family-chart}. The polynomial $C$ in
Eq.~\eqref{sm:eq:compact-CJ} vanishes as $\varepsilon^2$
on the branch below. The scale $C_0$ in Eq.~\eqref{sm:eq:complex-chart}
keeps $C_0\chi$ in the base metric \eqref{sm:eq:metric} finite
and nonzero in the open exterior.

To solve Eq.~\eqref{sm:eq:spatial} for $b,c$, we form the
following combinations of $t_i=(d-x_i)\zeta_i/G'(x_i)$,
\begin{align}
 \mathsf A&=t_0-t_1-t_2-t_3~,~\mathsf B=t_0-t_1+t_2+t_3,\notag\\
 S_0&=t_0+t_1+t_2-t_3~,~S_1=t_0+t_1-t_2+t_3~,~
 \Delta_c=\mathsf B^2-\mathsf A^2.
\end{align}
We write $X_+(t)=b\mathsf A+c\mathsf B$ and
$X_-(t)=2bc\varepsilon^2S_0-b\mathsf B-c\mathsf A+2S_1$.
Adding and subtracting the spatial equations after substituting
Eq.~\eqref{sm:eq:complex-chart} gives
\[
 F_U+F_V=\frac{4\varepsilon^2 X_+(t)}{(1+\varepsilon)(1+b\varepsilon)(1+c\varepsilon)}~,~
 F_U-F_V=\frac{4\varepsilon X_-(t)}{(1+\varepsilon)(1+b\varepsilon)(1+c\varepsilon)}~.
\]
For $\varepsilon\ne0$ we solve $X_+=0$ for $c$ and substitute
in $X_-=0$. This gives a quadratic in $b$ with one finite root
as $\varepsilon\to0$,
\begin{equation}
 b\mathsf A+c\mathsf B=0~,~2\mathsf A S_0\varepsilon^2b^2+\Delta_cb-2S_1\mathsf B=0~,~b(0)=\frac{2S_1\mathsf B}{\Delta_c}.
 \label{sm:eq:complex-spatial}
\end{equation}
We next impose the time component \eqref{sm:eq:time} of the
lens condition. By the definitions in Section~\ref{sm:sec:member},
$D_0$ replaces $t_i$ by $R_0t_i/(Y-x_i)$ and $D_d$ replaces it
by $R_dt_i/(d-x_i)$. Since $R_d^2=G(d)\ne0$, we divide
Eq.~\eqref{sm:eq:time} by $R_d$. We thus evaluate $X_\pm$ with the
weights
\[
 t_i^Y=\frac{R_0}{R_d}\frac{t_i}{Y-x_i}~,~
 t_i^d=\frac{t_i}{d-x_i}~,~
 \frac{R_0}{R_d}=\frac{\prod_j\zeta_j}{G(d)}~.
\]
Writing $p_q=X_+(t^q)$ and $m_q=X_-(t^q)$ for $q=Y,d$,
we obtain, after cancelling the common factors,
\begin{equation}
 -p_Y(1+3w^2\varepsilon^2)+wm_Y(3+w^2\varepsilon^2)+3(p_d+wm_d)(1-w^2\varepsilon^2)=0~.
 \label{sm:eq:complex-time}
\end{equation}
At $\varepsilon=0$ this equation is linear in $w$ and gives
$w_0=w(0)=[(p_Y-3p_d)/(3(m_Y+m_d))]_{\varepsilon=0}$.
The derivative of the quadratic in Eq.~\eqref{sm:eq:complex-spatial}
with respect to $b$ is then $\Delta_c\ne0$, and that of
Eq.~\eqref{sm:eq:complex-time} with respect to $w$ is
$3(m_Y+m_d)\ne0$. By the analytic implicit function
theorem~\cite{krantz-parks}, the two equations determine
$b$ and $w$ uniquely as analytic functions of $\varepsilon^2$
near these values, with $c=-b\mathsf A/\mathsf B$.
Substitution in the fields of Section~\ref{sm:app:compact-stationary}
thus gives a family of exact complex solutions satisfying all
three lens conditions for sufficiently small nonzero $\varepsilon$.
We now identify its limit and determine whether the nearby
solutions preserve supersymmetry.

\paragraph{Identifying the supersymmetric solution.}
The biaxisymmetric saddle of Ref.~\cite{crt25} has a
Gibbons-Hawking base with three centres. In our coordinates
these are the corner where the disc meets the outer axis
and the two ends of the horizon rod. We label them $0,N,S$,
respectively. With $h=53/29$ and $S_0,S_1$ evaluated on the
unweighted $t_i$, the limiting determinant of the change of
frame fixes the complex scale $D_c$. The centre positions are
\begin{equation}
 D_c=-\frac{64w_0S_0S_1}{G(d)}~,~
 (z_0,z_N,z_S)=\frac{D_c}4(4h+7,2-h,h-2)~.
 \label{sm:eq:complex-centres}
\end{equation}
Keeping the phase of $D_c$, we obtain the cylindrical
coordinates of the flat three-dimensional base,
\begin{align}
 \rho_{\rm GH}^2&=-\frac{D_c^2G(u)G(v)}{4(u-v)^4}~,\notag\\
 z&=-\frac{D_c(uv+2u+2v+3)(-hu-hv+4h+2uv-2u-2v)}{4(u-v)^2}~.
 \label{sm:eq:complex-coordinate-map}
\end{align}
The equations $r_i^2=\rho_{\rm GH}^2+(z-z_i)^2$ leave the signs
of the three distances undetermined. The required branches are
\begin{align}
 r_0&=\frac{D_c(huv-2hu-2hv-11h+6uv+3u+3v-6)}{4(u-v)}~,\notag\\
 r_N&=\frac{D_c(huv+3hu+3hv-h-4uv-2u-2v-6)}{4(u-v)}~,\notag\\
 r_S&=-\frac{D_c(huv+hu+hv+7h-6u-6v-6)}{4(u-v)}~.
 \label{sm:eq:complex-distance-branches}
\end{align}
In the asymptotically normalized frame we reverse both angular
orientations and set $\psi=\Phi+\Psi$, $\phi=-\Phi+\Psi$,
keeping the original $2\pi$ periods of $\Phi,\Psi$ (see \smfile{16}).

As in Eq.~\eqref{sm:eq:bps-target-harmonics}, four harmonic
functions $H_c,K_c,L_c,\mathcal M_c$ on the flat three-dimensional
base determine the supersymmetric fields. We denote the residue
of $H_c$ at $N$ by $h_N$. Since the residue at the corner is $-1$
and asymptotic flatness requires a total residue of one, the
residue at $S$ is $2-h_N$. We write $-k,p_N,p_S$ for the residues
of $K_c$ at $0,N,S$, respectively. At a centre where $H_c,K_c$
have residues $h_c,p$, cancellation of the poles in the warp
factor and rotation one-form fixes the remaining two residues.
We thus obtain
\begin{align}
 \mathbf c(h_c,p)&=\left(h_c,p,-\frac{p^2}{h_c},\frac{p^3}{2h_c^2}\right)~,\notag\\
 (H_c,K_c,L_c,\mathcal M_c)&=(0,0,1,0)+\frac{\mathbf c(-1,-k)}{r_0}
 +\frac{\mathbf c(h_N,p_N)}{r_N}
 +\frac{\mathbf c(2-h_N,p_S)}{r_S}~.
 \label{sm:eq:complex-harmonics}
\end{align}
To determine the residues from the non-extremal lens we first
express the angular part of the horizon rod in the basis of the
two outer axes. With $U_1,V_1$ from Eq.~\eqref{sm:eq:UV} and
$U_2,V_2$ from Section~\ref{sm:sec:family-surfaces}, we solve
$(U_2,-V_2)=\ell_1(U_1,-V_1)+\ell_2(-V_1,U_1)$
at nonzero $\varepsilon$. Subtracting these same multiples of the
outer rods from the horizon rod leaves only a time component.
We denote it by $\Delta T$ in the normalization below.

We write $T_i^v,T_i^u$ for the time components of the rods at
$v=x_i,u=x_i$ divided by $2\sqrt{C_0}R_d$. Thus in the following
equations $U_{q,i},V_{q,i}$ are $U_i,V_i$ evaluated with $t^q$
in place of $t$, with the factor $R_d$ already removed. We find
\begin{align}
 \ell_1&=\frac{U_1U_2-V_1V_2}{U_1^2-V_1^2}~,~
 \ell_2=\frac{V_1U_2-U_1V_2}{U_1^2-V_1^2}~,\notag\\
 T_i^v&=U_{Y,i}+3\beta V_{d,i}-3\beta^2U_{d,i}-\beta^3V_{Y,i}~,\notag\\
 T_i^u&=-V_{Y,i}-3\beta U_{d,i}+3\beta^2V_{d,i}+\beta^3U_{Y,i}~,~
 \Delta T=T_2^v-\ell_1T_1^v-\ell_2T_1^u~.
 \label{sm:eq:complex-rod-residues}
\end{align}
The disc potential fixes $k$ through $\Phi_D=2\sqrt3 k$.
To separate the two horizon residues we use the derivative of
the time component, as in the potential calculation in
Section~\ref{sm:sec:horizon-observables}. We differentiate
$\Delta T$ with respect to $\beta$ at fixed seed data before
substituting Eq.~\eqref{sm:eq:complex-chart}. We write
$[\varepsilon]$ for the coefficient of $\varepsilon$.
The residues that reproduce the limiting fields are
\begin{equation}
 h_N=\frac{2\mathsf B^2}{\Delta_c}~,~
 k=2(m_Y+m_d)|_{\varepsilon=0}~,~
 p_S=\frac13[\varepsilon]\partial_\beta\Delta T~,~p_N=k-p_S~.
 \label{sm:eq:complex-residue-map}
\end{equation}
We can now reconstruct the fields using
Eq.~\eqref{sm:eq:bps-target-fields} with the flat base metric
$\dd\rho_{\rm GH}^2+\dd z^2+\rho_{\rm GH}^2\dd\phi^2$.
The harmonic functions in Eq.~\eqref{sm:eq:complex-harmonics}
give
\begin{equation}
 f_c^{-1}=L_c+\frac{K_c^2}{H_c}~,~
 \omega_{c,\psi}=\mathcal M_c+\frac{3K_cL_c}{2H_c}+\frac{K_c^3}{H_c^2}~.
 \label{sm:eq:complex-field-reconstruction}
\end{equation}
We write $\dd\psi+\boldsymbol\chi_c$ for the fibre one-form
and $\omega_c=\omega_{c,\psi}(\dd\psi+\boldsymbol\chi_c)+
\widehat\omega_c$ for the rotation one-form. The magnetic
one-form $\zeta_c$ enters the potential in the same way as $\zeta$
in Eq.~\eqref{sm:eq:bps-target-fields}. The three one-forms on
the base obey
\begin{align}
 \star_3\dd\boldsymbol\chi_c&=\dd H_c~,~
 \star_3\dd\zeta_c=-\dd K_c~,\notag\\
 \star_3\dd\widehat\omega_c&=H_c\dd \mathcal M_c-\mathcal M_c\dd H_c
 +\frac32(K_c\dd L_c-L_c\dd K_c)~,
 \label{sm:eq:complex-base-one-forms}
\end{align}
where $\star_3$ is defined by the flat base metric above.
We take all three one-forms proportional to $\dd\phi$.
On $v=-1$ we fix the coefficients of
$(\boldsymbol\chi_c,\zeta_c,\widehat\omega_c)$ to $(1,0,0)$,
so that the $\Phi$ circle shrinks smoothly and the potential
has no component along it. On $u=-1$ the coefficients are
$(-1,0,0)$, as required for the $\Psi$ circle.

We now expand the non-extremal metric and the potential
$A^{(o)}$ of Eq.~\eqref{sm:eq:family-potentials-algebraic}
in $\varepsilon$. All negative powers in the metric cancel.
In the potential they are constant terms removed by the subtraction
at infinity. The finite terms agree with the fields reconstructed
from Eq.~\eqref{sm:eq:complex-harmonics} for all $u,v$ in the
open exterior. In \smfile{16} we verify this by clearing the
denominators in each difference. All coefficients vanish exactly
for the six metric components along $(T,\Phi,\Psi)$, the two
radial components and the three components of $A^{(o)}$.
The mixed $uv$ component vanishes as well. This identifies the
limit with the supersymmetric saddle of Ref.~\cite{crt25}.

For a supersymmetric solution on this branch the spinor bilinears
require $g_{TT}=-f_c^2$ and $A_T^{(o)}=\sqrt3(f_c-1)$ in the
asymptotic gauge, as in Eq.~\eqref{sm:eq:bps-target-fields}.
Eliminating $f_c$ gives a direct test of the nearby solutions.
At $(u,v)=(-2,0)$ the first nonzero term of
$g_{TT}+(1+A_T^{(o)}/\sqrt3)^2$ is of order $\varepsilon^2$
(see \smfile{16}). Thus the solutions with sufficiently small
nonzero $\varepsilon$ break the supersymmetry of the limiting
saddle.

\paragraph{Thermal period.}
To show that the supersymmetric limit has finite thermal period
we compute the time component of the normalized horizon rod.
Restoring $2\sqrt{C_0}R_d=2/\varepsilon$, converting $t$ to
$T$ and reversing both angles gives
\[
 L_H=(L_T,L_\Phi,L_\Psi)~,~
 L_T=\frac{2\Delta T}{\varepsilon(1-\beta^2)}~,~
 L_\Phi=-\ell_1~,~L_\Psi=-\ell_2~.
\]
The first nonzero term in $\Delta T$ is quadratic in
$\varepsilon$, while $1-\beta^2=4w_0\varepsilon+O(\varepsilon^2)$.
Hence $L_T$ has a finite nonzero limit. For $T=-\ii\tau$,
smoothness requires a $2\pi$ orbit of $L_H$ at the Euclidean
horizon. This fixes $\beta_T=2\pi\ii L_T$ and the angular
velocities $\Omega_i=L_i/L_T$. To compare with the real lens
of Section~\ref{sm:sec:bps-exact-path}, we denote its magnetic
residue by $k_{\rm BPS}$ and rescale the solution so that
$k=k_{\rm BPS}$. We then find
\begin{equation}
 \beta_T\longrightarrow362.638
                         -22.2617\ii.
 \label{sm:eq:complex-period}
\end{equation}
Thus the non-supersymmetric lenses approach a supersymmetric
saddle with finite, nonzero thermal period.

\paragraph{Connection to the real BPS lens.}
We next ask how the two horizon centres of the supersymmetric
saddle coalesce to give the single horizon centre of the real
BPS lens. We now vary the harmonic functions at $\varepsilon=0$
and fixed $\Phi_D$. Keeping $Y=1$ and $d=-4$, we introduce a
real parameter $\lambda_c$ to vary $h$ and its square root
together,
\begin{equation}
 h(\lambda_c)=\frac{12\lambda_c-12\lambda_c^2-5}{1-6\lambda_c^2}~,~
 \sqrt{(h-1)(h+4)}=\sqrt6[1+\lambda_c(h-2)]~,~
 \frac7{12}<\lambda_c\leq\frac35~.
 \label{sm:eq:complex-harmonic-route}
\end{equation}
At each $\lambda_c$ we use Eqs.~\eqref{sm:eq:complex-centres}
and \eqref{sm:eq:complex-residue-map} to compute the positions
and residues. We choose the scale factor
$\ell_c=k_{\rm BPS}/k(\lambda_c)$. The centre positions and $L_c$
residues scale as $\ell_c^2$, the $K_c$ residues and time as
$\ell_c$ and the $\mathcal M_c$ residues as $\ell_c^3$. Thus
$\Phi_D=2\sqrt3 k_{\rm BPS}$ throughout.

At $\lambda_c=3/5$ we recover the finite-period saddle. As
$\lambda_c\to7/12$, $h\to2$ and $z_N-z_S=D_c(2-h)/2\to0$.
The residues at $N$ and $S$ add to those at $r=0$ in
Eq.~\eqref{sm:eq:bps-target-harmonics}. The remaining centre
lies at separation $a_B$ and the period diverges. Both the
metric and the gauge field therefore approach those of the
real BPS lens. In \smfile{16} we bound the denominators along
this path on the section where $\rho_{\rm GH}/D_c$ and $z/D_c$
are real and find no additional degeneracy. We have established the match to the non-extremal family
only at $\lambda_c=3/5$.

\paragraph{Regularity of the complex solutions.}
We return to $h=53/29$ to determine whether the smoothness of the
finite-period saddle persists under the non-supersymmetric
deformation. The lens conditions alone do not exclude singularities
in the interior or at the corners where two circles shrink.
We therefore check regularity of the metric and Maxwell field
at $\varepsilon=0$ and for sufficiently small nonzero $\varepsilon$. We begin with the angular shifts required by regularity at the
Euclidean horizon. For $\varphi^i=(\Phi,\Psi)$ the $2\pi$
orbit of $L_H$ identifies
\begin{equation}
 (\tau,\varphi^i)\sim(\tau+\beta_T,\varphi^i-\ii\beta_T\Omega_i).
\end{equation}
The angles $\widetilde\varphi^i=\varphi^i+\ii\Omega_i\tau$
are invariant under this shift. In the $2\pi$-periodic basis
$(2\pi\tau/\beta_T,\widetilde\Phi,\widetilde\Psi)$ the successive
shrinking vectors are $(0,1,0)$, $(0,2,1)$, $(1,0,0)$ and $(0,0,1)$.
At each corner two circles shrink. Their generators can be
completed to an integer basis of determinant $\pm1$, so there
is no orbifold quotient there. Spinors antiperiodic along each
basis circle are also antiperiodic along every shrinking circle,
since the sum of its integer components is odd. This is the sign
required for a smooth spinor in a polar frame. At the supersymmetric
saddle the angular shifts $\omega_i=\beta_T\Omega_i$ also satisfy
$-\omega_\Phi+\omega_\Psi=2\pi\ii$ modulo $4\pi\ii$, as required
for the index~\cite{crt25}. The nearby non-supersymmetric
solutions need not satisfy this last relation.

The denominators in the metric contain $C$ and $\mathcal J$,
both of which vanish as $\varepsilon^2$. After cancelling these
powers we bound the leading coefficients away from zero on the
closed orbit rectangle by the Bernstein method of
Section~\ref{sm:sec:positivity} (see \smfile{16}). Analyticity
and compactness give the same conclusion for all sufficiently
small $\varepsilon$. At each axis and at the Euclidean horizon we check that the
leading metric on the corresponding polar plane is proportional
to $\dd r^2+r^2\dd\theta^2$, where $\theta$ has period $2\pi$
and $r$ vanishes on the rod. In Cartesian coordinates on these
planes the metric extends smoothly across the rods and their
intersections. Near infinity we continuously
adjust the phase of $v-u$ so that the asymptotic radial coordinate
is real. The resulting end is asymptotically flat.

A regular potential must have zero contraction with the generator
of the circle that shrinks. At the Euclidean horizon we therefore
use $A^{(H)}=A^{(o)}+\Phi_e\,\dd T$. On the patch that also
meets the disc we use
$A^{(DH)}=A^{(H)}+\Phi_D\,\dd\widetilde\Psi$.
The added term cancels the component along $2m_\Phi+m_\Psi$
on the disc and vanishes on the thermal generator. The two
patches thus give a smooth field strength. For a complexified
compact $U(1)$ with charge unit $q_{\rm el}$ the transition
function must also be single-valued under
$\widetilde\Psi\to\widetilde\Psi+2\pi$, which requires
$q_{\rm el}\Phi_D\in\mathbb Z$. We can preserve this condition
along the deformation by rescaling to keep $\Phi_D$ fixed.
These checks establish smoothness of the complex solutions.
Whether they contribute to the path integral depends on the
choice of integration contour. We have not evaluated their
regulated on-shell action.

\FloatBarrier

\clearpage
\section{Computation records}\sectionlabel{proposal:algebra}
\sectionlabel{sm:sec:ancillary}\sectionlabel{sm:app:certificates}
\sectionlabel{anc:computation-index}
All files listed in Table~\ref{anc:tab:files} are available at
\href{https://jacomearmas.org/research/blacklens/}{jacomearmas.org/research/blacklens/}.
The Mathematica notebook
{\small\path{BlackLenses.nb}} (F1) evaluates the non-extremal,
BPS and extremal non-BPS reference solutions. For the derivations,
proofs and numerical searches, each group in
\mbox{\small\texttt{BlackLenses-verification.zip}} (F2 to F16)
has a guide to the programs, inputs and results.

\begingroup
\small
\begin{longtblr}[
caption={Computation records in order of first use.},
label={anc:tab:files},
]{width=\linewidth,colspec={Q[l,wd=2.35em] X[29,l] X[53,l] X[16,l]},colsep=3pt,rowsep=1.35pt,rowhead=1,rows={valign=t},row{1}={font=\bfseries}}
\toprule
ID & Calculation & Contents & Section\\
\midrule
\raisebox{.85\baselineskip}[0pt][0pt]{\hypertarget{smfile1}{}}\textbf{F1} & Reference solutions & Metric, Maxwell field, charges and thermodynamics of the three reference solutions. & \ref{proposal:construction}, \ref{sm:sec:lens-bps}, \ref{sm:sec:nonbps-extremal}\\
\raisebox{.85\baselineskip}[0pt][0pt]{\hypertarget{smfile2}{}}\textbf{F2} & Construction of the fields & Vacuum seed, generating matrix, finite sums and identities for the compact polynomials. & \ref{sm:sec:literature}, \ref{sm:app:compact-stationary}, \ref{sm:sec:positivity}\\
\raisebox{.85\baselineskip}[0pt][0pt]{\hypertarget{smfile3}{}}\textbf{F3} & Reference exterior & Exact parameters and coefficients, positivity bounds, boundary conditions and field equations. & \ref{sm:sec:member}, \ref{sm:sec:positivity}, \ref{sm:sec:boundary}, \ref{sm:sec:metric-charge-derivatives}, \ref{sm:app:vacuum-limit}\\
\raisebox{.85\baselineskip}[0pt][0pt]{\hypertarget{smfile4}{}}\textbf{F4} & Horizon and interior & Horizon embedding, inner horizon, overlapping charts, causal diagrams and curvature tests. & \ref{sm:app:horizon-embedding}, \ref{sm:sec:reference-interior}\\
\raisebox{.85\baselineskip}[0pt][0pt]{\hypertarget{smfile5}{}}\textbf{F5} & Family of solutions & Interval bounds for the lens constraints and separate numerical checks in the larger parameter box. & \ref{proposal:family}\\
\raisebox{.85\baselineskip}[0pt][0pt]{\hypertarget{smfile6}{}}\textbf{F6} & Charges and first law & Charges at infinity and on the horizon, disc and gauge patch integrals, first law and Smarr relation. & \ref{sm:sec:metric-charge-derivatives}, \ref{sm:sec:horizon-observables}, \ref{sm:sec:first-law-period}\\
\raisebox{.85\baselineskip}[0pt][0pt]{\hypertarget{smfile7}{}}\textbf{F7} & Nonuniqueness & Local inverse, matched solutions, magnetic periods, continuation and rank of the parameter map. & \ref{sm:sec:physical-inverse}, \ref{sm:sec:alternative-regularity}, \ref{sm:app:domain-atlas}\\
\raisebox{.85\baselineskip}[0pt][0pt]{\hypertarget{smfile8}{}}\textbf{F8} & BPS limit & Exact limit along the specified path, endpoint regularity and tests at selected non-extremal solutions. & \ref{sm:sec:lens-bps}\\
\raisebox{.85\baselineskip}[0pt][0pt]{\hypertarget{smfile9}{}}\textbf{F9} & Extremal non-BPS limit & Limiting fields, regularity of the exact solution, other branches and spin comparisons. & \ref{sm:sec:nonbps-extremal}\\
\raisebox{.85\baselineskip}[0pt][0pt]{\hypertarget{smfile10}{}}\textbf{F10} & Extremal charges and angular momentum bounds & Conserved charges, horizon Komar integrals and disc terms in both extremal limits. Polynomial reduction and exact bounds on both ADM angular momenta. & \ref{sm:sec:lens-bps}, \ref{sm:sec:nonbps-extremal}, \ref{sm:sec:spin-bounds}\\
\raisebox{.85\baselineskip}[0pt][0pt]{\hypertarget{smfile11}{}}\textbf{F11} & Entropy at fixed charges & Matched solutions, local entropy maxima and searches for competing branches. & \ref{sm:sec:entropy-comparison}, \ref{sm:app:entropy-optimization}\\
\raisebox{.85\baselineskip}[0pt][0pt]{\hypertarget{smfile12}{}}\textbf{F12} & Extremal and finite-temperature lenses & Lenses at the same charges, the two crossings with CCLP and the first law along the family. & \ref{sm:sec:extremal-entropy-sm}\\
\raisebox{.85\baselineskip}[0pt][0pt]{\hypertarget{smfile13}{}}\textbf{F13} & Transition as the mass varies & CCLP mass bound, entropy crossing, slopes, temperatures and searches for other branches at five masses. & \ref{sm:sec:extremal-entropy-sm}\\
\raisebox{.85\baselineskip}[0pt][0pt]{\hypertarget{smfile14}{}}\textbf{F14} & Vacuum limit & Regulated limit, analytic obstructions and numerical searches for other rod configurations. & \ref{sm:app:vacuum-limit}\\
\raisebox{.85\baselineskip}[0pt][0pt]{\hypertarget{smfile15}{}}\textbf{F15} & Disc collapse & Limit of the rotating parent, obstruction from lens balance and tests of correlated limits. & \ref{sm:app:balanced-collapse}\\
\raisebox{.85\baselineskip}[0pt][0pt]{\hypertarget{smfile16}{}}\textbf{F16} & Complex supersymmetric limit & Map to harmonic functions, period, denominator bounds, boundary identities and chart transitions. & \ref{sm:sec:complex-saddle}\\
\bottomrule
\end{longtblr}
\endgroup
\FloatBarrier


\begin{thebibliography}{99}
\bibitem{mp86} R.~C.~Myers and M.~J.~Perry,
Black holes in higher dimensional space-times,
Ann. Phys. \textbf{172}, 304-347 (1986),
\href{https://doi.org/10.1016/0003-4916(86)90186-7}{doi:10.1016/0003-4916(86)90186-7}.
\bibitem{er02} R.~Emparan and H.~S.~Reall,
A rotating black ring in five dimensions,
Phys. Rev. Lett. \textbf{88}, 101101 (2002),
\href{https://arxiv.org/abs/hep-th/0110260}{arXiv:hep-th/0110260}.
\bibitem{ps06} A.~A.~Pomeransky and R.~A.~Sen'kov,
Black ring with two angular momenta (2006),
\href{https://arxiv.org/abs/hep-th/0612005}{arXiv:hep-th/0612005}.
\bibitem{im07} H.~Iguchi and T.~Mishima,
Black diring and infinite nonuniqueness,
Phys. Rev. D \textbf{75}, 064018 (2007),
Erratum Phys. Rev. D \textbf{78}, 069903 (2008),
\href{https://arxiv.org/abs/hep-th/0701043}{arXiv:hep-th/0701043}.
\bibitem{ek09} J.~Evslin and C.~Krishnan,
The Black Di-Ring: An Inverse Scattering Construction,
Class. Quantum Grav. \textbf{26}, 125018 (2009),
\href{https://arxiv.org/abs/0706.1231}{arXiv:0706.1231}.
\bibitem{er08} H.~Elvang and M.~J.~Rodriguez,
Bicycling Black Rings, J. High Energy Phys. \textbf{04} (2008) 045,
\href{https://arxiv.org/abs/0712.2425}{arXiv:0712.2425}.
\bibitem{ef07} H.~Elvang and P.~Figueras, Black Saturn,
J. High Energy Phys. \textbf{05} (2007) 050,
\href{https://arxiv.org/abs/hep-th/0701035}{arXiv:hep-th/0701035}.
\bibitem{a26saturn} J.~Armas, Doubly-spinning Black Saturns,
\href{https://arxiv.org/abs/2611.20701}{arXiv:2611.20701}.
\bibitem{ehno10} R.~Emparan, T.~Harmark, V.~Niarchos and N.~A.~Obers,
New Horizons for Black Holes and Branes,
J. High Energy Phys. \textbf{04} (2010) 046,
\href{https://arxiv.org/abs/0912.2352}{arXiv:0912.2352}.
\bibitem{hy08} S.~Hollands and S.~Yazadjiev,
Uniqueness theorem for 5-dimensional black holes with two axial Killing fields,
Commun. Math. Phys. \textbf{283}, 749-768 (2008),
\href{https://arxiv.org/abs/0707.2775}{arXiv:0707.2775}.
\bibitem{ct08} Y.~Chen and E.~Teo, A rotating black lens solution in five
dimensions, Phys. Rev. D \textbf{78}, 064062 (2008),
\href{https://arxiv.org/abs/0808.0587}{arXiv:0808.0587}.
\bibitem{lt21} J.~Lucietti and F.~Tomlinson, On the nonexistence of a vacuum
black lens, J. High Energy Phys. \textbf{02} (2021) 005,
\href{https://arxiv.org/abs/2012.00381}{arXiv:2012.00381}.
\bibitem{ah10} J.~Armas and T.~Harmark,
Uniqueness Theorem for Black Hole Space-Times with Multiple Disconnected Horizons,
J. High Energy Phys. \textbf{05} (2010) 093,
\href{https://arxiv.org/abs/0911.4654}{arXiv:0911.4654}.
\bibitem{a15} J.~Armas,
Uniqueness of Black Holes with Bubbles in Minimal Supergravity,
Class. Quantum Grav. \textbf{32}, 045001 (2015),
\href{https://arxiv.org/abs/1408.4567}{arXiv:1408.4567}.
\bibitem{akk22} A.~Alaee, M.~Khuri, and H.~Kunduri,
Existence and uniqueness of stationary solutions in 5-dimensional minimal
supergravity, Math. Res. Lett. \textbf{29}, 1279-1346 (2022),
\href{https://arxiv.org/abs/1904.12425}{arXiv:1904.12425}.
\bibitem{bc07} A.~Bouchareb, C.-M.~Chen, G.~Cl\'ement, D.~V.~Gal'tsov,
N.~G.~Scherbluk, and T.~Wolf, $G_2$ generating technique for minimal
$D=5$ supergravity and black rings, Phys. Rev. D \textbf{76}, 104032 (2007),
Erratum Phys. Rev. D \textbf{78}, 029901 (2008),
\href{https://arxiv.org/abs/0708.2361}{arXiv:0708.2361}.
\bibitem{fjrv10} P.~Figueras, E.~Jamsin, J.~V.~Rocha, and A.~Virmani,
Integrability of Five Dimensional Minimal Supergravity and Charged
Rotating Black Holes, Class. Quantum Grav. \textbf{27}, 135011 (2010),
\href{https://arxiv.org/abs/0912.3199}{arXiv:0912.3199}.
\bibitem{cbjv09} G.~Comp\`ere, S.~de Buyl, E.~Jamsin, and A.~Virmani,
$G_2$ Dualities in $D=5$ Supergravity and Black Strings,
Class. Quantum Grav. \textbf{26}, 125016 (2009),
\href{https://arxiv.org/abs/0903.1645}{arXiv:0903.1645}.
\bibitem{cbstv10} G.~Comp\`ere, S.~de Buyl, S.~Stotyn, and A.~Virmani,
A General Black String and its Microscopics,
J. High Energy Phys. \textbf{11} (2010) 133,
\href{https://arxiv.org/abs/1006.5464}{arXiv:1006.5464}.
\bibitem{fp12} A.~L.~Feldman and A.~A.~Pomeransky,
Charged black rings in supergravity with a single non-zero gauge field,
J. High Energy Phys. \textbf{07} (2012) 141,
\href{https://arxiv.org/abs/1206.1026}{arXiv:1206.1026}.
\bibitem{fp14} A.~Feldman and A.~A.~Pomeransky, General triple charged black
ring solution in supergravity, J. High Energy Phys. \textbf{08} (2014) 059,
\href{https://arxiv.org/abs/1406.4617}{arXiv:1406.4617}.
\bibitem{st24ring} R.~Suzuki and S.~Tomizawa,
New construction of a charged dipole black ring by Harrison transformation,
Phys. Rev. D \textbf{109}, 084020 (2024),
\href{https://arxiv.org/abs/2402.07589}{arXiv:2402.07589}.
\bibitem{st24general} R.~Suzuki and S.~Tomizawa,
New black ring with all independent conserved charges in five-dimensional
minimal supergravity, Phys. Rev. D \textbf{110}, 124041 (2024),
\href{https://arxiv.org/abs/2407.18142}{arXiv:2407.18142}.
\bibitem{st23cap} R.~Suzuki and S.~Tomizawa,
A Capped Black Hole in Five Dimensions,
Phys. Rev. D \textbf{109}, L121503 (2024),
\href{https://arxiv.org/abs/2311.11653}{arXiv:2311.11653}.
\bibitem{st24} R.~Suzuki and S.~Tomizawa, Solution Generation of a Capped
Black Hole, Phys. Rev. D \textbf{110}, 024026 (2024),
\href{https://arxiv.org/abs/2403.17796}{arXiv:2403.17796}.
\bibitem{st24bubbles} R.~Suzuki and S.~Tomizawa,
Nonuniqueness of capped black holes: large and small bubbles,
Phys. Rev. D \textbf{111}, 064066 (2025),
\href{https://arxiv.org/abs/2411.19082}{arXiv:2411.19082}.
\bibitem{an24} J.~Armas and G.-P.~Nicosia,
New asymptotically (Anti)-de Sitter black holes in (super)gravity,
J. High Energy Phys. \textbf{09} (2024) 047,
\href{https://arxiv.org/abs/2406.17489}{arXiv:2406.17489}.
\bibitem{abmt26} J.~Armas, G.~Batzios, P.~V.~Marto, and C.~Toldo,
Black holes and 2-group symmetry from blackfolds in minimal supergravity,
\href{https://arxiv.org/abs/2611.26287}{arXiv:2611.26287}.
\bibitem{gg02} J.~P.~Gauntlett, J.~B.~Gutowski, C.~M.~Hull,
S.~Pakis, and H.~S.~Reall,
All supersymmetric solutions of minimal supergravity in five dimensions,
Class. Quantum Grav. \textbf{20}, 4587-4634 (2003),
\href{https://arxiv.org/abs/hep-th/0209114}{arXiv:hep-th/0209114}.
\bibitem{kl14} H.~K.~Kunduri and J.~Lucietti, Supersymmetric Black Holes with
Lens-Space Topology, Phys. Rev. Lett. \textbf{113}, 211101 (2014),
\href{https://arxiv.org/abs/1408.6083}{arXiv:1408.6083}.
\bibitem{tn16} S.~Tomizawa and M.~Nozawa, Supersymmetric black lenses in five
dimensions, Phys. Rev. D \textbf{94}, 044037 (2016),
\href{https://arxiv.org/abs/1606.06643}{arXiv:1606.06643}.
\bibitem{to17} S.~Tomizawa and T.~Okuda,
Asymptotically flat multi-black lenses, Phys. Rev. D \textbf{95}, 064021 (2017),
\href{https://arxiv.org/abs/1701.06402}{arXiv:1701.06402}.
\bibitem{bl19} V.~Breunh\"older and J.~Lucietti,
Moduli space of supersymmetric solitons and black holes in five dimensions,
Commun. Math. Phys. \textbf{365}, 471-513 (2019),
\href{https://arxiv.org/abs/1712.07092}{arXiv:1712.07092}.
\bibitem{t18} S.~Tomizawa, A Kaluza-Klein black lens in five dimensions,
Phys. Rev. D \textbf{98}, 024012 (2018),
\href{https://arxiv.org/abs/1803.11470}{arXiv:1803.11470}.
\bibitem{crt25} D.~Cassani, A.~Ruip\'erez, and E.~Turetta, Bubbling saddles
of the gravitational index, SciPost Phys. \textbf{19}, 134 (2025),
\href{https://arxiv.org/abs/2507.12650}{arXiv:2507.12650}.
\bibitem{beim25} J.~Boruch, R.~Emparan, L.~V.~Iliesiu, and S.~Murthy,
Novel black saddles for 5d gravitational indices and the index enigma,
J. High Energy Phys. \textbf{11} (2026) 171,
\href{https://arxiv.org/abs/2510.23699}{arXiv:2510.23699}.
\bibitem{p06} A.~A.~Pomeransky,
Complete integrability of higher-dimensional Einstein equations with additional
symmetry, and rotating black holes,
Phys. Rev. D \textbf{73}, 044004 (2006),
\href{https://arxiv.org/abs/hep-th/0507250}{arXiv:hep-th/0507250}.
\bibitem{klfirstlaw} H.~K.~Kunduri and J.~Lucietti, The first law of soliton
and black hole mechanics in five dimensions, Class. Quantum Grav.
\textbf{31}, 032001 (2014),
\href{https://arxiv.org/abs/1310.4810}{arXiv:1310.4810}.
\bibitem{cclp05} Z.-W.~Chong, M.~Cveti\v c, H.~L\"u, and C.~N.~Pope,
General Nonextremal Rotating Black Holes in Minimal Five-Dimensional
Gauged Supergravity, Phys. Rev. Lett. \textbf{95}, 161301 (2005),
\href{https://arxiv.org/abs/hep-th/0506029}{arXiv:hep-th/0506029}.
\bibitem{st25multi} R.~Suzuki and S.~Tomizawa,
Exploring non-supersymmetric black holes with multiple bubbles in
five-dimensional minimal supergravity,
Phys. Rev. D \textbf{111}, 104049 (2025),
\href{https://arxiv.org/abs/2503.03458}{arXiv:2503.03458}.
\bibitem{gs08} D.~V.~Gal'tsov and N.~G.~Scherbluk,
Generating technique for $U(1)^3$ 5D supergravity,
Phys. Rev. D \textbf{78}, 064033 (2008),
\href{https://arxiv.org/abs/0805.3924}{arXiv:0805.3924}.
\bibitem{gs10} D.~V.~Gal'tsov and N.~G.~Scherbluk,
Three-charge 2J black ring, Phys. Rev. D \textbf{81}, 044028 (2010),
\href{https://arxiv.org/abs/0912.2771}{arXiv:0912.2771}.
\bibitem{sat25a} J.-i.~Sakamoto and S.~Tomizawa,
Description of Non-Spherical Black Holes in 5D Einstein Gravity via
the Riemann-Hilbert Problem,
J. High Energy Phys. \textbf{01} (2026) 138,
\href{https://arxiv.org/abs/2510.02093}{arXiv:2510.02093}.
\bibitem{sat25b} J.-i.~Sakamoto and S.~Tomizawa,
Monodromy-Matrix Description of Doubly Rotating Black Rings,
J. High Energy Phys. \textbf{05} (2026) 113,
\href{https://arxiv.org/abs/2511.05353}{arXiv:2511.05353}.
\bibitem{hw13} S.~Hollands and R.~M.~Wald,
Stability of Black Holes and Black Branes,
Commun. Math. Phys. \textbf{321}, 629-680 (2013),
\href{https://arxiv.org/abs/1201.0463}{arXiv:1201.0463}.
\bibitem{irsi26} Institute for Recursive Self Improvement,
A uniform algebraic obstruction for the simplest vacuum black lens,
unrefereed online note (2026),
\href{https://irsi.ai/notes/physics-black-lens/proof.html}{algebraic argument}
and \href{https://irsi.ai/notes/physics-black-lens/source.html}{source audit},
updated 26 October 2026, accessed 8 December 2026.
\bibitem{ltmoduli} J.~Lucietti and F.~Tomlinson,
Moduli space of stationary vacuum black holes from integrability,
Adv. Theor. Math. Phys. \textbf{26}, 371-454 (2022),
\href{https://arxiv.org/abs/2008.12761}{arXiv:2008.12761}.
\bibitem{krantz-parks} S.~G.~Krantz and H.~R.~Parks,
\textit{The Implicit Function Theorem: History, Theory, and Applications},
Modern Birkh\"auser Classics (Birkh\"auser, New York, 2013),
\href{https://doi.org/10.1007/978-1-4614-5981-1}{doi:10.1007/978-1-4614-5981-1}.
\bibitem{armas11} J.~Armas,
Maximal Analytic Extension and Hidden Symmetries of the Dipole Black Ring,
Class. Quantum Grav. \textbf{28}, 235014 (2011),
\href{https://arxiv.org/abs/1011.5618}{arXiv:1011.5618}.
\bibitem{cgg15} G.~Cl\'ement, D.~Gal'tsov, and M.~Guenouche,
Rehabilitating space-times with NUTs,
Phys. Lett. B \textbf{750}, 591-594 (2015),
\href{https://arxiv.org/abs/1508.07622}{arXiv:1508.07622}.
\bibitem{hot07} K.~Hanaki, K.~Ohashi, and Y.~Tachikawa,
Comments on Charges and Near-Horizon Data of Black Rings,
J. High Energy Phys. \textbf{12} (2007) 057,
\href{https://arxiv.org/abs/0704.1819}{arXiv:0704.1819}.
\bibitem{cc10} P.~T.~Chru\'sciel and J.~Cortier,
Maximal analytic extensions of the Emparan-Reall black ring,
J. Differential Geom. \textbf{85}, 425-459 (2010),
\href{https://arxiv.org/abs/0807.2309}{arXiv:0807.2309}.
\end{thebibliography}
\end{document}